\documentclass[11pt,a4paper]{article}

\usepackage[a4paper,margin=1in]{geometry}
\usepackage[T1]{fontenc}
\usepackage{lmodern}
\usepackage[british]{babel}
\usepackage{amsmath,amssymb,mathtools,amsthm}
\usepackage{graphicx}
\usepackage{enumerate}
\usepackage{booktabs,longtable}
\usepackage{adjustbox}
\usepackage{placeins}
\usepackage{xcolor}
\usepackage[authoryear,round,semicolon]{natbib}
\usepackage{caption}
\usepackage{url}
\usepackage[colorlinks=true,allcolors=blue]{hyperref}
\setcitestyle{authoryear,round,semicolon}

\theoremstyle{plain}
\newtheorem{theorem}{Theorem}

\newtheorem{corollary}{Corollary}
\theoremstyle{definition}
\newtheorem{assumption}{Assumption}
\theoremstyle{remark}
\newtheorem{remark}{Remark}

\title{Assessing conditional average treatment effect estimates via matching}
\author{%
\begin{minipage}{\dimexpr\textwidth-2\tabcolsep\relax}
\centering
Feipeng Liu\textsuperscript{1,$\dagger$}\quad
Bosen Cui\textsuperscript{2,$\dagger$}\quad
Yuhong Yang\textsuperscript{2,3,*}\\[0.8em]
{\small
\textsuperscript{1}Qiuzhen College, Tsinghua University, Beijing 100084, China\\[2pt]
\textsuperscript{2}Yau Mathematical Sciences Center, Tsinghua University,\\
Beijing 100084, China\\[2pt]
\textsuperscript{3}Beijing Institute of Mathematical Sciences and Applications,\\
Beijing 101408, China\\[0.5em]
\texttt{lfp24@mails.tsinghua.edu.cn}\quad
\texttt{bosen\_cui@mail.tsinghua.edu.cn}\\
\texttt{yyangsc@mail.tsinghua.edu.cn}}
\end{minipage}}
\date{}

\begin{document}
\maketitle

\begingroup
\renewcommand{\thefootnote}{\fnsymbol{footnote}}
\footnotetext[1]{Corresponding author: Yuhong Yang
(yyangsc@mail.tsinghua.edu.cn).}
\footnotetext[2]{Feipeng Liu and Bosen Cui contributed equally to this work.}
\endgroup

\begin{abstract}
Reliable estimation of conditional average treatment effects (CATE) is important for making individualized treatment decisions in precision medicine.
However, unlike a standard regression setting, assessing the accuracy of estimates of CATE is fundamentally difficult because counterfactual outcomes are unobserved.
Several approaches have been proposed in this regard and applied.
In a recent evaluation of 17 causal machine learning methods in the International Stroke Trial, \citet{chen2026machine} reported a uniformly negative result: none showed consistently reliable performance.
The validity of the evaluation, however, is not clear.
We propose the first goodness-of-fit (GoF) test for any CATE estimate based on a single dataset.
It matches treated observations to controls using an estimated baseline outcome function and tests grouped discrepancies between matched outcome contrasts and the corresponding predictions.
The test accommodates continuous and binary outcomes in observational studies and randomized trials, permitting substantial treatment-control imbalance.
We establish asymptotic validity and consistency against detectable alternatives without requiring strong overlap, while allowing treatment and control sample sizes to grow at different rates.
Reanalysis of the International Stroke Trial presents a quite different picture from \citet{chen2026machine}, demonstrating the importance of and need for a reliable GoF test for CATE estimation.
\end{abstract}

\par\medskip

\section{Introduction}
\subsection{Motivation}
\label{sec:intro-motivation}

Precision medicine has attracted increasing attention, with the aim of improving treatment decisions by accounting for differences in treatment effects across patients. Estimation of the conditional average treatment effect (CATE) is a crucial component of this endeavour, providing information on how expected treatment effect varies with patient characteristics. A substantial literature has developed on CATE estimation, including flexible methods based on machine learning \citep{wager2018estimation,kunzel2019metalearners,nie2021quasi}. The application of these methods to clinical decision-making requires careful assessment of the reliability of the resulting CATE estimates. This task, however, faces a fundamental difficulty: only one potential outcome is observed for each individual, so treatment-effect predictions cannot be compared directly with observed treatment outcomes as in ordinary prediction problems. Existing research has approached CATE assessment from several perspectives, but formal goodness-of-fit testing has received comparatively little attention as discussed further in Section~\ref{sec:intro-related}.

In a recent study, \citet{chen2026machine} examined CATE estimation in the International Stroke Trial (IST), a large randomized trial investigating aspirin treatment in patients with suspected acute ischemic stroke. They evaluated 17 causal machine learning methods, including meta-learners, tree-based methods, and deep learning approaches. Their assessment combined graphical diagnostics with c-for-benefit~\citep{van2018proposed}, model-based concordance probability for benefit (mbcb)~\citep{hoogland2024evaluating}, and calibration-based pseudo-\(R^2\)~\citep{dwivedi2020stable}. Their overall conclusions were surprisingly uniformly negative: no machine learning method yielded consistently reliable estimates, leading the authors to question the applicability of these methods to precision medicine. Such findings, if reliable, paint a rather disappointing picture of the adoption of machine learning tools in personalized medicine.

The reported metrics, however, do not themselves provide a formal goodness-of-fit test for CATE estimates with theoretical guarantees.
We develop such a test, with particular attention to settings in which controls may substantially outnumber treated observations.
Such imbalance can arise when treatment is costly, uncommon, or subject to clinical or ethical restrictions, whereas control observations are more readily available, e.g., from administrative records or electronic health systems.
We assess whether a CATE estimator attains a prespecified benchmark rate of uniform convergence to the underlying CATE function.
To this end, we develop Matching-based Assessment of Treatment Effect estimators (MATE), a GoF test that accommodates unequal treatment-arm sample sizes. MATE first splits the data into training and assessment samples and then matches treated assessment observations
to controls using an estimated baseline outcome score. We then divide the matched pairs into groups and compare
the average pseudo-observation with the average predicted CATE within each group. The test statistic is the largest absolute standardized difference across groups. Under suitable regularity conditions, MATE is asymptotically
valid under the null and consistent against detectable alternatives. Although motivated by this setting, MATE also applies to balanced samples, settings with more treated than control observations, and randomized controlled trials (RCTs).

Applying MATE to the IST yields a much less pessimistic assessment: several estimates remain compatible with the data under MATE, including T-logistic, S-logistic, causal forest (CF), and Bayesian causal forest. We further conduct two data-guided simulations that retain the IST covariates and treatment assignments while regenerating outcomes from mechanisms constructed using T-logistic and CF fits. The corresponding estimators are refitted on the regenerated data and assessed using both MATE and the aforementioned validation metrics. Both the refitted T-logistic and CF estimates exhibit low MATE rejection frequencies, while the validation metrics used in \citet{chen2026machine} continue to suggest poor estimation performance. A similar contrast persists when the known CATE is supplied directly, with MATE rejection frequencies close to the nominal level. These findings show that seemingly unfavorable metric values need not imply inaccurate CATE estimates and motivate formal goodness-of-fit testing as a crucial tool missing in the current practice of CATE estimation.

\subsection{Related work and our contributions}
\label{sec:intro-related}

One line of research studies structural properties of the
underlying CATE through formal hypothesis tests.
Examples include tests of zero or constant conditional average
treatment effects \citep{crump2008nonparametric} and sign
restrictions \citep{hsu2017consistent}.
\citet{lu2026orthogonal} develop orthogonal conditional-moment
tests for treatment effect heterogeneity and extend their
approach to parametric CATE specifications.
Related work uses machine learning predictions to conduct
inference on low-dimensional features of treatment effect
heterogeneity, including best linear projections and sorted
group average effects \citep{chernozhukov2025fisher}.

Another line of research evaluates and improves CATE
estimates.
This includes model selection and combination
\citep{rolling2014model,rolling2019combining}, as well as
prediction-error assessment using influence functions
\citep{alaa2019validating} or matching
\citep{gao2021assessment}.
Rank-weighted average treatment effects provide a framework
for evaluating and testing the quality of treatment
prioritization rules \citep{yadlowsky2025evaluating}.
Calibration has been studied through error estimation and
inference \citep{xu2022calibration} and through recalibration
of fitted predictions \citep{van2023causal}.
For binary outcomes in randomized trials,
\citet{sadatsafavi2026nonparametric} develop nonparametric
calibration tests for treatment-effect predictions.
Calibration concerns agreement between predictions and
average treatment effects conditional on the predicted values;
it does not by itself establish accuracy across all
covariate profiles.

When data from an independent randomized trial are available, CATE Assessment via Fitness Evaluation (CAFE)
\citep{cui2026assessing} assesses
a CATE estimator trained on observational data using the RCT as an external benchmark.
It compares fitted CATE predictions with group-level
treatment-effect estimates from the randomized sample,
with theoretical guarantees under both the null and
alternative hypotheses.

Theoretical guarantees for many CATE estimators, including
convergence rates and asymptotic distributions, are established
under strong overlap, which requires the propensity score to be
uniformly bounded away from zero and one
\citep{wager2018estimation,nie2021quasi}.
In observational applications, however, limited treatment access
and clinical selection may make treatment uncommon overall and
particularly unlikely for patients with certain covariate profiles.
Such settings can exhibit substantial treatment-control imbalance, making strong overlap difficult to justify.
To our knowledge, a formal goodness-of-fit test for CATE
estimates using a single dataset, with theoretical guarantees
that do not require strong overlap, has been lacking.

Motivated by this gap, MATE takes advantage of the typically larger control
pool by matching treated assessment observations to controls with similar
estimated baseline values.
This construction controls baseline mean differences between
matched units, allowing their outcome contrasts to be compared
with CATE estimates at the treated covariate values.
Under proper regularity conditions, we establish asymptotic
validity and consistency against detectable alternatives without
requiring strong overlap.
Although motivated by settings with abundant controls, MATE also
accommodates balanced samples and samples with more treated than
control observations through appropriate sample allocation, and applies to randomized trials as well.

Beyond global goodness-of-fit, applications may require assessing the reliability of CATE estimates for patients with a prespecified clinical profile. This concern is also relevant to fairness in individualized treatment decision-making, as discrepancies affecting patients with particular characteristics may remain undetected by a global assessment yet matter for their treatment decisions. We therefore develop Matching-based Local Assessment of Treatment Effect estimators (M-LATE), which assesses the fitted CATE at a prespecified covariate point.

Our contributions are threefold. First, to our knowledge, MATE provides the first GoF test for evaluating CATE estimates using a single observational dataset. It assesses whether an estimator attains a prespecified benchmark rate of convergence and accommodates both continuous and binary outcomes, providing a formal basis for assessing the reliability of CATE estimates used to guide treatment decisions. Second, we establish asymptotic validity and consistency against detectable alternatives without requiring strong overlap, while allowing the treatment-arm sample sizes to grow at different rates. These guarantees support assessment in observational studies with substantial treatment imbalance. Third, M-LATE extends the framework to targeted local assessment, with corresponding validity and consistency guarantees, enabling researchers to examine the reliability of CATE estimates for patients with particular clinical characteristics.

\section{Setup}
\label{sec:setup}

We adopt the potential-outcomes framework of \citet{rubin1974estimating}. For each unit \(i=1,\ldots,n\), let \(X_i\in\mathcal{X}\subseteq\mathbb{R}^p\) denote pretreatment covariates, \(A_i\in\{0,1\}\) the treatment indicator, and \(Y_i(1)\) and \(Y_i(0)\) the potential outcomes under treatment and control. The observed outcome is \(Y_i=A_iY_i(1)+(1-A_i)Y_i(0)\), and the observed data are \(\mathcal{D}_n=\{(X_i,A_i,Y_i):i=1,\ldots,n\}\). The observations are independent across units. We assume the stable unit treatment value assumption (SUTVA), so that there is no interference and each treatment level corresponds to a well-defined potential outcome.

Let \(\mu_a(x)=\mathbb{E}\{Y_i(a)\mid X_i=x\}\) for \(a\in\{0,1\}\). The CATE is
\[
\tau(x)
=
\mathbb{E}\{Y_i(1)-Y_i(0)\mid X_i=x\}
=
\mu_1(x)-\mu_0(x).
\]
Let \(e(x)=\mathbb{P}(A_i=1\mid X_i=x)\) denote the
propensity score.
We assume the weak overlap condition \(0<e(x)<1\) for all
\(x\in\mathcal{X}\).
Our method and its theoretical guarantees require no stronger
overlap condition, i.e., the propensity score need
not be uniformly bounded away from zero and one.

For identification from observational data, we impose the following standard assumption.
\begin{assumption}[Unconfoundedness]
\label{assump:unconfoundedness}
Conditional on the observed covariates, treatment assignment is independent of the potential outcomes, that is, \(\{Y_i(0),Y_i(1)\}\perp\!\!\!\perp A_i\mid X_i\).
\end{assumption}
Under these conditions, \(\mu_a(x)=\mathbb{E}(Y_i\mid A_i=a,X_i=x)\), so that the CATE is identified from the observed data.
For continuous outcomes, we use the arm-specific regression model \(Y_i(a)=\mu_a(X_i)+\varepsilon_{i,a}\) for \(a\in\{0,1\}\). Across units, \((\varepsilon_{i,0},\varepsilon_{i,1})\) are i.i.d.\ and independent of \(X_i\), with \(\mathbb{E}(\varepsilon_{i,a})=0\) and $\operatorname{Var}(\varepsilon_{i,a})=\sigma_a^2 <\infty $. We write \(\sigma^2=\sigma_1^2+\sigma_0^2\).
Let \(n_t=\sum_{i=1}^n A_i\) and \(n_c=\sum_{i=1}^n(1-A_i)\) denote the numbers of treated and control units. Motivated by observational studies with abundant control data, we focus on settings in which control observations substantially outnumber treated observations, allowing the two sample sizes to grow at different rates. The method is presented below for this setting; sample allocation and adaptations to other treatment-arm configurations are discussed in Section~\ref{subsec:sample_allocation}.

A candidate CATE estimator fitted on \(\mathcal{D}_n\) is denoted by \(\widehat{\tau}_{\mathcal{D}_n}:\mathcal{X}\rightarrow\mathbb{R}\). We write \(\widehat{\tau}=\widehat{\tau}_{\mathcal{D}_n}\) when the dependence on the data is clear.
Write \(P_X\) for the marginal distribution of \(X\), with \(P_X(M)=\mathbb{P}(X\in M)\) for measurable \(M\subseteq\mathcal{X}\), and use \(\|f\|_\infty=\sup_{x\in\mathcal{X}}|f(x)|\) for the sup norm.

\section{Matching-based Assessment of Treatment Effect Estimators}
\label{sec:proposed-method}

\subsection{MATE for Continuous Outcomes}
\label{subsec:MATE_conti}

Our goal is to test whether a fitted CATE estimator attains a prespecified benchmark rate of uniform convergence. Let \(r_n>0\), with \(r_n\to0\), denote this benchmark rate. Under standard regularity conditions on a compact covariate domain, examples include \(r_n=n^{-1/2}\) for fixed-dimensional parametric estimators and \(r_n=(\log n/n)^{2/5}\) for one-dimensional local linear kernel regression with a suitable bandwidth choice. We consider
\begin{equation}
\label{eq:null-hypothesis}
H_0:
\left\|\widehat{\tau}_{\mathcal D_n}-\tau\right\|_\infty
=O_p(r_n).
\end{equation}
The alternatives of interest exhibit a discrepancy exceeding this benchmark on a region of nonvanishing probability mass. For a fixed \(c\in(0,1)\), we consider
\begin{equation}
\label{eq:alternative-hypothesis}
\begin{aligned}
H_1:\quad
&\text{there exists a measurable }\mathcal R_n\subseteq\mathcal X
\text{ such that}\\
&\mathbb P\{P_X(\mathcal R_n)\ge c\}\longrightarrow1,
\qquad
\inf_{x\in\mathcal R_n}
\frac{|\widehat{\tau}_{\mathcal D_n}(x)-\tau(x)|}{r_n}
\overset{p}{\longrightarrow}\infty.
\end{aligned}
\end{equation}
Here $\mathcal R_n$ may depend on the fitting sample $\mathcal D_n$ and any randomization used in estimation. As a random region, it is assumed to be jointly measurable in these random inputs and the covariate argument $x\in\mathcal X$.

We propose Matching-based Assessment of Treatment Effect estimators (MATE), which combines sample splitting, matching, and grouping to assess these hypotheses. We first describe the construction for continuous outcomes and then provide its binary-outcome counterpart in Section~\ref{subsec:mate_binary}.
MATE compares candidate CATE estimates with matched outcome contrasts from a separate assessment sample. The procedure consists of the following steps.

\begin{enumerate}

\item \textbf{Sample splitting and estimation.}
Independently draw disjoint training and assessment subsamples, \(\mathcal D_{n_1}\) and \(\mathcal D_{n_2}\), from the observed data. Let \(\mathcal I_\ell\) index \(\mathcal D_{n_\ell}\), and define
\(\mathcal I_{\ell,t}=\{i\in\mathcal I_\ell:A_i=1\}\) and
\(\mathcal I_{\ell,c}=\{i\in\mathcal I_\ell:A_i=0\}\),
with sizes \(n_{\ell,t}\) and \(n_{\ell,c}\), for \(\ell=1,2\).
Using the training sample, fit the candidate estimator
\(\widehat\tau=\widehat\tau_{\mathcal D_{n_1}}\), the control response estimator \(\widehat\mu_0\), and the error variance estimators \(\widehat\sigma_1^2\) and \(\widehat\sigma_0^2\).
Write \(\widehat\sigma^2=\widehat\sigma_1^2+\widehat\sigma_0^2\).

\item \textbf{Matching.}
With \(n_{2,c}\ge n_{2,t}\), match each treated assessment unit \(i\in\mathcal I_{2,t}\) to a control unit \(j_i\in\mathcal I_{2,c}\) without replacement, using the distance
\(d_{ij}=|\widehat\mu_0(X_i)-\widehat\mu_0(X_j)|\).
Define the matched outcome contrast as \(D_i=Y_i-Y_{j_i}\).

\item \textbf{Grouping.}
Partition the treated assessment units into \(K_n\)
nonempty disjoint groups \(G_1,\ldots,G_{K_n}\), with
\(n_{2,t,k}=|G_k|\).
The grouping rule may depend on the training data and the covariates in the assessment sample, but not on the assessment outcomes.
Possible constructions are described in
Section~\ref{subsec:group-construction}.

\end{enumerate}

Define the matched residual \(W_i=D_i-\widehat\tau(X_i)\).
Under the continuous-outcome model in Section~\ref{sec:setup},
\begin{equation}
\label{eq:matched-contrast-decomposition}
W_i
=
\{\tau(X_i)-\widehat\tau(X_i)\}
+
\{\mu_0(X_i)-\mu_0(X_{j_i})\}
+
\varepsilon_{i,1}-\varepsilon_{j_i,0}.
\end{equation}
Matching on \(\widehat\mu_0\) targets the baseline difference in the second term, so that accurate estimation and matching make \(D_i\) a noisy proxy for \(\tau(X_i)\).
An abundant control sample provides a large pool of candidate matches with similar baseline responses, making this construction particularly useful when controls substantially outnumber treated observations.
Matching without replacement avoids repeated use of the same control outcome.

Let \(\overline W_k=n_{2,t,k}^{-1}\sum_{i\in G_k}W_i\).
The groupwise statistics and the MATE statistic are
\begin{equation}
\label{eq:MATE-statistic}
T_k
=
\frac{\overline W_k}
{\sqrt{\widehat\sigma^2/n_{2,t,k}}},
\qquad
T_{\mathrm{MATE}}
=
\max_{1\le k\le K_n}|T_k|.
\end{equation}
Let \(Q_K=\max_{1\le k\le K}|Z_k|\), where the \(Z_k\)'s are independent standard normal variables independent of the data.
Using the reference distribution \(Q_{K_n}\), the MATE \(p\)-value is
\begin{equation}
\label{eq:MATE-pvalue}
p_{\mathrm{MATE}}
=
1-\{2\Phi(T_{\mathrm{MATE}})-1\}^{K_n},
\end{equation}
where \(\Phi\) is the standard normal distribution function.
We reject \(H_0\) at significance level \(\alpha\) when \(p_{\mathrm{MATE}}\le\alpha\).
The asymptotic validity and consistency of this procedure are established in Section~\ref{sec:theory}.

\begin{remark}[Matching implementation]
Matching may be implemented by sequential nearest-neighbor matching without replacement or by optimal one-to-one matching that minimizes the total score distance.
The theoretical results apply to either construction when the stated matching-accuracy conditions hold.
\end{remark}

\subsection{MATE for Binary Outcomes}
\label{subsec:mate_binary}

Binary outcomes arise frequently in observational studies, for example, indicators of whether an individual voted, experienced a clinical event, or responded to a treatment.
We therefore provide a binary-outcome version of MATE for such settings. For binary outcomes, let \(p_a(x)=\mathbb P\{Y_i(a)=1\mid X_i=x\}\), for \(a\in\{0,1\}\).
Then \(\tau(x)=p_1(x)-p_0(x)\) and \(\mu_0(x)=p_0(x)\).
The sample-splitting, matching, and grouping steps remain unchanged, with \(\widehat p_0\) used as the matching score.

Estimate \(p_0\) and \(p_1\) from the training sample; these auxiliary regressions can be fitted separately from the candidate CATE estimator.
For Bernoulli outcomes, the conditional variance \(p_a(x)\{1-p_a(x)\}\) generally varies with \(x\) but is determined by the response probability, so no separate variance model is required.
For each matched pair, retain \(D_i=Y_i-Y_{j_i}\) and \(W_i=D_i-\widehat\tau(X_i)\), and estimate its conditional variance by
\begin{equation}
\label{eq:binary-pair-variance}
\widehat v_i
=
\widehat p_1(X_i)\{1-\widehat p_1(X_i)\}
+
\widehat p_0(X_{j_i})\{1-\widehat p_0(X_{j_i})\}.
\end{equation}
Thus, \(\widehat p_0\) is used for both matching and variance estimation, whereas \(\widehat p_1\) is needed only for variance estimation.
Writing \(\widehat V_k=\sum_{i\in G_k}\widehat v_i\), define
\begin{equation}
\label{eq:binary-MATE-statistic}
T_k^{\mathrm{bin}}
=
\frac{\sum_{i\in G_k}W_i}{\sqrt{\widehat V_k}},
\qquad
T_{\mathrm{MATE}}^{\mathrm{bin}}
=
\max_{1\le k\le K_n}|T_k^{\mathrm{bin}}|.
\end{equation}
The corresponding \(p\)-value \(p_{\mathrm{MATE}}^{\mathrm{bin}}\) is obtained from~\eqref{eq:MATE-pvalue} by replacing \(T_{\mathrm{MATE}}\) with \(T_{\mathrm{MATE}}^{\mathrm{bin}}\).

\begin{remark}[Variance construction under the null]
When treated training observations are limited, an alternative uses the identity \(p_1(x)=p_0(x)+\tau(x)\) to construct the variance from \(\widehat p_0\) and \(\widehat\tau\).
For a fixed \(\delta\in(0,1/2)\), let
\(\Pi_\delta(u)=\min\{1-\delta,\max(\delta,u)\}\), and define
\[
\widetilde p_0(x)=\Pi_\delta\{\widehat p_0(x)\},
\qquad
\widetilde p_{1}(x)
=
\Pi_\delta\{\widehat p_0(x)+\widehat\tau(x)\}.
\]
These functions replace \(\widehat p_0\) and \(\widehat p_1\), respectively, in~\eqref{eq:binary-pair-variance}.
The corresponding validity conditions are given in Appendix~\ref{supp:sec:binary-theory}.
\end{remark}

\subsection{Group Construction and Sample Allocation}
\label{subsec:group-construction}
\label{subsec:sample_allocation}

Grouping helps reveal systematic prediction errors that may be obscured by averaging over the entire assessment sample.
For valid calibration, the grouping rule must not depend on the outcomes in the assessment sample.
Subject to this restriction, one option is to form groups using empirical quantiles of the fitted control response $\widehat\mu_0(X_i)$; another uses empirical quantiles of the estimated CATE $\widehat\tau(X_i)$.
Groups may also be constructed jointly from $(\widehat\mu_0(X_i),\widehat\tau(X_i))$.

The number of groups $K_n$ may increase with the sample size subject to the minimum-group-size condition in Assumption~\ref{assump:group-size}. For groups of comparable sizes, this condition requires $K_n=o(n_{2,t}^{1/3})$. In our numerical studies, $K_n$ near $\lfloor n_{2,t}^{1/3}\rfloor$ tended to work well, providing a practical guideline for choosing the number of groups in finite samples.

The four subsamples serve distinct purposes.
The \(n_{1,t}\) treated and \(n_{1,c}\) control training observations support estimation of the candidate CATE and nuisance functions.
The \(n_{2,t}\) treated assessment observations provide the evaluation points, while the \(n_{2,c}\) control assessment observations form the matching pool.
The training sample size $n_1$ should be sufficiently large relative to \(n_{2,t}\) to meet the estimation-rate conditions, and the control assessment sample size $n_{2,c}$ should be sufficiently large relative to
\(n_{2,t}\) to meet the matching-accuracy condition. These requirements concern the selected subsample sizes and impose no fixed ratio between \(n_t\) and \(n_c\) in the original data.

In practice, we first choose the four subsample sizes subject to \(n_{1,t}+n_{2,t}\le n_t\) and \(n_{1,c}+n_{2,c}\le n_c\).
The training allocation approximately preserves \(n_{1,t}/n_{1,c}\approx n_t/n_c\), so that the candidate estimator is fitted under a treatment--control composition similar to that of the original data.

When controls are more abundant, we choose \(n_{2,t}\) substantially smaller than \(n_{2,c}\), as in the construction above.
For approximately balanced data, we likewise select a smaller treated assessment sample and a larger control matching pool.
When treated observations are more abundant, we reverse the allocation, choosing \(n_{2,c}\) substantially smaller than \(n_{2,t}\).
In this case, control assessment observations serve as evaluation points and are matched to treated observations using \(\widehat\mu_1\), with outcome contrasts oriented as treatment minus control.

Once the four sizes have been chosen, we randomly draw disjoint training and assessment subsamples of the specified sizes within each arm.
These considerations guide sample allocation in practice; the precise rate conditions are stated in Section~\ref{sec:theory}.

\section{Theoretical Properties}
\label{sec:theory}

\subsection{Asymptotic Validity under the Null}
\label{subsec:null-theory}

We establish asymptotic validity under the null and consistency under the alternative.
Throughout, we assume \(n_{2,t}\to\infty\), with the remaining subsample sizes satisfying the conditions below.
Proofs and additional conditions for binary outcomes are given in Appendices~\ref{supp:sec:continuous-theory} and~\ref{supp:sec:binary-theory}.
We first give the regularity conditions for continuous outcomes.

\begin{assumption}[Convergence rate of the control response estimator]
\label{assump:mu0-rate}
The estimator \(\widehat\mu_0\) satisfies
\(\|\widehat\mu_0-\mu_0\|_\infty
=o_p\{(n_{2,t}\log n_{2,t})^{-1/2}\}\).
\end{assumption}

\begin{assumption}[Matching accuracy]
\label{assump:continuous-matching}
There exists a positive deterministic sequence \(b_{n_{2,c}}\) such that $\max_{i\in\mathcal I_{2,t}}
|\widehat\mu_0(X_i)-\widehat\mu_0(X_{j_i})|
=O_p(b_{n_{2,c}})$, where \(b_{n_{2,c}}=o\{(n_{2,t}\log n_{2,t})^{-1/2}\}\).
\end{assumption}

\begin{assumption}[Finite fourth moments]
\label{assump:error-moment}
For \(a\in\{0,1\}\), \(\mathbb E(|\varepsilon_{i,a}|^4)<\infty\).
\end{assumption}

\begin{assumption}[Convergence rate of the variance estimator]
\label{assump:variance-rate}
The variance estimator satisfies
\(|\widehat\sigma^2-\sigma^2|
=o_p\{(\log n_{2,t})^{-1}\}\).
\end{assumption}

\begin{assumption}[Sufficient group sizes]
\label{assump:group-size}
There exists a positive deterministic sequence \(\ell_{n_{2,t}}\) such that
\(\ell_{n_{2,t}}=\omega(n_{2,t}^{2/3})\) and $\mathbb P\left\{
\min_{1\leq k\leq K_n}n_{2,t,k}\geq\ell_{n_{2,t}}
\right\}\longrightarrow1.$

\end{assumption}

Assumptions~\ref{assump:mu0-rate} and \ref{assump:continuous-matching} control the baseline mismatch in the matched contrasts.
The moment and variance conditions support normal approximation.
Assumption~\ref{assump:group-size} allows \(K_n\) to increase while ensuring sufficiently many observations in each group; in particular, \(K_n\leq n_{2,t}/\ell_{n_{2,t}}\) with probability tending to one.

\begin{theorem}[Asymptotic validity under the null]
\label{thm:continuous-null}
Under \(H_0\) and the continuous-outcome setting in Section~\ref{sec:setup}, suppose that Assumptions~\ref{assump:unconfoundedness}--\ref{assump:group-size} hold.
If \(r_{n_1}=o\{(n_{2,t}\log n_{2,t})^{-1/2}\}\), then $p_{\mathrm{MATE}}
\overset{d}{\longrightarrow}\operatorname{Unif}(0,1).$
\end{theorem}

For any fixed \(\alpha\in(0,1)\), rejecting when \(p_{\mathrm{MATE}}\leq\alpha\) therefore yields an asymptotic level-\(\alpha\) test.
The rate requirements relate estimation and matching accuracy to the treated assessment sample size.
For example, when \(r_{n_1}\asymp n_1^{-1/2}\), the benchmark-rate condition becomes \(n_{2,t}\log n_{2,t}=o(n_1)\).

A similar null-validity result holds for binary outcomes. The binary conditions require greater accuracy for \(\widehat p_0\) than for \(\widehat p_1\), reflecting the additional role of \(\widehat p_0\) in controlling matching bias.

\begin{corollary}[Asymptotic validity for binary outcomes]
\label{cor:binary-null}
Under \(H_0\), suppose that Assumptions~\ref{assump:unconfoundedness} and \ref{assump:group-size} hold, together with the binary-outcome conditions in Appendix~\ref{supp:sec:binary-theory}.
If \(r_{n_1}=o\{(n_{2,t}\log n_{2,t})^{-1/2}\}\), then $p_{\mathrm{MATE}}^{\mathrm{bin}}
\overset{d}{\longrightarrow}\operatorname{Unif}(0,1).$
\end{corollary}

\subsection{Consistency under the Alternative}
\label{subsec:alternative-theory}

Let \(d_n(x)=\widehat\tau(x)-\tau(x)\) denote the estimation discrepancy.
The following conditions ensure that a systematic discrepancy is captured by at least one assessment group.

\begin{assumption}[Systematic discrepancy]
\label{assump:alternative-discrepancy}
Under \(H_1\), there exist a measurable region
\(\mathcal R_n\subseteq\mathcal X\) and a sign
\(s_n\in\{-1,1\}\) measurable with respect to the training sample
and any fitting randomization, such that
$\mathbb P\left\{
P_X(\mathcal R_n)\geq c,\quad
\inf_{x\in\mathcal R_n}s_n d_n(x)\geq\kappa a_{n_1}
\right\}\longrightarrow1$,
for constants \(c\in(0,1)\) and \(\kappa>0\), and a positive
deterministic sequence \(a_{n_1}\to0\).
\end{assumption}

\begin{assumption}[Detection by grouping]
\label{assump:group-identifiability}
Write $N_k(\mathcal R_n)=\sum_{i\in G_k}\mathbf 1\{X_i\in\mathcal R_n\}$.
There exist a constant $\eta\in(0,1)$ and a group index $k^*\in\{1,\ldots,K_n\}$, measurable with respect to the training sample, the covariates and treatment indicators in the assessment sample, and any independent randomization used in the procedure, such that
\begin{equation*}
\mathbb P\left\{
\frac{n_{2,t,k^*}-N_{k^*}(\mathcal R_n)}
     {n_{2,t,k^*}}
\leq\eta
\right\}\longrightarrow1,
\qquad
\frac{\sum_{i\in G_{k^*}}[-s_n d_n(X_i)]_+}
     {n_{2,t,k^*}a_{n_1}}
\overset{p}{\longrightarrow}0,
\end{equation*}
where $[u]_+=\max(u,0)$.
\end{assumption}

Assumption~\ref{assump:alternative-discrepancy} requires a directionally coherent discrepancy over a region with nonvanishing probability mass.
Assumption~\ref{assump:group-identifiability} ensures that this region accounts for a nonvanishing fraction of at least one group and that opposite-signed discrepancies do not induce substantial cancellation.

\begin{theorem}[Consistency under the alternative]
\label{thm:continuous-power}
Under \(H_1\) and the continuous-outcome setting in Section~\ref{sec:setup}, suppose that Assumptions~\ref{assump:unconfoundedness}--\ref{assump:group-identifiability} hold.
If $a_{n_1}=\omega\{\sqrt{\log n_{2,t}}/n_{2,t}^{1/3}\}$, then $p_{\mathrm{MATE}}\overset{p}{\longrightarrow}0.$
\end{theorem}

Theorem~\ref{thm:continuous-power} yields power tending to one at any fixed significance level.
The separation condition accounts for the minimum group size and the number of comparisons through the maximum statistic.
Together with Theorem~\ref{thm:continuous-null}, if \(r_{n_1}=o\{(n_{2,t}\log n_{2,t})^{-1/2}\}\) and \(a_{n_1}=\omega\{\sqrt{\log n_{2,t}}/n_{2,t}^{1/3}\}\), under the respective assumptions, MATE has asymptotically valid size under \(H_0\) and is consistent under \(H_1\).

A similar consistency result holds for binary outcomes under the corresponding binary-outcome conditions in Appendix~\ref{supp:sec:binary-theory}.

\begin{corollary}[Consistency for binary outcomes]
\label{cor:binary-power}
Under \(H_1\), suppose that Assumptions~\ref{assump:unconfoundedness}, \ref{assump:group-size}, and \ref{assump:alternative-discrepancy}--\ref{assump:group-identifiability} hold, together with the binary-outcome conditions in Appendix~\ref{supp:sec:binary-theory}.
If \(a_{n_1}=\omega\{\sqrt{\log n_{2,t}}/n_{2,t}^{1/3}\}\), then $p_{\mathrm{MATE}}^{\mathrm{bin}}
\overset{p}{\longrightarrow}0.$
\end{corollary}

\section{Local Assessment of CATE Estimators}
\label{sec:local-assessment}

\subsection{Global and Local Assessment: Two Motivating Examples}
\label{subsec:local-motivation}

In addition to the overall performance of a CATE estimator, researchers may be interested in its accuracy for individuals with a particular covariate profile. In precision medicine, for example, a treatment effect
estimator may perform well overall yet be unreliable
for patients with characteristics $x_0$.
Such local inaccuracies may compromise treatment decisions
for these patients and raise concerns about fairness. This section develops Matching-based Local Assessment of Treatment Effect estimators (M-LATE) at a prespecified covariate value $x_0$.

We consider two prespecified candidate functions $\widetilde\tau$
to illustrate the distinction between global and local assessment.
Both examples use $B=500$ replications at the $5\%$ significance level.
In each replication, we generate $n_1+n_2=8000$ observations
and randomly split them within treatment arms into
$n_1=3000$ training observations and $n_2=5000$ assessment observations,
approximately preserving the treatment--control proportion,
with a marginal treated proportion of approximately 0.2.
The training sample is used to estimate the nuisance functions.
Detailed settings are provided in Appendix~\ref{supp:subsec:motivating-examples}.

\par
\begin{figure}[!t]
\centering

\includegraphics[width=\textwidth]
{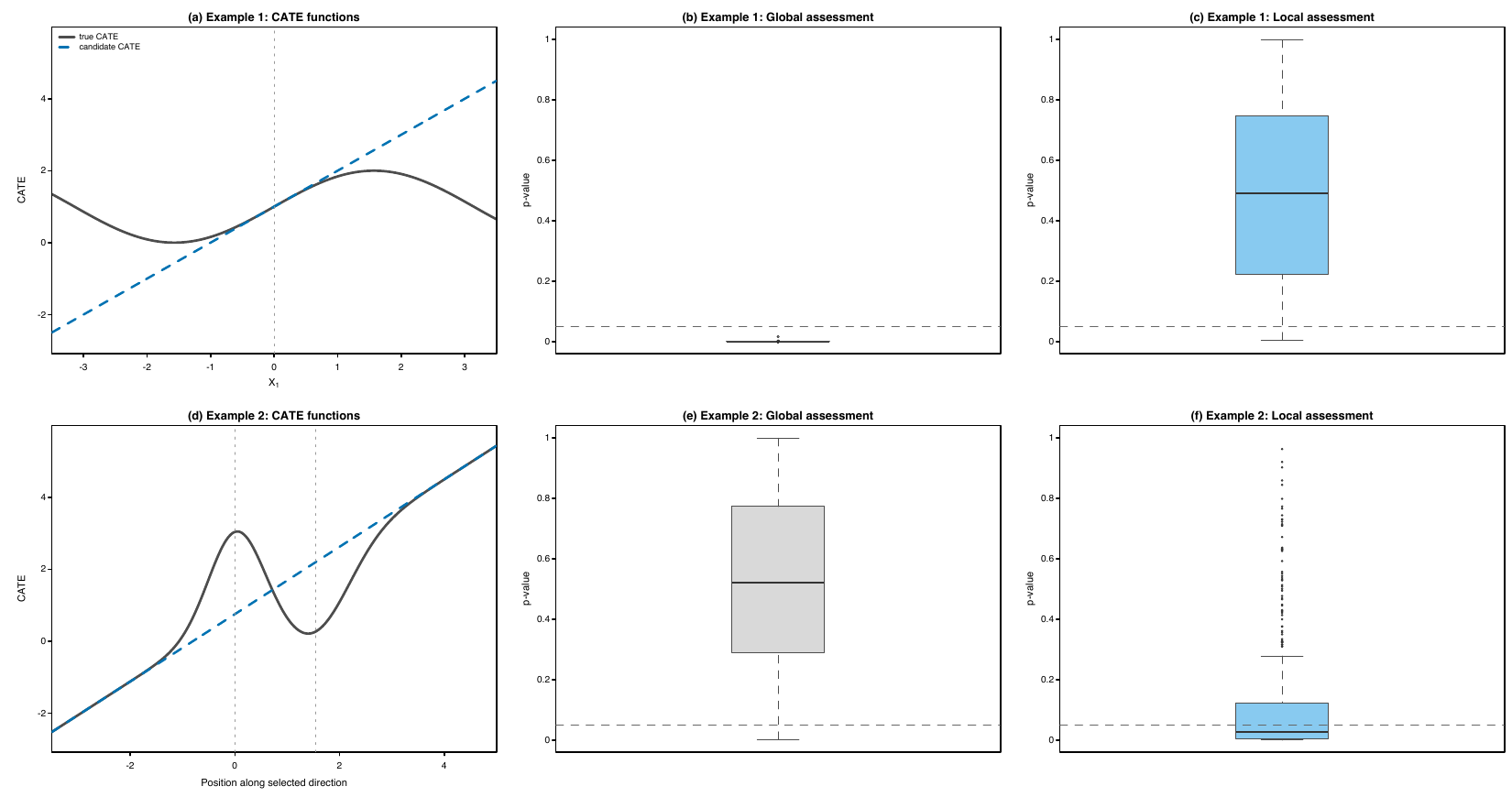}

\caption{Global and local assessments in the two motivating
examples. Panels (a)--(c) correspond to Example~1 and
panels (d)--(f) to Example~2. Each row shows the true and
candidate CATE functions, the MATE $p$-values, and the
M-LATE $p$-values, respectively. Dashed lines in the
$p$-value panels mark the $0.05$ significance level.}
\label{fig:local-motivation-examples}

\end{figure}

\noindent\textit{Example 1: Globally inadequate but locally accurate.}\enspace
Consider $\tau(x)
=
1+\sin(x_1)+0.5\sin(x_2)+0.3x_3+0.3x_4^2-0.2x_5.$ Let $\widetilde\tau$ be its first-order Taylor approximation at $x_0=(0,0,0,0,0)^\top \in\mathbb R^5$. The candidate is locally accurate but differs substantially from $\tau$ away from $x_0$. Global MATE rejects in all $500$ replications, whereas M-LATE rejects in $6.2\%$; see Fig.~\ref{fig:local-motivation-examples}(a)--(c).

\par\noindent\textit{Example 2: A localized discrepancy.}\enspace
Let $\widetilde\tau$ be a linear candidate and define
\begin{equation*}
\tau(x)
=
\widetilde\tau(x)+2.4K_+(x)-1.95K_-(x),
\qquad
K_\pm(x)
=
\exp\left\{-\frac{\|x-c_\pm\|^2}{2h_\pm^2}\right\}.
\end{equation*}
Here $K_+$ is centered at $x_0=(0.2,-0.2,0.1,-0.1,0.3)^\top$, while $K_-$ introduces an opposite-signed perturbation nearby. At the sample size considered, global MATE rejects in $4.8\%$ of the replications, whereas M-LATE at $x_0$ rejects in $60.6\%$; see Fig.~\ref{fig:local-motivation-examples}(d)--(f). Thus, a discrepancy near the target point can be more readily detected by a targeted local assessment.

\subsection{Local Testing Problem and M-LATE Procedure}
\label{subsec:local-testing-problem}
\label{subsec:local-procedure}

We work under the continuous-outcome setup in Section~\ref{sec:setup}, but shift the inferential target from uniform accuracy over the covariate space to accuracy at a prespecified $x_0\in\mathcal X$. Let $r_{n,\mathrm{loc}}>0$, with $r_{n,\mathrm{loc}}\to0$, denote a benchmark rate for local estimation. We consider
\begin{equation}
\label{eq:local-hypotheses}
\begin{aligned}
H_0^{\mathrm{loc}}(x_0)
&:\quad
\left|\widehat\tau_{\mathcal D_n}(x_0)-\tau(x_0)\right|
=
O_p(r_{n,\mathrm{loc}}),\\
H_1^{\mathrm{loc}}(x_0)
&:\quad
\frac{\left|\widehat\tau_{\mathcal D_n}(x_0)-\tau(x_0)\right|}
     {r_{n,\mathrm{loc}}}
\overset{p}{\longrightarrow}\infty.
\end{aligned}
\end{equation}

To test these hypotheses, M-LATE follows the
sample-splitting and matching construction of MATE, but bases the assessment on treated observations in the assessment sample within a neighborhood of $x_0$.

\begin{enumerate}

\item \textbf{Estimation.}
Using the training sample $\mathcal D_{n_1}$ from Section~\ref{sec:proposed-method}, fit the candidate CATE estimator $\widehat\tau$, the control response estimator $\widehat\mu_0$, and the variance estimators $\widehat\sigma_1^2$ and $\widehat\sigma_0^2$.

\item \textbf{Local selection.}
For a radius $\rho_n>0$, define $B(x_0,\rho_n)=\{x\in\mathcal X:\|x-x_0\|\leq\rho_n\}$. The treated assessment observations in this neighborhood are indexed by $\mathcal I_{\rho_n}(x_0)=\{i\in\mathcal I_{2,t}:X_i\in B(x_0,\rho_n)\}$, with $n_{\rho_n}=|\mathcal I_{\rho_n}(x_0)|$.

\item \textbf{Matching.}
Let $k\geq1$ be a fixed integer. For each $i\in\mathcal I_{\rho_n}(x_0)$, select $k$ controls $j_{i,1},\ldots,j_{i,k}$ from the full control pool $\mathcal I_{2,c}$ in the assessment sample using the distance $|\widehat\mu_0(X_i)-\widehat\mu_0(X_j)|$,
without replacement. Define the matched contrast by $D_i^{\mathrm{loc}}=Y_i-k^{-1}\sum_{m=1}^kY_{j_{i,m}}$.

\end{enumerate}

For each $i\in\mathcal I_{\rho_n}(x_0)$, let $W_i^{\mathrm{loc}}=D_i^{\mathrm{loc}}-\widehat\tau(X_i)$. Write $\sigma_{\mathrm{loc}}^2=\sigma_1^2+\sigma_0^2/k$ and $\widehat\sigma_{\mathrm{loc}}^2=\widehat\sigma_1^2+\widehat\sigma_0^2/k$. The M-LATE statistic is
\begin{equation}
\label{eq:local-statistic}
T_{\mathrm{M\text{-}LATE}}(x_0)
=
\frac{
\displaystyle\sum_{i\in\mathcal I_{\rho_n}(x_0)}W_i^{\mathrm{loc}}
}{
\sqrt{n_{\rho_n}\widehat\sigma_{\mathrm{loc}}^2}
}.
\end{equation}
The corresponding two-sided $p$-value is
\begin{equation}
\label{eq:local-pvalue}
p_{\mathrm{M\text{-}LATE}}(x_0)
=
2\left[1-\Phi\left\{|T_{\mathrm{M\text{-}LATE}}(x_0)|\right\}\right].
\end{equation}
We reject $H_0^{\mathrm{loc}}(x_0)$ at significance level $\alpha$ when $p_{\mathrm{M\text{-}LATE}}(x_0)\leq\alpha$. The choice of $\rho_n$ is discussed in Remark~\ref{rem:local-radius}.

\subsection{Theoretical Properties of M-LATE}
\label{subsec:local-theory}

The local regularity conditions require Lipschitz bounds relative to $x_0$ for both $\tau$ and $\widehat\tau$, with a stochastically bounded Lipschitz constant for the latter. They also require the uniform estimation error of $\widehat\mu_0$ and the maximum matching distance in $\widehat\mu_0$ to be negligible at the $n_{\rho_n}^{-1/2}$ scale, together with $\widehat\sigma_{\mathrm{loc}}^2\overset{p}{\longrightarrow}\sigma_{\mathrm{loc}}^2$. Precise conditions and proofs are provided in Appendix~\ref{supp:sec:local-theory}.

\begin{theorem}[Asymptotic validity under the local null]
\label{thm:local-null}
Under $H_0^{\mathrm{loc}}(x_0)$ and the continuous-outcome setup in Section~\ref{sec:setup}, suppose that Assumptions~\ref{assump:unconfoundedness} and \ref{assump:error-moment} hold, together with the local regularity conditions in Appendix~\ref{supp:sec:local-theory}. If $n_{\rho_n}\overset{p}{\longrightarrow}\infty$, $\sqrt{n_{\rho_n}}\rho_n\overset{p}{\longrightarrow}0$, and $\sqrt{n_{\rho_n}}r_{n_1,\mathrm{loc}}\overset{p}{\longrightarrow}0$, then $T_{\mathrm{M\text{-}LATE}}(x_0)\overset{d}{\longrightarrow}N(0,1)$ and $p_{\mathrm{M\text{-}LATE}}(x_0)\overset{d}{\longrightarrow}\operatorname{Unif}(0,1)$.
\end{theorem}

Thus, M-LATE has asymptotic level $\alpha$. The benchmark-rate condition relates training accuracy to the number of observations used for local assessment.

For consistency under $H_1^{\mathrm{loc}}(x_0)$, we additionally require separation at the target point: for some constant $\kappa>0$ and positive deterministic sequence $a_{n_1,\mathrm{loc}}\to0$,
\begin{equation}
\label{eq:local-separation}
\mathbb P\left\{
\left|\widehat\tau(x_0)-\tau(x_0)\right|
\geq \kappa a_{n_1,\mathrm{loc}}
\right\}
\longrightarrow1.
\end{equation}

\begin{theorem}[Consistency under the local alternative]
\label{thm:local-power}
Under $H_1^{\mathrm{loc}}(x_0)$ and the continuous-outcome setup in Section~\ref{sec:setup}, suppose that Assumptions~\ref{assump:unconfoundedness} and \ref{assump:error-moment} hold, together with the local regularity conditions in Appendix~\ref{supp:sec:local-theory} and \eqref{eq:local-separation}. If $n_{\rho_n}\overset{p}{\longrightarrow}\infty$, $\sqrt{n_{\rho_n}}\rho_n\overset{p}{\longrightarrow}0$, and $\sqrt{n_{\rho_n}}a_{n_1,\mathrm{loc}}\overset{p}{\longrightarrow}\infty$, then $p_{\mathrm{M\text{-}LATE}}(x_0)\overset{p}{\longrightarrow}0$.
\end{theorem}

The separation condition ensures that the discrepancy at $x_0$ dominates the local stochastic scale $n_{\rho_n}^{-1/2}$ and M-LATE has power tending to one.

\begin{remark}[Choice of the neighborhood radius]
\label{rem:local-radius}
The radius $\rho_n$ balances localization and the number of treated observations available for assessment. Let $f_t$ denote the conditional density of $X$ given $A=1$, and let $V_p$ be the volume of the unit Euclidean ball in $\mathbb R^p$. Suppose that $x_0$ is an interior point of $\mathcal X$, that $f_t$ is continuous in a neighborhood of $x_0$, and that $f_t(x_0)>0$.
For a deterministic sequence $\rho_n\to0$, define $p_{\rho_n}(x_0)=\mathbb P\{X\in B(x_0,\rho_n)\mid A=1\}$. Then $p_{\rho_n}(x_0)=V_pf_t(x_0)\rho_n^p\{1+o(1)\}$ and, conditional on $n_{2,t}$, $n_{\rho_n}\sim\operatorname{Binomial}\{n_{2,t},p_{\rho_n}(x_0)\}$. If
\begin{equation*}
n_{2,t}^{-1/p}
\prec \rho_n
\prec n_{2,t}^{-1/(p+2)},
\end{equation*}
then $n_{\rho_n}/\{n_{2,t}V_pf_t(x_0)\rho_n^p\}\overset{p}{\longrightarrow}1$. Consequently, $n_{\rho_n}\overset{p}{\longrightarrow}\infty$ and $\sqrt{n_{\rho_n}}\rho_n\overset{p}{\longrightarrow}0$. This range therefore satisfies the neighborhood-size and localization conditions in Theorems~\ref{thm:local-null} and \ref{thm:local-power}.
\end{remark}

\section{Simulation Studies}
\label{sec:simulation}

\subsection{Global Assessment}
\label{subsec:global-simulation}

We examine the finite-sample performance of global MATE across six settings that vary in dimension, response structure, and the availability of effect modifiers to the candidate learners.

\par\noindent\textit{Simulation setup.}\enspace
For each replication, we generate $n_1+n_2=2500$ observations.
Following the sample-allocation principles in
Section~\ref{subsec:sample_allocation}, we randomly split them within treatment arms into a training sample of size $n_1=2000$ and an assessment sample of size $n_2=500$,
approximately preserving the treatment--control proportion.
Treatment is assigned according to $e(X)=\operatorname{expit}\{\alpha_0+0.3X_1-0.2X_2+0.2X_3\}$, where $\alpha_0$ is calibrated to yield a marginal treated proportion of approximately $0.2$.
Outcomes follow the model in Section~\ref{sec:setup}, with independent standard normal errors and $\sigma_0^2=\sigma_1^2=1$.
The training sample is used to fit the candidate CATE estimators and nuisance functions.
We estimate $\mu_0$ by XGBoost using training controls and the error variances using five-fold cross-fitted XGBoost residuals within each arm.
MATE nuisance estimation uses all covariates.
On the assessment sample, treated observations are matched one-to-one without replacement to controls using $\widehat\mu_0$.

In the low-dimensional settings, we assess T-, X-, and R-learners based on linear regression and XGBoost (XGB), together with causal forest (CF).
In the moderately high-dimensional settings, the linear learners are replaced by their Lasso-based counterparts.
Each experiment is replicated $B=500$ times, and rejection frequencies are computed at the $5\%$ significance level.
For each case, we report one representative grouping configuration; additional results are provided in Appendix~\ref{supp:subsec:global-simulations}.

\begin{remark}[Sensitivity to sample splitting]
Random sample splitting can yield different $p$-values, and hence
different testing decisions, for the same dataset.
To address this possible sensitivity, we consider an extension that combines parametric bootstrap calibration \citep{efron1979bootstrap} with
aggregation across splits, at the cost of additional computation.
In our experiments, the conclusions were shown to be robust to the choice
of split, so we use a single training--assessment split per repetition.
When computational resources permit, particularly for smaller datasets,
the bootstrap extension offers an alternative; its implementation
and illustrative results are provided in Appendix~\ref{supp:sec:bootstrap-calibration}.
These comparisons support the use of single-split analyses for the
main conclusions, while showing that bootstrap calibration can
make the evidence of lack of fit more pronounced in some settings.
\end{remark}

\par\noindent\textit{Case 1: Low-dimensional linear setting.}\enspace
Let $X\sim N_5(0,I_5)$, with $\mu_0(X)=1+X_1+0.5X_2-X_3+0.5X_4+0.25X_5$ and $\tau(X)=0.5+X_1-0.5X_2+0.3X_3+0.2X_4-0.2X_5$.
All five covariates are available to the candidate learners, providing a linear benchmark for assessing finite-sample calibration.
MATE uses $\widehat\mu_0$-based grouping with $K_n=4$.

\par\noindent\textit{Case 2: An omitted linear effect modifier.}\enspace
Let $X_j\stackrel{\mathrm{iid}}{\sim}\operatorname{Unif}(-1,1)$, $j=1,\ldots,5$, with $\mu_0$ as in Case~1 and $\tau(X)=0.5+1.5X_1-0.5X_2+0.3X_3+0.2X_4-0.2X_5$.
The candidate CATE estimators all omit $X_1$, whose linear contribution to the treatment effect extends across the covariate space. In both Cases~2 and~3, MATE's nuisance quantities are estimated using all five covariates, including $X_1$.
We use $\widehat\mu_0$-based grouping with $K_n=4$.

\par\noindent\textit{Case 3: An omitted threshold effect.}\enspace
Let $X\sim N_5(0,I_5)$, with $\mu_0(X)=1+1.2X_1+0.5X_2-X_3+0.5X_4+0.25X_5$ and $\tau(X)=0.5+0.5X_2+0.2X_4-0.2X_5+\mathbf{1}\{X_1>0.5\}$.
The candidate CATE estimators again omit $X_1$ and therefore cannot represent the threshold effect, which is active only when $X_1>0.5$.
MATE uses a $2\times2$ joint partition based on $(\widehat\mu_0,\widehat\tau)$.

\par\noindent\textit{Case 4: Low-dimensional nonlinear setting.}\enspace
Let $X\sim N_5(0,I_5)$, with $\mu_0(X)=2\sin(X_1)+X_2^2+X_3X_4$ and $\tau(X)=1+1.5\sin(X_1X_2)+(X_3^2-1)-0.5X_5$.
We use $\widehat\tau$-based grouping with $K_n=5$.

\par\noindent\textit{Case 5: Moderately high-dimensional sparse linear setting.}\enspace
Let $X\sim N_{200}(0,I_{200})$, with $\mu_0(X)=1+X_1+0.5X_2-X_3+0.5X_4$ and $\tau(X)=0.5+X_1-0.5X_2+0.3X_5$.
Only a small subset of the $200$ covariates contributes to the response surfaces.
MATE uses $\widehat\mu_0$-based grouping with $K_n=4$.

\par\noindent\textit{Case 6: Moderately high-dimensional sparse nonlinear setting.}\enspace
Let $X_j\stackrel{\mathrm{iid}}{\sim}\operatorname{Unif}(-3,3)$, $j=1,\ldots,200$, with $\mu_0(X)=\sin(2\pi X_1)$ and $\tau(X)=\sin(\pi X_1X_2)+2(X_3-0.5)^2+X_4-0.5X_5$.
We use $\widehat\mu_0$-based grouping with $K_n=5$.

Note that in Case~1, all the methods are expected to perform well, with no systematic lack of fit.
In Cases~2 and~3, all methods are expected to be rejected because of the omitted variable $X_1$. Case~4 contrasts misspecified linear learners with flexible learners that can capture nonlinear effects. Case~5 favors Lasso-based learners through its sparse
linear structure.
In Case~6, the nonlinear and interaction effects are expected to cause lack of fit for Lasso-based learners, while flexible learners are expected to perform better.

\par
\begin{figure}[!htbp]
\centering

\includegraphics[width=0.88\textwidth]
{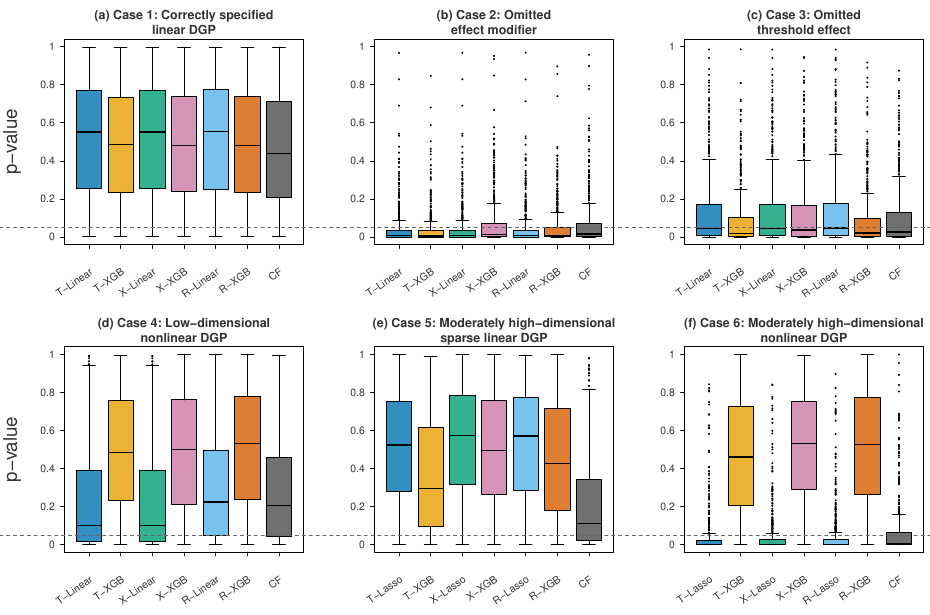}

\caption{Boxplots of MATE $p$-values over $B=500$ replications.
Panels (a)--(f) correspond to Cases~1--6 under the grouping
configurations specified in the text.
Dashed lines mark the $0.05$ significance level.}
\label{fig:global-pvalues}

\end{figure}

\noindent\textit{Results.}\enspace
Table~\ref{tab:global-simulation-rejection} reports the rejection frequencies, and Fig.~\ref{fig:global-pvalues} presents boxplots of the $p$-values across replications.
In the linear benchmark of Case~1, rejection frequencies range from $0.05$ to $0.07$, close to the nominal level.
Cases~2 and~3 examine omitted treatment-effect components acting throughout the covariate space and only within a threshold-defined region, respectively.
The rejection frequencies are $0.67$--$0.81$ in Case~2 and $0.51$--$0.64$ in Case~3.
The simulations also assess fitted estimators under linear and nonlinear response surfaces in low and moderately high dimensions.
In the moderately high-dimensional nonlinear setting of Case~6, the three Lasso-based learners have rejection frequencies of $0.80$--$0.81$, compared with $0.04$--$0.07$ for the XGBoost-based learners. CF is also frequently rejected, with a rejection frequency of $0.72$.
In some settings, CF exhibits finite-sample estimation error that leads
to rejection by MATE. This error may be related to its sensitivity to
treatment--control imbalance and relatively slow convergence at the
sample sizes considered.

Taken together, the simulations show that MATE is well calibrated under the null, detects systematic CATE discrepancies under misspecification, and produces rejection patterns that reflect the compatibility between the fitted estimator and the underlying treatment-effect structure rather than systematically favoring a particular learner class.

\begin{table}[!htbp]
\centering
\small
\setlength{\tabcolsep}{6pt}

\caption{Empirical rejection frequencies of global MATE over
$B=500$ replications at the $5\%$ significance level.
Linear learners are used in Cases~1--4 and their Lasso
counterparts in Cases~5--6}
\begin{adjustbox}{max width=\linewidth}
\begin{tabular}{@{}lcccccc@{}}
\toprule
Method & Case 1 & Case 2 & Case 3 & Case 4 & Case 5 & Case 6 \\[3pt]
\midrule
T-Linear/Lasso & 0.05 & 0.81 & 0.51 & 0.40 & 0.03 & 0.80 \\
T-XGB          & 0.07 & 0.81 & 0.64 & 0.08 & 0.14 & 0.07 \\
X-Linear/Lasso & 0.05 & 0.81 & 0.51 & 0.40 & 0.02 & 0.81 \\
X-XGB          & 0.06 & 0.68 & 0.55 & 0.10 & 0.04 & 0.04 \\
R-Linear/Lasso & 0.05 & 0.81 & 0.51 & 0.25 & 0.02 & 0.80 \\
R-XGB          & 0.06 & 0.74 & 0.63 & 0.07 & 0.07 & 0.05 \\
CF             & 0.07 & 0.67 & 0.58 & 0.27 & 0.38 & 0.72 \\
\bottomrule
\end{tabular}
\end{adjustbox}

\label{tab:global-simulation-rejection}

\par\smallskip
\begin{minipage}{\linewidth}
\footnotesize
\centering
Monte Carlo standard errors are at most $0.023$.\par
\end{minipage}

\end{table}

\subsection{Local Assessment}
\label{subsec:local-simulation}

We next examine the finite-sample performance of M-LATE in assessing CATE estimates at a fixed covariate point $x_0$.

\par\noindent\textit{Simulation setup.}\enspace
Unless otherwise specified, the sample sizes, treatment assignment, outcome noise, nuisance estimation, matching procedure, and Monte Carlo repetitions are the same as in Section~\ref{subsec:global-simulation}.
We consider the same seven low-dimensional CATE estimators and use one matched control per local treated observation ($k=1$).
For all three cases, $X\sim N_5(0,I_5)$ and $\mu_0$ is as in the global linear benchmark of Case~1. The target points are
$x_0=(0.5,-0.5,0.25,-0.25,0.75)^\top$,
$(-1,0.3,-0.2,0.1,0.4)^\top$, and
$(0.3,-0.2,0.1,-0.1,0.2)^\top$
in Cases~1--3, respectively.

Following the rate conditions in Section~\ref{sec:local-assessment}, we set $\rho_n=Cn_{2,t}^{-6/35}$, where $6/35$ lies between the lower and upper exponent bounds for $p=5$.
The constant $C$ is chosen so that the neighborhood contains approximately $40$--$45$ treated assessment observations on average.
We further require $n_{\rho_n}\geq20$ in each replication; this condition is satisfied on the first draw in all $500$ replications considered below.
The constants are $C=4.6$, $5.2$, and $4.4$ in Cases~1--3, respectively.

The three cases examine a linear benchmark with all covariates available (Case~1), a linear CATE with $X_1$ omitted from the candidate learners (Case~2), and nonlinear treatment-effect heterogeneity with all covariates available (Case~3).
In Case~2, nuisance functions are estimated using all five covariates; the local neighborhood is defined in the full covariate space.
The CATE functions are specified in Appendix~\ref{supp:subsec:local-simulations}.

\par\noindent\textit{Results.}\enspace
Table~\ref{tab:local-simulation-rejection} reports the empirical rejection frequencies of M-LATE.
In Case~1, frequencies range from $0.046$ to $0.054$, close to the nominal level.
Omitting $X_1$ in Case~2 yields rejection frequencies of $0.960$--$0.978$ across the seven learners.
Under the nonlinear CATE in Case~3, the linear learners are rejected in $0.632$--$0.658$ of the replications, compared with $0.042$--$0.062$ for the XGBoost-based learners and CF.
Boxplots of the corresponding $p$-values are provided in Figure~\ref{supp:fig:local-pvalue-boxplots}.

\begin{table}[!htbp]
\centering
\small
\setlength{\tabcolsep}{4pt}

\caption{Empirical rejection frequencies of M-LATE over
$B=500$ replications at the $5\%$ significance level}
\begin{adjustbox}{max width=\linewidth}
\begin{tabular}{@{}lccccccc@{}}
\toprule
Case & T-Linear & T-XGB & X-Linear & X-XGB
     & R-Linear & R-XGB & CF \\[3pt]
\midrule
1 & 0.046 & 0.054 & 0.046 & 0.052 & 0.048 & 0.054 & 0.050 \\
2 & 0.970 & 0.962 & 0.970 & 0.966 & 0.970 & 0.960 & 0.978 \\
3 & 0.658 & 0.052 & 0.658 & 0.042 & 0.632 & 0.042 & 0.062 \\
\bottomrule
\end{tabular}
\end{adjustbox}

\label{tab:local-simulation-rejection}

\par\smallskip
\begin{minipage}{\linewidth}
\footnotesize
\centering
Monte Carlo standard errors are at most $0.023$.\par
\end{minipage}

\end{table}

\section{Real-Data Applications}
\label{sec:real_data}
We apply MATE to four real data examples to assess CATE estimates. The training and assessment sample sizes are chosen following
the allocation principles in Section~\ref{subsec:sample_allocation}.
In each repetition, candidate estimators and nuisance functions are fitted using only training observations, and MATE is computed on a disjoint assessment sample. Appendix~\ref{supp:sec:data-analyses} presents additional grouping analyses that yield similar conclusions, together with an additional real data application involving a small sample and a continuous outcome.

\subsection{The International Stroke Trial}
\label{subsec:real_ist}

\citet{chen2026machine} evaluated 17 causal machine learning methods using data from the International Stroke Trial (IST). Their assessment combined graphical diagnostics with
c-for-benefit~\citep{van2018proposed},
model-based concordance probability for benefit
(mbcb)~\citep{hoogland2024evaluating},
and calibration-based pseudo-$R^2$~\citep{dwivedi2020stable}.
Values near $0.5$ for c-for-benefit and mbcb, and negative pseudo-$R^2$ values, are considered unfavorable under these assessment criteria. Based on these assessments, they concluded that no method demonstrated consistently reliable performance.
The trial randomized participants to aspirin ($A_i=1$) or no aspirin ($A_i=0$).
The binary outcome indicates death or dependency at six months,
so a negative CATE represents a treatment benefit.
We analyse $18{,}275$ complete cases from the original
$19{,}435$ participants: $9{,}132$ treated and $9{,}143$ controls.

We assess the 17 estimators using the binary-outcome procedure in Section~\ref{subsec:mate_binary}, following the authors' public code and specified hyperparameters.
Each of $B=100$ random splits allocates $6{,}000$ participants per arm to training and $400$ treated and $1{,}600$ control participants to assessment.
MATE uses a $2\times3$ joint partition based on $(\widehat\mu_0,\widehat\tau)$.

\begin{table}[!htbp]
\centering
\small
\setlength{\tabcolsep}{4pt}
\renewcommand{\arraystretch}{1.05}

\caption{MATE rejection frequencies for the 17 estimators in the IST}
\begin{adjustbox}{max width=\linewidth}
\begin{tabular}{@{}lc@{\qquad}lc@{}}
\toprule
Estimator
& \shortstack{Rejection\\frequency}
& Estimator
& \shortstack{Rejection\\frequency} \\[3pt]
\midrule
T-logistic
& 0.07 & X-random forest & 0.30 \\
T-penalized logistic
& 0.07 & X-BART & 0.10 \\
T-random forest
& 0.56 & DR-random forest & 0.79 \\
T-SVM
& 0.09 & Causal forest & 0.08 \\
T-XGBoost
& 0.40 & Bayesian causal forest & 0.05 \\
S-logistic
& 0.03 & Model-based recursive partitioning & 0.14 \\
S-penalized logistic
& 0.04 & CVAE & 0.11 \\
S-XGBoost
& 0.13 & GANITE & 0.60 \\
S-BART
& 0.04 & & \\
\bottomrule
\end{tabular}
\end{adjustbox}

\label{tab:ist_mate}

\par\smallskip
\begin{minipage}{\linewidth}
\footnotesize
\centering
Entries are proportions of $B=100$ splits with $p<0.05$;
Monte Carlo standard errors are at most $0.05$.
The joint partition forms two groups by $\widehat\mu_0$
and three subgroups within each by $\widehat\tau$.
SVM, support vector machine; BART, Bayesian additive regression
trees; DR, doubly robust; CVAE, conditional variational
autoencoder; GANITE, generative adversarial nets for inference
of individualized treatment effects.\par
\end{minipage}

\end{table}

Table~\ref{tab:ist_mate} shows low rejection frequencies for several estimators, including T-logistic, T-penalized logistic, S-logistic, S-penalized logistic, S-BART, causal forest (CF), and Bayesian causal forest. In contrast, T-random forest, T-XGBoost, DR-random forest,
and GANITE are rejected substantially more often.
MATE thus yields a less negative conclusion than
\citet{chen2026machine}.

To provide further support for our finding, we construct two semi-synthetic experiments with known CATEs from full-sample T-logistic and CF fits.
Each defines fixed arm-specific risks $p_0^*$ and $p_1^*$,
with known CATE $\tau^*=p_1^*-p_0^*$.
For CF, an auxiliary outcome regression supplies the risk centre needed to construct these probabilities while preserving the fitted CATE.
Keeping $(X_i,A_i)$ fixed, we independently regenerate outcomes as $Y_i^{(b)}\sim\operatorname{Bernoulli}\{p_{A_i}^*(X_i)\}$.
In each of $B=100$ repetitions, we refit the corresponding
estimator and nuisance functions using the allocation above,
then evaluate MATE and the applicable validation metrics on
the same held-out observations. For each mechanism, we also evaluate an oracle candidate
that supplies the known CATE $\tau^*$ directly.
Within each repetition, the refitted and oracle candidates share the generated outcomes, data split, and estimated MATE nuisance functions.

\begin{table}[!htbp]
\centering
\small
\setlength{\tabcolsep}{4pt}
\renewcommand{\arraystretch}{1.05}
\caption{Results for refitted and oracle candidates in the
two IST-based semi-synthetic experiments}
\begin{adjustbox}{max width=\linewidth}
\begin{tabular}{@{}llcccc@{}}
\toprule
Mechanism
& Candidate
& \shortstack{MATE rejection\\frequency}
& c-for-benefit
& mbcb
& Pseudo-$R^2$ \\[3pt]
\midrule
T-logistic
& Refitted
& 0.04
& 0.523 (0.020)
& 0.562 (0.006)
& $-0.283$ (0.665) \\
T-logistic
& Oracle
& 0.06
& 0.535 (0.019)
& 0.542 (0.001)
& 0.116 (0.395) \\[3pt]
CF
& Refitted
& 0.02
& 0.503 (0.021)
& --
& $-0.153$ (0.256) \\
CF
& Oracle
& 0.03
& 0.515 (0.017)
& --
& $-0.054$ (0.228) \\
\bottomrule
\end{tabular}%
\end{adjustbox}
\label{tab:ist_semisynthetic}
\par\smallskip
\begin{minipage}{\linewidth}
\footnotesize
\centering
Refitted candidates are re-estimated under the corresponding
generating mechanism; oracle candidates use the known $\tau^*$.
MATE uses the $2\times3$ joint grouping scheme.
Rejection frequencies are proportions of $B=100$ repetitions
with $p<0.05$; validation metrics are means
(standard deviations).
CF denotes causal forest.
Following the original assessment, mbcb is not evaluated
for CF, which does not directly supply both arm-specific
risk predictions.
Oracle mbcb under the T-logistic mechanism uses the known
$p_0^*$ and $p_1^*$.
\par
\end{minipage}
\end{table}

Table~\ref{tab:ist_semisynthetic} shows low MATE rejection frequencies for the refitted estimators, alongside modest benefit discrimination and negative mean pseudo-$R^2$. Yet even the oracle candidates yield discrimination scores
close to $0.5$ and low or negative mean pseudo-$R^2$ with MATE rejection frequencies close to nominal level.

Low values of c-for-benefit and mbcb may reflect limited treatment-effect heterogeneity relative to outcome variability, and sampling variability in grouped outcome contrasts can also lead to low calibration-based pseudo-$R^2$ scores.
Their unfavorable values alone, therefore, need not imply poor CATE estimates.
These metrics also do not provide a rejection rule for the hypothesis that a CATE estimator attains a prespecified benchmark rate of
uniform convergence. MATE complements these descriptive metrics
with a formal test at a prespecified significance level.

\subsection{A Semi-Synthetic Voting Benchmark}
\label{subsec:real_nw}

\citet{nie2021quasi} constructed a semi-synthetic benchmark using data from the voter-mobilization experiment of \citet{arceneaux2006comparing}, which studied the effect of paid telephone calls on voter turnout.
Their construction uses covariates from the original data to define the known CATE $\tau^*(x)=-\operatorname{vote00}/(2+100/\operatorname{age})$, where $\operatorname{vote00}$ indicates voting in 2000 and $\operatorname{age}$ is age in years.
Binary outcome labels are then modified to introduce this effect.
We assess R-lasso, R-boosting, S-lasso, and propensity-score BART (PS-BART), using the same estimation methods and hyperparameter settings as the authors.
The oracle $\tau^*$ is included only as a benchmark.

Each of $B=200$ random splits uses $2{,}000$ treated and $3{,}000$ control observations for training and $500$ treated and $2{,}000$ control observations for assessment.
MATE uses $K_n=7$ groups formed by the ranks of the fitted CATE, or of $\tau^*$ for the oracle.

\begin{table}[!htbp]
\centering
\small
\setlength{\tabcolsep}{6pt}
\renewcommand{\arraystretch}{1.05}

\caption{MATE assessment and known-truth CATE accuracy in the
semi-synthetic voting benchmark}
\begin{adjustbox}{max width=\linewidth}
\begin{tabular}{@{}lcccc@{}}
\toprule
Estimator
& Mean $p$
& Median $p$
& \shortstack{Rejection\\frequency}
& Mean CATE MSE \\[3pt]
\midrule
Oracle $\tau^*$ & 0.503 & 0.515 & 0.050 & -- \\
R-lasso         & 0.462 & 0.446 & 0.040 & 0.0017 \\
S-lasso         & 0.449 & 0.384 & 0.080 & 0.0017 \\
R-boosting      & 0.416 & 0.396 & 0.105 & 0.0057 \\
PS-BART         & 0.238 & 0.161 & 0.305 & 0.0058 \\
\bottomrule
\end{tabular}
\end{adjustbox}

\label{tab:nw_mate}

\par\smallskip
\begin{minipage}{\linewidth}
\footnotesize
\centering
Rejection frequencies are proportions of $B=200$ splits
with $p<0.05$. CATE mean squared error (MSE) is evaluated
against $\tau^*$ on held-out observations and averaged
across repetitions. PS-BART, propensity-score Bayesian
additive regression trees.\par
\end{minipage}

\end{table}

Table~\ref{tab:nw_mate} compares MATE results with CATE mean squared error on the assessment observations.
The oracle rejection frequency is $0.050$, matching the nominal level. R-lasso and S-lasso have smaller mean squared errors and are rejected less often than R-boosting and PS-BART, consistent with the findings of \citet{nie2021quasi}.

\subsection{A Score-Based CATE Estimator in the NMES Data}
\label{subsec:real_nmes}

For an observational application with a continuous outcome, we consider the National Medical Expenditure Survey (NMES) analysis of \citet{ye20232d}.
Following their analysis, treatment indicates smoking exposure
exceeding 17 pack-years, and the outcome is the logarithm of
total medical expenditure.
The sample contains $7{,}903$ observations, including $4{,}014$ treated and $3{,}889$ control units.

Their score-based estimator, which we denote by PP, matches observations on the estimated propensity and prognostic scores and fits a regression tree to the matched outcome contrasts using the two scores as predictors.
The resulting CATE estimate is piecewise constant.
Our implementation of PP follows the published algorithm and the authors' public R code. As we could not locate a complete script
for the published NMES fit, Appendix~\ref{supp:subsec:nmes} specifies our fitting and tuning choices. We compare PP with the X-learner
using XGBoost (X-XGB), the R-learner using XGBoost (R-XGB), and CF.
Each of $B=500$ random splits uses $2{,}600$ observations per arm for training and $300$ treated and $1{,}200$ control observations for assessment.
MATE uses a $2\times2$ joint partition based on $(\widehat\mu_0,\widehat\tau)$.

\begin{table}[!htbp]
\centering
\small
\setlength{\tabcolsep}{8pt}
\renewcommand{\arraystretch}{1.05}

\caption{MATE assessments in the NMES application}
\begin{adjustbox}{max width=\linewidth}
\begin{tabular}{@{}lccc@{}}
\toprule
Estimator
& Mean $p$
& Median $p$
& Rejection frequency \\[3pt]
\midrule
PP    & 0.321 & 0.213 & 0.230 \\
X-XGB & 0.465 & 0.453 & 0.062 \\
R-XGB & 0.424 & 0.390 & 0.102 \\
CF    & 0.457 & 0.421 & 0.076 \\
\bottomrule
\end{tabular}
\end{adjustbox}

\label{tab:nmes_mate}

\par\smallskip
\begin{minipage}{\linewidth}
\footnotesize
\centering
Rejection frequencies are proportions of $B=500$ splits
with $p<0.05$. PP, the propensity/prognostic-score estimator;
X-XGB and R-XGB, X- and R-learners using XGBoost;
CF, causal forest.\par
\end{minipage}

\end{table}

Table~\ref{tab:nmes_mate} shows a rejection frequency of $0.230$ for PP, compared with $0.062$--$0.102$ for the other estimators, indicating more frequent evidence of lack of fit for PP in this application.
Appendix~\ref{supp:subsec:bootstrap-nmes} reports a more computationally intensive analysis using repeated sample splitting and bootstrap calibration. Across $50$ subsamples, the rejection frequency under this procedure
is $0.60$ for PP and $0.06$ for X-XGB.

\subsection{A Sample-Size Study in the GOTV Experiment}
\label{subsec:real_gotv}

We examine how MATE assessments change with sample size in the get-out-the-vote (GOTV) application of \citet{kunzel2019metalearners}.
The data come from the randomized social-pressure mailing experiment conducted in Michigan before the 2006 primary election, with voter turnout as the binary outcome.
We compare the ``Neighbors'' mailing condition with the no-mail control group using the authors' random-forest implementations of the X-, S-, and T-learners (X-RF, S-RF, and T-RF).
The authors reported similar full-sample CATE estimates, while their data-inspired simulation with smaller samples favored X-RF, followed by S-RF and T-RF.

We sample one voter per selected household and use disjoint training and assessment households to respect household-level randomization.
The baseline allocation uses $2{,}000$ treated and $10{,}000$ control observations for training and $200$ treated and $1{,}000$ control observations for assessment.
We multiply all four sample sizes by factors of $1$, $2$, $3$,
$6$, and $9$, with $B=100$ random splits at each scale.
Candidate estimators and nuisance functions are refitted at each scale, while the learner specifications remain fixed.
MATE groups observations by $\widehat\tau$, using either
$K_n=5$ throughout or
$K_n=\lfloor n_{2,t}^{1/3}\rfloor$, giving $5$, $7$, $8$,
$10$, and $12$ groups across the five scales.

\begin{figure}[!htbp]
\centering

\includegraphics[width=\linewidth]
{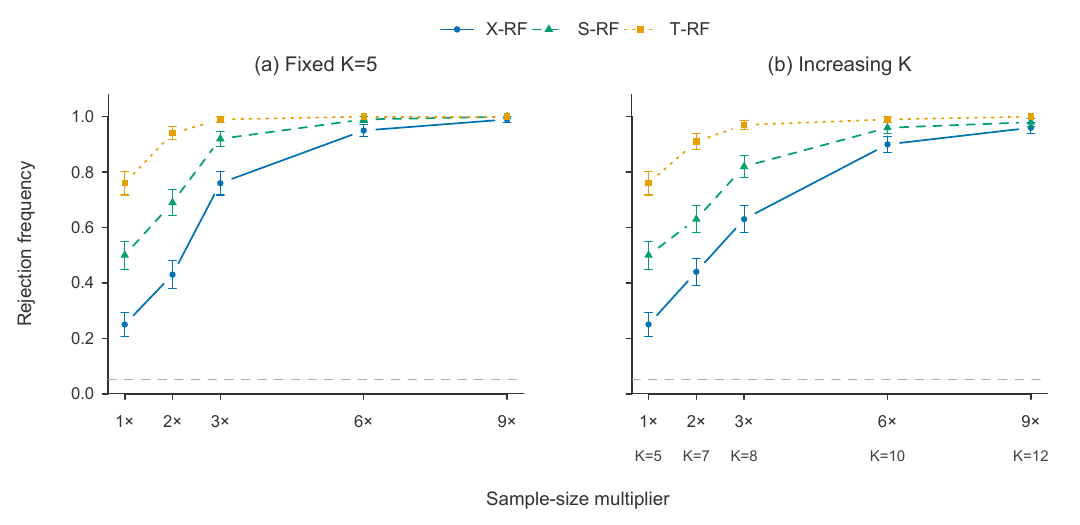}

\caption{MATE rejection frequencies in the GOTV application
under CATE rank grouping with $K_n=5$ (left) and
$K_n=\lfloor n_{2,t}^{1/3}\rfloor$ (right).
X-RF, blue solid lines with circles; S-RF, green dashed lines
with triangles; T-RF, orange dotted lines with squares.
Each point is the proportion of $B=100$ splits with $p<0.05$;
error bars show one Monte Carlo standard error.}
\label{fig:gotv_cross_scale}

\end{figure}

Figure~\ref{fig:gotv_cross_scale} shows increasing rejection
frequencies for all three estimators under both choices of $K_n$. At smaller scales, X-RF is rejected least often, followed by S-RF and T-RF, consistent with the smaller-sample comparison in \citet{kunzel2019metalearners}.
As both training and assessment sample sizes increase, discrepancies become more detectable, with frequent rejections at larger scales for all three estimators.
Additional grouping configurations in Appendix~\ref{supp:subsec:gotv} show the same overall trend.

\section{Conclusion}
\label{sec:conclusion}

MATE provides a formal goodness-of-fit framework for assessing fitted CATE estimators using a single dataset.
It accommodates observational studies with substantial treatment--control imbalance, and we establish asymptotic validity and consistency against detectable alternatives without requiring strong overlap.
M-LATE extends the framework to assess whether a CATE estimator attains a prespecified benchmark rate of convergence at a prespecified covariate point.

Simulation studies support the finite-sample calibration and power of the proposed tests.
The data applications highlight the value of complementing descriptive validation metrics with formal goodness-of-fit assessment.
Unfavorable metric values need not imply poor CATE estimates, and larger samples may reveal discrepancies that are difficult to detect in smaller samples.
We recommend assessing goodness of fit before using fitted CATE estimates in subsequent analyses of treatment-effect heterogeneity or to inform treatment decisions.

\bibliographystyle{plainnat}
\bibliography{bibl}

\clearpage
\appendix
\section*{Appendices}
\addcontentsline{toc}{section}{Appendices}
\numberwithin{equation}{section}
\counterwithin{figure}{section}
\counterwithin{table}{section}
\counterwithin{theorem}{section}
\counterwithin{lemma}{section}
\counterwithin{corollary}{section}
\counterwithin{assumption}{section}
\counterwithin{remark}{section}
These appendices contain additional theoretical
results, proofs, and details of the numerical studies.
Appendix~\ref{supp:sec:continuous-theory} provides the proofs
for global assessment with continuous outcomes.
Appendix~\ref{supp:sec:binary-theory} presents the additional
conditions and proofs for binary outcomes, together with
an alternative construction of the variance estimator.
Appendix~\ref{supp:sec:local-theory} gives the local regularity
conditions and proofs for M-LATE and discusses the choice
of the neighborhood radius.
Appendix~\ref{supp:sec:simulations} provides detailed settings
and additional results for the global simulations, local
simulations, and two motivating examples.
Appendix~\ref{supp:sec:data-analyses} presents implementation
details and additional results for the data applications,
including an additional transphobia example.
Appendix~\ref{supp:sec:bootstrap-calibration} describes bootstrap calibration and presents
additional simulation and real-data results.

\section{Proofs for global assessment with continuous outcomes}
\label{supp:sec:continuous-theory}

\begin{proof}[Proof of Theorem~\ref{thm:continuous-null}]
Let $\mathcal F_n$ be the $\sigma$-field generated by the training sample, the assessment covariates and treatment indicators, and any independent randomisation used in the procedure.
The fitted functions and variance estimate are $\mathcal F_n$-measurable.
Since matching and grouping do not use assessment outcomes, the matching map, groups and $K_n$ are also $\mathcal F_n$-measurable.
Matching without replacement ensures that the matched pairs involve disjoint assessment observations.
By the continuous outcome model and Assumption~\ref{assump:unconfoundedness}, the variables $\xi_i=\varepsilon_{i,1}-\varepsilon_{j_i,0}$, $i\in\mathcal I_{2,t}$, are conditionally independent and identically distributed, with mean zero and variance $\sigma^2$.
Their third absolute moment is finite by Assumption~\ref{assump:error-moment}.

The matched residual admits the decomposition
\begin{equation}
\label{supp:eq:continuous-residual}
\begin{aligned}
W_i&=\xi_i+\beta_i,\\
\beta_i&=\tau(X_i)-\widehat\tau(X_i)
+\mu_0(X_i)-\mu_0(X_{j_i}).
\end{aligned}
\end{equation}
The term $\beta_i$ contains the CATE discrepancy and the baseline discrepancy.
Write $\widehat\sigma=(\widehat\sigma^2)^{1/2}$ and define
\begin{equation*}
Z_{n,k}
=
\frac{\sum_{i\in G_k}\xi_i}{\sigma\sqrt{n_{2,t,k}}},
\qquad
T^*=\max_{1\le k\le K_n}|Z_{n,k}|.
\end{equation*}
Then the group statistic can be decomposed as
\begin{equation}
\label{supp:eq:continuous-statistic-decomposition}
T_k
=
Z_{n,k}
+
\left(\frac{\sigma}{\widehat\sigma}-1\right)Z_{n,k}
+
\frac{\sum_{i\in G_k}\beta_i}
     {\widehat\sigma\sqrt{n_{2,t,k}}}.
\end{equation}
The last two terms represent the contributions of variance estimation and the residual discrepancy, respectively.

For $t\ge0$, let $F_K(t)=\{2\Phi(t)-1\}^K$ be the distribution function of $Q_K$.
Since $p_{\mathrm{MATE}}=1-F_{K_n}(T_{\mathrm{MATE}})$, it suffices to establish
\begin{equation}
\label{supp:eq:continuous-null-goals}
F_{K_n}(T^*)
\overset{d}{\longrightarrow}\operatorname{Unif}(0,1),
\end{equation}
and
\begin{equation}
\label{supp:eq:continuous-null-goals2}
    |F_{K_n}(T_{\mathrm{MATE}})-F_{K_n}(T^*)|
\overset{p}{\longrightarrow}0.
\end{equation}
We first calibrate the pure-noise statistic $T^*$, and then control the effect of the two remaining terms in \eqref{supp:eq:continuous-statistic-decomposition}.

The conditional noise distribution satisfies the Berry--Esseen bound
\begin{equation*}
\sup_{t\in\mathbb R}
\left|
\mathbb P(Z_{n,k}\le t\mid\mathcal F_n)-\Phi(t)
\right|
\le
\frac{C}{\sqrt{n_{2,t,k}}},
\end{equation*}
where $C$ does not depend on $n$ or $k$.
Applying this bound at the endpoints of $[-t,t]$, using the left limit at $-t$ and continuity of $\Phi$, gives
\begin{equation*}
\sup_{t\ge0}
\left|
\mathbb P(|Z_{n,k}|\le t\mid\mathcal F_n)
-\{2\Phi(t)-1\}
\right|
\le
\frac{2C}{\sqrt{n_{2,t,k}}}.
\end{equation*}
Because the groups are disjoint, their noise statistics are conditionally independent, so
\begin{equation*}
\mathbb P(T^*\le t\mid\mathcal F_n)
=
\prod_{k=1}^{K_n}
\mathbb P(|Z_{n,k}|\le t\mid\mathcal F_n).
\end{equation*}
All factors lie in $[0,1]$.
The inequality for differences of products therefore yields
\begin{equation*}
\left|
\mathbb P(T^*\le t\mid\mathcal F_n)-F_{K_n}(t)
\right|
\le
\sum_{k=1}^{K_n}
\left|
\mathbb P(|Z_{n,k}|\le t\mid\mathcal F_n)
-\{2\Phi(t)-1\}
\right|.
\end{equation*}

On $\mathcal E_n=\{\min_k n_{2,t,k}\ge\ell_{n_{2,t}}\}$, we have $K_n\ell_{n_{2,t}}\le n_{2,t}$.
Taking the supremum over $t\ge0$ in the preceding inequality gives
\begin{equation}
\label{supp:eq:continuous-normal-approximation}
\begin{aligned}
\delta_n
&:=
\sup_{t\ge0}
\left|
\mathbb P(T^*\le t\mid\mathcal F_n)-F_{K_n}(t)
\right|\\
&\le
2C\sum_{k=1}^{K_n}n_{2,t,k}^{-1/2}
\le
\frac{2CK_n}{\sqrt{\ell_{n_{2,t}}}}\\
&\le
\frac{2Cn_{2,t}}{\ell_{n_{2,t}}^{3/2}}.
\end{aligned}
\end{equation}
By Assumption~\ref{assump:group-size}, $\mathbb P(\mathcal E_n)\to1$ and $\ell_{n_{2,t}}=\omega(n_{2,t}^{2/3})$, hence $\delta_n\overset{p}{\longrightarrow}0$.

For each fixed $u\in(0,1)$, $F_{K_n}^{-1}(u)$ is $\mathcal F_n$-measurable.
Evaluating \eqref{supp:eq:continuous-normal-approximation} at this quantile gives
\begin{equation*}
\left|
\mathbb P\{F_{K_n}(T^*)\le u\mid\mathcal F_n\}-u
\right|
\le
\delta_n.
\end{equation*}
Since $0\le\delta_n\le1$, convergence in probability implies $\mathbb E(\delta_n)\to0$.
Taking expectations establishes \eqref{supp:eq:continuous-null-goals}.

For the variance estimation term, we also need the stochastic order of $T^*$.
The normal approximation and the Gaussian union bound imply
\begin{equation*}
\mathbb P(T^*>t\mid\mathcal F_n)
\le
1-F_{K_n}(t)+\delta_n
\le
2K_n\{1-\Phi(t)\}+\delta_n.
\end{equation*}
Taking $t=2\sqrt{\log n_{2,t}}$ and using $K_n\le n_{2,t}$ shows that $T^*=O_p(\sqrt{\log n_{2,t}})$.

We next control the baseline discrepancy in \eqref{supp:eq:continuous-residual}.
Assumptions~\ref{assump:mu0-rate} and~\ref{assump:continuous-matching} require the estimation error of $\widehat\mu_0$ and the matching discrepancy in $\widehat\mu_0$ to be negligible at the $(n_{2,t}\log n_{2,t})^{-1/2}$ scale.
Adding and subtracting $\widehat\mu_0$ at $X_i$ and $X_{j_i}$, the triangle inequality gives $|\mu_0(X_i)-\mu_0(X_{j_i})|\le\Delta_n$ for every $i\in\mathcal I_{2,t}$, where
\begin{equation*}
\Delta_n
=
2\|\widehat\mu_0-\mu_0\|_\infty
+
\max_{i\in\mathcal I_{2,t}}
|\widehat\mu_0(X_i)-\widehat\mu_0(X_{j_i})|=
o_p\{(n_{2,t}\log n_{2,t})^{-1/2}\}.
\end{equation*}
Put $d_n=\widehat\tau-\tau$.
Under $H_0$, $\|d_n\|_\infty=O_p(r_{n_1})$.
Combining this with the rate condition in Theorem~\ref{thm:continuous-null} and the preceding baseline bound yields
\begin{equation*}
\max_{i\in\mathcal I_{2,t}}|\beta_i|
\le
\|d_n\|_\infty+\Delta_n
=
o_p\{(n_{2,t}\log n_{2,t})^{-1/2}\}.
\end{equation*}

By Assumption~\ref{assump:variance-rate}, $\widehat\sigma\overset{p}{\longrightarrow}\sigma>0$.
Moreover,
\begin{equation*}
\left|\frac{\sigma}{\widehat\sigma}-1\right|
=
\frac{|\widehat\sigma^2-\sigma^2|}
     {\widehat\sigma(\widehat\sigma+\sigma)}
=
o_p\{(\log n_{2,t})^{-1}\}.
\end{equation*}
Using \eqref{supp:eq:continuous-statistic-decomposition}, on an event whose probability tends to one,
\begin{equation}
\label{supp:eq:continuous-statistic-perturbation}
\begin{aligned}
|T_{\mathrm{MATE}}-T^*|
&\le
\max_{1\le k\le K_n}|T_k-Z_{n,k}|\\
&\le
\left|\frac{\sigma}{\widehat\sigma}-1\right|T^*
+
\frac{\sqrt{n_{2,t}}}{\widehat\sigma}
\max_{i\in\mathcal I_{2,t}}|\beta_i|\\
&=
o_p\{(\log n_{2,t})^{-1/2}\}.
\end{aligned}
\end{equation}
The first term has this order by the bound for $T^*$ and the variance estimation rate.
The second has the same order by the uniform bound for $\beta_i$ and $\widehat\sigma\overset{p}{\longrightarrow}\sigma>0$.

To transfer \eqref{supp:eq:continuous-statistic-perturbation} to the reference distribution function, we bound its density.
For $t\ge0$, the density of $Q_K$ is $f_K(t)=2K\{2\Phi(t)-1\}^{K-1}\phi(t)$.
We show that
\begin{equation}
\label{supp:eq:continuous-reference-density-bound}
\sup_{t\ge0}f_K(t)\le C\sqrt{\log(2K)},
\qquad K\ge1.
\end{equation}
Set $t_K=\sqrt{2\log(2K)}$.
For $0<t\le t_K$, put $q=2\{1-\Phi(t)\}$.
Mills' inequality and $Kq(1-q)^{K-1}\le1$ give
\begin{equation*}
f_K(t)
=
Kq(1-q)^{K-1}
\frac{\phi(t)}{1-\Phi(t)}
\le
C(1+t)
\le
C\sqrt{\log(2K)}.
\end{equation*}
For $t>t_K$, $f_K(t)\le2K\phi(t)\le2K\phi(t_K)=(2\pi)^{-1/2}$.
Together with continuity at zero, this proves \eqref{supp:eq:continuous-reference-density-bound}.

Consequently, \eqref{supp:eq:continuous-statistic-perturbation} and \eqref{supp:eq:continuous-reference-density-bound}, together with $K_n\le n_{2,t}$, imply
\begin{equation*}
|F_{K_n}(T_{\mathrm{MATE}})-F_{K_n}(T^*)|
\le
C\sqrt{\log(2K_n)}
|T_{\mathrm{MATE}}-T^*|\overset{p}{\longrightarrow}0.
\end{equation*}
This establishes \eqref{supp:eq:continuous-null-goals2}.
Combining the two gives $F_{K_n}(T_{\mathrm{MATE}})\overset{d}{\longrightarrow}\operatorname{Unif}(0,1)$, and hence
\begin{equation*}
p_{\mathrm{MATE}}
=
1-F_{K_n}(T_{\mathrm{MATE}})
\overset{d}{\longrightarrow}
\operatorname{Unif}(0,1).
\end{equation*}
\end{proof}

\begin{proof}[Proof of Theorem~\ref{thm:continuous-power}]
Retain the notation from the preceding proof.
Let $\mathcal R_n$, $s_n$ and $k^*$ be supplied by
Assumptions~\ref{assump:alternative-discrepancy} and~\ref{assump:group-identifiability}.
By \eqref{supp:eq:continuous-statistic-decomposition},
\begin{equation*}
T_{k^*}
=
\frac{\sigma}{\widehat\sigma}Z_{n,k^*}
+
\frac{\sum_{i\in G_{k^*}}\beta_i}
     {\widehat\sigma\sqrt{n_{2,t,k^*}}}.
\end{equation*}
Since $T_{\mathrm{MATE}}\ge |T_{k^*}|$, it suffices to show that
$|T_{k^*}|/\sqrt{\log n_{2,t}}
\overset{p}{\longrightarrow}\infty$.
We first establish a lower bound for the residual sum in this group,
and then show that its standardised magnitude dominates the noise term
and the scale required by the maximum statistic.

On the intersection of the separation and coverage events in
Assumptions~\ref{assump:alternative-discrepancy} and~\ref{assump:group-identifiability}, whose probability tends to one,
\begin{equation}
\label{supp:eq:continuous-group-signal}
\begin{aligned}
\frac{s_n}{n_{2,t,k^*}a_{n_1}}
\sum_{i\in G_{k^*}}d_n(X_i)
&\ge
\kappa\frac{N_{k^*}(\mathcal R_n)}{n_{2,t,k^*}} -
\frac{\sum_{i\in G_{k^*}}[-s_nd_n(X_i)]_+}
     {n_{2,t,k^*}a_{n_1}}\\
&\ge
\kappa(1-\eta)-o_p(1).
\end{aligned}
\end{equation}
The points in $\mathcal R_n$ contribute discrepancies of at least
$\kappa a_{n_1}$ in direction $s_n$.
Outside this region, contributions in the same direction are nonnegative,
whereas the cumulative opposite-sign contribution is negligible by
Assumption~\ref{assump:group-identifiability}.

We next control the baseline discrepancy in the residual sum.
By Assumptions~\ref{assump:mu0-rate} and~\ref{assump:continuous-matching}, the uniform bound
$|\mu_0(X_i)-\mu_0(X_{j_i})|\le\Delta_n$ established above remains valid,
with $\Delta_n=o_p\{(n_{2,t}\log n_{2,t})^{-1/2}\}$.
The separation rate in Theorem~\ref{thm:continuous-power} implies
$\Delta_n=o_p(a_{n_1})$.
Using \eqref{supp:eq:continuous-residual} and the reverse triangle
inequality gives
\begin{equation*}
\left|\sum_{i\in G_{k^*}}\beta_i\right|\ge
\left|\sum_{i\in G_{k^*}}d_n(X_i)\right|
-n_{2,t,k^*}\Delta_n \ge
s_n\sum_{i\in G_{k^*}}d_n(X_i)
-n_{2,t,k^*}\Delta_n.
\end{equation*}
Combining this with \eqref{supp:eq:continuous-group-signal} yields
\begin{equation*}
\frac{\left|\sum_{i\in G_{k^*}}\beta_i\right|}
     {n_{2,t,k^*}a_{n_1}}
\ge
\kappa(1-\eta)-o_p(1)-\frac{\Delta_n}{a_{n_1}}
\end{equation*}
on an event whose probability tends to one.
Since $\kappa(1-\eta)>0$ and $\Delta_n/a_{n_1}\overset{p}{\longrightarrow}0$,
it follows that
\begin{equation*}
\left|\sum_{i\in G_{k^*}}\beta_i\right|
\ge
\frac{\kappa(1-\eta)}{2}\,
n_{2,t,k^*}a_{n_1}
\end{equation*}
with probability tending to one.

The selected index $k^*$ is $\mathcal F_n$-measurable.
Conditional on $\mathcal F_n$, its standardised noise $Z_{n,k^*}$
has mean zero and variance one.
Conditional Chebyshev's inequality therefore gives $Z_{n,k^*}=O_p(1)$.
Moreover, Assumption~\ref{assump:variance-rate} implies
$\widehat\sigma\overset{p}{\longrightarrow}\sigma>0$, so that
$(\sigma/\widehat\sigma)Z_{n,k^*}=O_p(1)$.

By Assumption~\ref{assump:group-size},
$n_{2,t,k^*}\ge\ell_{n_{2,t}}$ with probability tending to one.
The residual-signal bound and variance consistency consequently give,
for some constant $C>0$,
\begin{equation*}
\frac{\left|\sum_{i\in G_{k^*}}\beta_i\right|}
     {\widehat\sigma\sqrt{n_{2,t,k^*}}}
\ge
C\sqrt{\ell_{n_{2,t}}}\,a_{n_1}
\end{equation*}
with probability tending to one.
The group-size and separation-rate conditions imply
\begin{equation*}
\frac{\sqrt{\ell_{n_{2,t}}}\,a_{n_1}}
     {\sqrt{\log n_{2,t}}}
=
\frac{\sqrt{\ell_{n_{2,t}}}}{n_{2,t}^{1/3}}
\frac{n_{2,t}^{1/3}a_{n_1}}{\sqrt{\log n_{2,t}}}
\longrightarrow\infty.
\end{equation*}
Returning to the statistic decomposition,
\begin{equation*}
|T_{k^*}|
\ge
\frac{\left|\sum_{i\in G_{k^*}}\beta_i\right|}
     {\widehat\sigma\sqrt{n_{2,t,k^*}}}
-
\frac{\sigma}{\widehat\sigma}|Z_{n,k^*}|.
\end{equation*}
The first term, divided by $\sqrt{\log n_{2,t}}$, diverges in probability,
whereas the second is $O_p(1)$.
Hence $|T_{k^*}|/\sqrt{\log n_{2,t}}
\overset{p}{\longrightarrow}\infty$, and the same conclusion holds for
$T_{\mathrm{MATE}}/\sqrt{\log n_{2,t}}$.

Finally, the MATE $p$-value formula and the Gaussian tail bound give
\begin{equation*}
\begin{aligned}
p_{\mathrm{MATE}}
&=
1-\{2\Phi(T_{\mathrm{MATE}})-1\}^{K_n}\le
2K_n\{1-\Phi(T_{\mathrm{MATE}})\}\\
&\le
2n_{2,t}\exp(-T_{\mathrm{MATE}}^2/2).
\end{aligned}
\end{equation*}
On $\{T_{\mathrm{MATE}}\ge2\sqrt{\log n_{2,t}}\}$, whose probability
tends to one, the last bound is at most $2/n_{2,t}$.
Therefore $p_{\mathrm{MATE}}\overset{p}{\longrightarrow}0$.
\end{proof}

\section{Theory for binary outcomes}
\label{supp:sec:binary-theory}

We use the binary-outcome setting and procedure in Section~\ref{subsec:mate_binary}.
All fitted functions use only the training sample.
Matching and grouping depend on the training data, assessment covariates
and treatment indicators, and any independent randomisation, but
not on the assessment outcomes.
Matching is without replacement, and the groups are disjoint.
The following conditions supplement
Assumptions~\ref{assump:unconfoundedness} and~\ref{assump:group-size}.

\begin{assumption}[Nondegenerate response probabilities]
\label{supp:assump:binary-probability}
There exists a constant $c_p\in(0,1/2)$ such that $c_p\le p_a(x)\le1-c_p,
\qquad a\in\{0,1\},\quad x\in\mathcal X.$
\end{assumption}

\begin{assumption}[Accuracy of the response probability estimators]
\label{supp:assump:binary-rate}
The estimators $\widehat p_0$ and $\widehat p_1$ take values in $[0,1]$
and satisfy $\|\widehat p_0-p_0\|_\infty
=o_p\{(n_{2,t}\log n_{2,t})^{-1/2}\}$, $ \|\widehat p_1-p_1\|_\infty
=o_p\{(\log n_{2,t})^{-1}\}.$
\end{assumption}

\begin{assumption}[Binary matching accuracy]
\label{supp:assump:binary-matching}
There exists a positive deterministic sequence $t_{n_{2,c}}$ such that $\max_{i\in\mathcal I_{2,t}}
|\widehat p_0(X_i)-\widehat p_0(X_{j_i})|
=O_p(t_{n_{2,c}})$, where $t_{n_{2,c}}=o\{(n_{2,t}\log n_{2,t})^{-1/2}\}$.
\end{assumption}

Assumption~\ref{supp:assump:binary-probability}
bounds the conditional variances of the matched Bernoulli contrasts
away from zero.
The estimator $\widehat p_0$ is used for both matching and variance
estimation, whereas $\widehat p_1$ is used only for variance estimation.
For consistency under the alternative, we also use
Assumptions~\ref{assump:alternative-discrepancy} and~\ref{assump:group-identifiability}.

\begin{proof}[Proof of Corollary~\ref{cor:binary-null}]
Use the conditional framework $\mathcal F_n$ from the proof of
Theorem~\ref{thm:continuous-null}.
Conditional on $\mathcal F_n$, the fitted functions, matched pairs
and groups are fixed.
In the binary-outcome setting, the matched residual can be written as $W_i=\xi_i+\beta_i,$
\begin{equation}
\label{supp:eq:binary-residual}
\begin{aligned}
\xi_i&=\{Y_i-p_1(X_i)\}-\{Y_{j_i}-p_0(X_{j_i})\},\\
\beta_i&=-d_n(X_i)+p_0(X_i)-p_0(X_{j_i}).
\end{aligned}
\end{equation}
Independence across units, unconfoundedness and matching without
replacement ensure that the $\xi_i$ are conditionally independent
with mean zero.
Their conditional variances generally differ across matched pairs.
We first control the residual discrepancy and the variance estimation
error, then calibrate the noise maximum and transfer that calibration
to the binary MATE statistic.

By Assumptions~\ref{supp:assump:binary-rate}
and~\ref{supp:assump:binary-matching}, adding and subtracting
$\widehat p_0$ at the two matched covariate values gives
$|p_0(X_i)-p_0(X_{j_i})|\le\Delta_n$ for every
$i\in\mathcal I_{2,t}$, where
\begin{equation*}
\Delta_n
=
2\|\widehat p_0-p_0\|_\infty
+
\max_{i\in\mathcal I_{2,t}}
|\widehat p_0(X_i)-\widehat p_0(X_{j_i})|
=
o_p\{(n_{2,t}\log n_{2,t})^{-1/2}\}.
\end{equation*}
Under $H_0$, $\|d_n\|_\infty=O_p(r_{n_1})$.
The benchmark-rate condition therefore yields the uniform bound
\begin{equation*}
\max_{i\in\mathcal I_{2,t}}|\beta_i|
\le
\|d_n\|_\infty+\Delta_n
=
o_p\{(n_{2,t}\log n_{2,t})^{-1/2}\}.
\end{equation*}

We next control the group variances.
The conditional variance of $\xi_i$ is
\begin{equation*}
v_i
=
p_1(X_i)\{1-p_1(X_i)\}
+
p_0(X_{j_i})\{1-p_0(X_{j_i})\}.
\end{equation*}
Write $V_k=\sum_{i\in G_k}v_i$.
By Assumption~\ref{supp:assump:binary-probability},
\begin{equation}
\label{supp:eq:binary-true-variance-bounds}
2c_p(1-c_p)n_{2,t,k}
\le V_k\le \frac{n_{2,t,k}}{2}.
\end{equation}
The map $u\mapsto u(1-u)$ is $1$-Lipschitz on $[0,1]$.
Since both the true and fitted probabilities lie in this interval,
\begin{equation*}
\max_{i\in\mathcal I_{2,t}}|\widehat v_i-v_i|
\le
\|\widehat p_0-p_0\|_\infty+
\|\widehat p_1-p_1\|_\infty.
\end{equation*}
Summing within each group and using
\eqref{supp:eq:binary-true-variance-bounds} gives
\begin{equation}
\label{supp:eq:binary-variance-ratio}
\begin{aligned}
\max_{1\le k\le K_n}
\left|\frac{\widehat V_k}{V_k}-1\right|
&\le
\frac{\max_{i\in\mathcal I_{2,t}}|\widehat v_i-v_i|}
     {2c_p(1-c_p)}\\
&\le
\frac{\|\widehat p_0-p_0\|_\infty+
      \|\widehat p_1-p_1\|_\infty}
     {2c_p(1-c_p)}\\
&=
o_p\{(\log n_{2,t})^{-1}\}.
\end{aligned}
\end{equation}
Thus the relative variance error is uniformly negligible over the groups.

To calibrate the noise contribution, define
\begin{equation*}
Z_{n,k}^{\mathrm{bin}}
=
\frac{\sum_{i\in G_k}\xi_i}{\sqrt{V_k}},
\qquad
T^{\mathrm{bin},*}
=
\max_{1\le k\le K_n}|Z_{n,k}^{\mathrm{bin}}|.
\end{equation*}
The variables within each group are conditionally independent but
need not be identically distributed.
The corresponding Berry--Esseen inequality gives
\begin{equation*}
\sup_{t\in\mathbb R}
\left|
\mathbb P(Z_{n,k}^{\mathrm{bin}}\le t\mid\mathcal F_n)-\Phi(t)
\right|
\le
C\frac{\sum_{i\in G_k}
\mathbb E(|\xi_i|^3\mid\mathcal F_n)}
{V_k^{3/2}}\le
\frac{C}{\sqrt{n_{2,t,k}}}.
\end{equation*}
The last inequality follows from $|\xi_i|\le2$ and
\eqref{supp:eq:binary-true-variance-bounds}.
Applying this bound at the endpoints of $[-t,t]$ gives the
corresponding approximation for $|Z_{n,k}^{\mathrm{bin}}|$.
Conditional independence across the disjoint groups then implies
\begin{equation*}
\mathbb P(T^{\mathrm{bin},*}\le t\mid\mathcal F_n)
=
\prod_{k=1}^{K_n}
\mathbb P(|Z_{n,k}^{\mathrm{bin}}|\le t\mid\mathcal F_n).
\end{equation*}
Using the product-difference inequality from the proof of
Theorem~\ref{thm:continuous-null}, on
$\mathcal E_n=\{\min_k n_{2,t,k}\ge\ell_{n_{2,t}}\}$,
\begin{equation*}
\begin{aligned}
\delta_n^{\mathrm{bin}}
&:=
\sup_{t\ge0}
\left|
\mathbb P(T^{\mathrm{bin},*}\le t\mid\mathcal F_n)-F_{K_n}(t)
\right|\\
&\le
C\sum_{k=1}^{K_n}n_{2,t,k}^{-1/2}
\le
\frac{CK_n}{\sqrt{\ell_{n_{2,t}}}}\\
&\le
\frac{Cn_{2,t}}{\ell_{n_{2,t}}^{3/2}}.
\end{aligned}
\end{equation*}
By Assumption~\ref{assump:group-size},
$\mathbb P(\mathcal E_n)\to1$ and
$\ell_{n_{2,t}}=\omega(n_{2,t}^{2/3})$.
Hence $\delta_n^{\mathrm{bin}}\overset{p}{\longrightarrow}0$.

For each fixed $u\in(0,1)$, evaluating the conditional approximation
at the $\mathcal F_n$-measurable quantile $F_{K_n}^{-1}(u)$ yields
\begin{equation*}
\left|
\mathbb P\{F_{K_n}(T^{\mathrm{bin},*})\le u\mid\mathcal F_n\}-u
\right|
\le
\delta_n^{\mathrm{bin}}.
\end{equation*}
Since $0\le\delta_n^{\mathrm{bin}}\le1$, taking expectations gives
$F_{K_n}(T^{\mathrm{bin},*})
\overset{d}{\longrightarrow}\operatorname{Unif}(0,1)$.
The same approximation and the Gaussian union bound, evaluated at
$t=2\sqrt{\log n_{2,t}}$, also give
$T^{\mathrm{bin},*}=O_p(\sqrt{\log n_{2,t}})$.

It remains to control the effect of the residual discrepancy and
the estimated variances.
The group statistic satisfies
\begin{equation*}
T_k^{\mathrm{bin}}
=
\sqrt{\frac{V_k}{\widehat V_k}}\,Z_{n,k}^{\mathrm{bin}}
+
\frac{\sum_{i\in G_k}\beta_i}{\sqrt{\widehat V_k}}.
\end{equation*}
By \eqref{supp:eq:binary-variance-ratio},
$\widehat V_k\ge V_k/2\ge c_p(1-c_p)n_{2,t,k}$ for all groups
with probability tending to one, and
\begin{equation*}
\max_{1\le k\le K_n}
\left|\sqrt{\frac{V_k}{\widehat V_k}}-1\right|
=
o_p\{(\log n_{2,t})^{-1}\}.
\end{equation*}
Consequently, on an event whose probability tends to one,
\begin{equation*}
\begin{aligned}
|T_{\mathrm{MATE}}^{\mathrm{bin}}-T^{\mathrm{bin},*}|
&\le
T^{\mathrm{bin},*}
\max_{1\le k\le K_n}
\left|\sqrt{\frac{V_k}{\widehat V_k}}-1\right|+
\frac{\sqrt{n_{2,t}}}{\sqrt{c_p(1-c_p)}}
\max_{i\in\mathcal I_{2,t}}|\beta_i|\\
&=
o_p\{(\log n_{2,t})^{-1/2}\}.
\end{aligned}
\end{equation*}
The first term is controlled by the variance-ratio rate and the
stochastic order of the noise maximum.
The second is controlled by the uniform residual-discrepancy bound.

The reference-density bound
\eqref{supp:eq:continuous-reference-density-bound} now gives
\begin{equation*}
|F_{K_n}(T_{\mathrm{MATE}}^{\mathrm{bin}})
-F_{K_n}(T^{\mathrm{bin},*})|
\le
C\sqrt{\log(2K_n)}
|T_{\mathrm{MATE}}^{\mathrm{bin}}-T^{\mathrm{bin},*}|\overset{p}{\longrightarrow}0,
\end{equation*}
where $K_n\le n_{2,t}$.
Combining this with the calibration of the noise maximum establishes
\begin{equation*}
p_{\mathrm{MATE}}^{\mathrm{bin}}
=
1-F_{K_n}(T_{\mathrm{MATE}}^{\mathrm{bin}})
\overset{d}{\longrightarrow}
\operatorname{Unif}(0,1).
\end{equation*}
\end{proof}

\begin{proof}[Proof of Corollary~\ref{cor:binary-power}]
Retain the notation from the preceding proof.
The variance-ratio bound \eqref{supp:eq:binary-variance-ratio}
uses only the response-probability conditions and therefore also
holds under $H_1$.
Thus the event
\begin{equation*}
\mathcal A_n
=
\left\{
\max_{1\le k\le K_n}
\left|\frac{\widehat V_k}{V_k}-1\right|
\le\frac12
\right\}
\end{equation*}
has probability tending to one.
On this event, for every group,
\begin{equation*}
\frac{V_k}{2}
\le \widehat V_k
\le \frac{n_{2,t,k}}{2}.
\end{equation*}
The lower bound will control the standardised noise, while the upper
bound will provide a lower bound for the standardised signal.

Let $\mathcal R_n$, $s_n$ and $k^*$ be supplied by
Assumptions~\ref{assump:alternative-discrepancy} and~\ref{assump:group-identifiability}.
The separation and coverage argument in the proof of
Theorem~\ref{thm:continuous-power} gives
\begin{equation*}
\begin{aligned}
\frac{s_n}{n_{2,t,k^*}a_{n_1}}
\sum_{i\in G_{k^*}}d_n(X_i)
&\ge
\kappa\frac{N_{k^*}(\mathcal R_n)}{n_{2,t,k^*}}-
\frac{\sum_{i\in G_{k^*}}[-s_nd_n(X_i)]_+}
     {n_{2,t,k^*}a_{n_1}}\\
&\ge
\kappa(1-\eta)-o_p(1)
\end{aligned}
\end{equation*}
on an event whose probability tends to one.

The baseline bound $\Delta_n$ established above also uses only the
response-probability and matching conditions.
It therefore remains valid under $H_1$, and the separation rate gives
$\Delta_n=o_p(a_{n_1})$.
Using \eqref{supp:eq:binary-residual} and the reverse triangle
inequality,
\begin{equation*}
\begin{aligned}
\frac{\left|\sum_{i\in G_{k^*}}\beta_i\right|}
     {n_{2,t,k^*}a_{n_1}}
&\ge
\frac{s_n\sum_{i\in G_{k^*}}d_n(X_i)}
     {n_{2,t,k^*}a_{n_1}}
-\frac{\Delta_n}{a_{n_1}}\\
&\ge
\kappa(1-\eta)-o_p(1).
\end{aligned}
\end{equation*}
Set $c_{\mathrm{sig}}=\kappa(1-\eta)/2>0$.
It follows that
\begin{equation*}
\left|\sum_{i\in G_{k^*}}\beta_i\right|
\ge
c_{\mathrm{sig}}\,n_{2,t,k^*}a_{n_1}
\end{equation*}
with probability tending to one.

By the upper bound for $\widehat V_{k^*}$ and
Assumption~\ref{assump:group-size},
\begin{equation*}
\frac{\left|\sum_{i\in G_{k^*}}\beta_i\right|}
     {\sqrt{\widehat V_{k^*}}}
\ge
c_{\mathrm{sig}}\sqrt{\ell_{n_{2,t}}}\,a_{n_1}
\end{equation*}
with probability tending to one.
The group-size and separation-rate conditions imply
\begin{equation*}
\frac{\sqrt{\ell_{n_{2,t}}}\,a_{n_1}}
     {\sqrt{\log n_{2,t}}}
=
\frac{\sqrt{\ell_{n_{2,t}}}}{n_{2,t}^{1/3}}
\frac{n_{2,t}^{1/3}a_{n_1}}{\sqrt{\log n_{2,t}}}
\longrightarrow\infty.
\end{equation*}

To control the noise in the selected group, note that $k^*$ is
$\mathcal F_n$-measurable.
Conditional on $\mathcal F_n$, its noise sum has mean zero and,
on $\mathcal A_n$,
\begin{equation*}
\operatorname{Var}\left(
\frac{\sum_{i\in G_{k^*}}\xi_i}{\sqrt{\widehat V_{k^*}}}
\ \middle|\ \mathcal F_n
\right)
=
\frac{V_{k^*}}{\widehat V_{k^*}}
\le2.
\end{equation*}
Since $\mathbb P(\mathcal A_n)\to1$, conditional Chebyshev's
inequality gives
$\sum_{i\in G_{k^*}}\xi_i/\sqrt{\widehat V_{k^*}}=O_p(1)$.

The residual decomposition now yields
\begin{equation*}
|T_{k^*}^{\mathrm{bin}}|
\ge
\frac{\left|\sum_{i\in G_{k^*}}\beta_i\right|}
     {\sqrt{\widehat V_{k^*}}}
-
\frac{\left|\sum_{i\in G_{k^*}}\xi_i\right|}
     {\sqrt{\widehat V_{k^*}}}.
\end{equation*}
The standardised signal dominates $\sqrt{\log n_{2,t}}$, whereas
the standardised noise is $O_p(1)$.
Hence $|T_{k^*}^{\mathrm{bin}}|/\sqrt{\log n_{2,t}}
\overset{p}{\longrightarrow}\infty$.
Since $T_{\mathrm{MATE}}^{\mathrm{bin}}\ge|T_{k^*}^{\mathrm{bin}}|$,
the same conclusion holds for the MATE statistic.

Finally, the reference-distribution tail bound gives
\begin{equation*}
p_{\mathrm{MATE}}^{\mathrm{bin}}
\le
2K_n\{1-\Phi(T_{\mathrm{MATE}}^{\mathrm{bin}})\}\le
2n_{2,t}\exp\{-(T_{\mathrm{MATE}}^{\mathrm{bin}})^2/2\}.
\end{equation*}
On $\{T_{\mathrm{MATE}}^{\mathrm{bin}}
\ge2\sqrt{\log n_{2,t}}\}$, whose probability tends to one,
the last bound is at most $2/n_{2,t}$.
Therefore $p_{\mathrm{MATE}}^{\mathrm{bin}}
\overset{p}{\longrightarrow}0$.
\end{proof}

The preceding proofs use a separately fitted $\widehat p_1$
for variance estimation.
We next consider the construction described in Section~\ref{subsec:mate_binary},
which forms a working treated response probability from
$\widehat p_0$ and the candidate CATE estimate without a separate treated-response regression.
For a fixed $0<\delta<c_p$, let
$\Pi_\delta(u)=\min\{1-\delta,\max(\delta,u)\}$ and define
\begin{equation}
\label{supp:eq:projected-probabilities}
\begin{aligned}
\widetilde p_0(x)
&=\Pi_\delta\{\widehat p_0(x)\},\\
\widetilde p_1(x)
&=\Pi_\delta\{\widehat p_0(x)+\widehat\tau(x)\}.
\end{aligned}
\end{equation}
The resulting pairwise working variance is
\begin{equation}
\label{supp:eq:projected-pair-variance}
\widehat v_i^{\mathrm{null}}
=\widetilde p_1(X_i)\{1-\widetilde p_1(X_i)\}+
\widetilde p_0(X_{j_i})\{1-\widetilde p_0(X_{j_i})\}.
\end{equation}
Write $\widehat V_k^{\mathrm{null}}
=\sum_{i\in G_k}\widehat v_i^{\mathrm{null}}$.
Let $p_{\mathrm{MATE}}^{\mathrm{null}}$ be the $p$-value obtained by
using these group variances in the binary MATE statistic.
Projection applies only to the probabilities used in the variance:
matching uses $\widehat p_0$, and the residual remains
$W_i=D_i-\widehat\tau(X_i)$.

\begin{corollary}[Projected variance construction]
\label{supp:cor:projected-variance}
Under the binary-outcome setting, suppose that
Assumptions~\ref{assump:unconfoundedness} and~\ref{assump:group-size} and
Assumptions~\ref{supp:assump:binary-probability}
and~\ref{supp:assump:binary-matching} hold, together with the
requirements on $\widehat p_0$ in
Assumption~\ref{supp:assump:binary-rate}.
For the construction in
\eqref{supp:eq:projected-probabilities}--\eqref{supp:eq:projected-pair-variance},
the following conclusions hold.

Under $H_0$, if
$r_{n_1}=o\{(n_{2,t}\log n_{2,t})^{-1/2}\}$, then
$p_{\mathrm{MATE}}^{\mathrm{null}}
\overset{d}{\longrightarrow}\operatorname{Unif}(0,1)$.

Under $H_1$, suppose additionally that
Assumptions~\ref{assump:alternative-discrepancy} and~\ref{assump:group-identifiability} hold.
If $a_{n_1}=\omega\{\sqrt{\log n_{2,t}}/n_{2,t}^{1/3}\}$, then
$p_{\mathrm{MATE}}^{\mathrm{null}}\overset{p}{\longrightarrow}0$.
\end{corollary}

The identity $p_1=p_0+\tau$ holds throughout the binary-outcome setting.
Under $H_0$, the accuracy of $\widehat p_0$ and $\widehat\tau$
ensures sufficiently accurate variance estimation.
Under $H_1$, projection provides a nondegenerate working variance
for the consistency argument.

\begin{proof}[Proof of
Corollary~\ref{supp:cor:projected-variance}]
Retain the conditional framework and binary residual decomposition
from the preceding proofs.
It remains to verify the variance properties required by those arguments.

Since $0<\delta<c_p$, the projection fixes the true probabilities:
$\Pi_\delta\{p_a(x)\}=p_a(x)$ for $a\in\{0,1\}$.
It is also $1$-Lipschitz.
Hence $\|\widetilde p_0-p_0\|_\infty
\le\|\widehat p_0-p_0\|_\infty$ and, using $p_1=p_0+\tau$,
\begin{equation*}
\|\widetilde p_1-p_1\|_\infty
\le
\|\widehat p_0-p_0\|_\infty
+
\|\widehat\tau-\tau\|_\infty.
\end{equation*}
Under $H_0$, the control-response and benchmark-rate conditions
therefore give
$\max_{a\in\{0,1\}}\|\widetilde p_a-p_a\|_\infty
=o_p\{(n_{2,t}\log n_{2,t})^{-1/2}\}$.
The variance-ratio argument in
\eqref{supp:eq:binary-variance-ratio} consequently yields
$\max_k|\widehat V_k^{\mathrm{null}}/V_k-1|
=o_p\{(\log n_{2,t})^{-1}\}$.
The remaining calibration steps in the proof of
Corollary~\ref{cor:binary-null} apply with
$\widehat V_k^{\mathrm{null}}$ replacing $\widehat V_k$,
giving $p_{\mathrm{MATE}}^{\mathrm{null}}
\overset{d}{\longrightarrow}\operatorname{Unif}(0,1)$.

Under $H_1$, we use the bounds supplied directly by projection:
\begin{equation*}
2\delta(1-\delta)n_{2,t,k}
\le
\widehat V_k^{\mathrm{null}}
\le
\frac{n_{2,t,k}}{2}.
\end{equation*}
For the $\mathcal F_n$-measurable detection group $k^*$,
the standardised noise has conditional mean zero and variance
\begin{equation*}
\operatorname{Var}\left(
\frac{\sum_{i\in G_{k^*}}\xi_i}
     {\sqrt{\widehat V_{k^*}^{\mathrm{null}}}}
\ \middle|\ \mathcal F_n
\right)
=
\frac{V_{k^*}}{\widehat V_{k^*}^{\mathrm{null}}}
\le
\frac{1}{4\delta(1-\delta)}.
\end{equation*}
Thus this noise term is $O_p(1)$.
The upper variance bound preserves the standardised residual-signal
lower bound established in the proof of
Corollary~\ref{cor:binary-power}.
Its separation-rate and reference-tail arguments therefore give
$p_{\mathrm{MATE}}^{\mathrm{null}}
\overset{p}{\longrightarrow}0$.
\end{proof}

\section{Additional theory for M-LATE}
\label{supp:sec:local-theory}

We work under the continuous-outcome model in Section~\ref{sec:setup}
and maintain Assumptions~\ref{assump:unconfoundedness} and~\ref{assump:error-moment}.
The following four assumptions specify the additional local
regularity conditions.

\begin{assumption}[Local smoothness at $x_0$]
\label{supp:assump:local-smoothness}
There exist a fixed constant $\delta_0>0$,
a finite nonnegative constant $L_\tau$,
and a nonnegative random sequence
$L_{\widehat\tau,n_1}=O_p(1)$ such that, for every
$x\in B(x_0,\delta_0)$,
$|\tau(x)-\tau(x_0)|\leq L_\tau\|x-x_0\|$
and
$|\widehat\tau(x)-\widehat\tau(x_0)|
\leq L_{\widehat\tau,n_1}\|x-x_0\|$.
\end{assumption}

\begin{assumption}[Consistency of the local variance estimator]
\label{supp:assump:local-variance}
The local variance estimator satisfies
$|\widehat\sigma_{\mathrm{loc}}^2-\sigma_{\mathrm{loc}}^2|
=o_p(1)$.
\end{assumption}

\begin{assumption}[Convergence rate of the control response estimator]
\label{supp:assump:local-mu0}
There exists a positive deterministic sequence
$u_{n_1,\mathrm{loc}}$ such that
$\|\widehat\mu_0-\mu_0\|_\infty=O_p(u_{n_1,\mathrm{loc}})$
and
$\sqrt{n_{\rho_n}}u_{n_1,\mathrm{loc}}
\overset{p}{\longrightarrow}0$.
\end{assumption}

\begin{assumption}[Local matching accuracy]
\label{supp:assump:local-matching}
There exists a positive deterministic sequence
$b_{n_{2,c},\mathrm{loc}}$ such that
\begin{equation*}
\max_{\substack{i\in\mathcal I_{\rho_n}(x_0)\\1\leq m\leq k}}
\left|\widehat\mu_0(X_i)
-\widehat\mu_0(X_{j_{i,m}})\right|
=
O_p(b_{n_{2,c},\mathrm{loc}}).
\end{equation*}
Moreover,
$\sqrt{n_{\rho_n}}b_{n_{2,c},\mathrm{loc}}
\overset{p}{\longrightarrow}0$.
\end{assumption}

Assumption~\ref{supp:assump:local-smoothness} controls the local variation of both $\tau$ and $\widehat\tau$.
Assumptions~\ref{supp:assump:local-mu0}
and~\ref{supp:assump:local-matching} ensure that the baseline
matching discrepancy is uniformly $o_p(n_{\rho_n}^{-1/2})$
over the local treated sample.
The proofs of Theorems~\ref{thm:local-null} and~\ref{thm:local-power} follow.

\begin{proof}[Proof of Theorem~\ref{thm:local-null}]
Use the conditioning $\sigma$-field $\mathcal F_n$ introduced
in Appendix~\ref{supp:sec:continuous-theory}.
The local index set and matching map are $\mathcal F_n$-measurable.
For each $i\in\mathcal I_{\rho_n}(x_0)$, define
$\xi_i^{\mathrm{loc}}
=\varepsilon_{i,1}
-k^{-1}\sum_{m=1}^k\varepsilon_{j_{i,m},0}$.
Since the matched sets are disjoint, the continuous-outcome
model and Assumption~\ref{assump:unconfoundedness} imply that these
variables are conditionally independent and identically
distributed, with mean zero and variance
$\sigma_{\mathrm{loc}}^2$.
Their third absolute moment is finite by
Assumption~\ref{assump:error-moment} and the fixed choice of $k$.

We work on the event
$\{n_{\rho_n}\geq1,\widehat\sigma_{\mathrm{loc}}^2>0\}$,
whose probability tends to one.
Arbitrary definitions of the statistics on its complement
do not affect the limits below.

Centering the CATE discrepancy at $x_0$ gives
\begin{equation}
\label{supp:eq:local-residual-decomposition}
W_i^{\mathrm{loc}}
=
\xi_i^{\mathrm{loc}}
+\{\tau(x_0)-\widehat\tau(x_0)\}
+R_i^{\mathrm{loc}},
\end{equation}
where
\begin{equation*}
R_i^{\mathrm{loc}}
=
\{\tau(X_i)-\tau(x_0)\}
+\{\widehat\tau(x_0)-\widehat\tau(X_i)\}+\mu_0(X_i)
-\frac{1}{k}\sum_{m=1}^k\mu_0(X_{j_{i,m}}).
\end{equation*}
Let
$b_i^{\mathrm{loc}}
=\tau(x_0)-\widehat\tau(x_0)+R_i^{\mathrm{loc}}$
and define
\begin{equation*}
T_1
=
\frac{\sum_{i\in\mathcal I_{\rho_n}(x_0)}\xi_i^{\mathrm{loc}}}
{\sqrt{n_{\rho_n}\sigma_{\mathrm{loc}}^2}},
\quad T_2=
\left(\sqrt{ \frac{\sigma_{\mathrm{loc}}^2}{\widehat\sigma_{\mathrm{loc}}^2} }-1 \right)\cdot T_1,\quad
T_3
=
\frac{\sum_{i\in\mathcal I_{\rho_n}(x_0)}b_i^{\mathrm{loc}}}
{\sqrt{n_{\rho_n}\widehat\sigma_{\mathrm{loc}}^2}}.
\end{equation*}
Then
$T_{\mathrm{M\text{-}LATE}}(x_0)=T_1+T_2+T_3$.
We first establish the normal limit of $T_1$ and then
show that $T_2$ and $T_3$ are negligible.

For $n_{\rho_n}\geq1$, the conditional Berry--Esseen bound is
\begin{equation*}
\sup_{z\in\mathbb R}
\left|
\mathbb P(T_1\leq z\mid\mathcal F_n)-\Phi(z)
\right|
\leq
\frac{C}{\sqrt{n_{\rho_n}}},
\end{equation*}
where $C$ is a finite constant depending only on $k$
and the error distributions.
The conditional approximation error is bounded by one
and converges to zero in probability because
$n_{\rho_n}\overset{p}{\longrightarrow}\infty$.
Its expectation therefore converges to zero.
Taking expectations yields
$T_1\overset{d}{\longrightarrow}N(0,1)$,
and hence $T_1=O_p(1)$.

By Assumption~\ref{supp:assump:local-variance},
$\widehat\sigma_{\mathrm{loc}}^2
\overset{p}{\longrightarrow}\sigma_{\mathrm{loc}}^2>0$.
The continuous mapping theorem gives
$\sqrt{\sigma_{\mathrm{loc}}^2/
\widehat\sigma_{\mathrm{loc}}^2}-1=o_p(1)$.
Consequently, $T_2=o_p(1)$.

To control the baseline discrepancy, write
\begin{equation*}
\Delta_n^{\mathrm{loc}}
=
2\|\widehat\mu_0-\mu_0\|_\infty
+
\max_{\substack{i\in\mathcal I_{\rho_n}(x_0)\\1\leq m\leq k}}
\left|
\widehat\mu_0(X_i)-\widehat\mu_0(X_{j_{i,m}})
\right|.
\end{equation*}
Inserting $\widehat\mu_0$ at the treated and matched control
covariates and applying the triangle inequality gives
$|\mu_0(X_i)-k^{-1}\sum_{m=1}^k\mu_0(X_{j_{i,m}})|
\leq\Delta_n^{\mathrm{loc}}$
for every local treated observation.
Assumptions~\ref{supp:assump:local-mu0}
and~\ref{supp:assump:local-matching} imply
$\sqrt{n_{\rho_n}}\Delta_n^{\mathrm{loc}}
\overset{p}{\longrightarrow}0$.

The sample-size and radius conditions imply
$\rho_n\overset{p}{\longrightarrow}0$.
On the event $\{\rho_n\leq\delta_0\}$,
Assumption~\ref{supp:assump:local-smoothness} therefore gives
the uniform bound
\begin{equation}
\label{supp:eq:local-remainder-bound}
\max_{i\in\mathcal I_{\rho_n}(x_0)}|R_i^{\mathrm{loc}}|
\leq
(L_\tau+L_{\widehat\tau,n_1})\rho_n
+\Delta_n^{\mathrm{loc}}.
\end{equation}
Since $L_{\widehat\tau,n_1}=O_p(1)$ and
$\sqrt{n_{\rho_n}}\rho_n\overset{p}{\longrightarrow}0$,
it follows that
$\sqrt{n_{\rho_n}}
\max_{i\in\mathcal I_{\rho_n}(x_0)}|R_i^{\mathrm{loc}}|
\overset{p}{\longrightarrow}0$.

Under the local null,
$|\widehat\tau(x_0)-\tau(x_0)|=O_p(r_{n_1,\mathrm{loc}})$.
Together with
$\sqrt{n_{\rho_n}}r_{n_1,\mathrm{loc}}
\overset{p}{\longrightarrow}0$,
the preceding bound yields
\begin{equation*}
|T_3|
\leq
\frac{\sqrt{n_{\rho_n}}}
{\sqrt{\widehat\sigma_{\mathrm{loc}}^2}}
\left\{
|\tau(x_0)-\widehat\tau(x_0)|
+
\max_{i\in\mathcal I_{\rho_n}(x_0)}|R_i^{\mathrm{loc}}|
\right\}
=o_p(1).
\end{equation*}
Thus $T_{\mathrm{M\text{-}LATE}}(x_0)=T_1+o_p(1)$,
and Slutsky's theorem gives
$T_{\mathrm{M\text{-}LATE}}(x_0)
\overset{d}{\longrightarrow}N(0,1)$.
For $Z\sim N(0,1)$,
$2\{1-\Phi(|Z|)\}\sim\operatorname{Unif}(0,1)$.
The continuous mapping theorem therefore gives
$p_{\mathrm{M\text{-}LATE}}(x_0)
\overset{d}{\longrightarrow}\operatorname{Unif}(0,1)$.
\end{proof}

\begin{proof}[Proof of Theorem~\ref{thm:local-power}]
The conditional noise argument and variance consistency
in the preceding proof use only the shared assumptions
and the condition
$n_{\rho_n}\overset{p}{\longrightarrow}\infty$.
Hence $T_1=O_p(1)$ and $T_2=o_p(1)$ also hold under the
local alternative.
The uniform remainder bound likewise gives
$\sqrt{n_{\rho_n}}
\max_{i\in\mathcal I_{\rho_n}(x_0)}|R_i^{\mathrm{loc}}|
\overset{p}{\longrightarrow}0$.

The bias sum satisfies
\begin{equation*}
\sum_{i\in\mathcal I_{\rho_n}(x_0)}b_i^{\mathrm{loc}}
=
n_{\rho_n}\{\tau(x_0)-\widehat\tau(x_0)\}
+
\sum_{i\in\mathcal I_{\rho_n}(x_0)}R_i^{\mathrm{loc}}.
\end{equation*}
By the separation condition, the event
$A_n=\{|\widehat\tau(x_0)-\tau(x_0)|
\geq\kappa a_{n_1,\mathrm{loc}}\}$
has probability tending to one.
On $A_n$, the reverse triangle inequality gives
\begin{equation*}
\frac{
\left|\sum_{i\in\mathcal I_{\rho_n}(x_0)}b_i^{\mathrm{loc}}\right|
}{\sqrt{n_{\rho_n}}}
\geq
\kappa\sqrt{n_{\rho_n}}a_{n_1,\mathrm{loc}}
-
\sqrt{n_{\rho_n}}
\max_{i\in\mathcal I_{\rho_n}(x_0)}|R_i^{\mathrm{loc}}|.
\end{equation*}
The first term on the right diverges in probability,
while the second converges to zero.
Since
$\widehat\sigma_{\mathrm{loc}}^2
\overset{p}{\longrightarrow}\sigma_{\mathrm{loc}}^2>0$,
we obtain $|T_3|\overset{p}{\longrightarrow}\infty$.
Consequently,
\begin{equation*}
|T_{\mathrm{M\text{-}LATE}}(x_0)|
\geq |T_3|-|T_1|-|T_2|
\overset{p}{\longrightarrow}\infty.
\end{equation*}
It follows that
$p_{\mathrm{M\text{-}LATE}}(x_0)
=2[1-\Phi\{|T_{\mathrm{M\text{-}LATE}}(x_0)|\}]
\overset{p}{\longrightarrow}0$.
\end{proof}

We next justify a radius range satisfying the neighborhood-size
and localization conditions in
Theorems~\ref{thm:local-null} and~\ref{thm:local-power}.

For a deterministic sequence $\rho_n\to0$, continuity of $f_t$
near the interior point $x_0$, with $f_t(x_0)>0$, gives
\begin{equation*}
p_{\rho_n}(x_0)
=
\int_{B(x_0,\rho_n)}f_t(x)\,dx
=
V_pf_t(x_0)\rho_n^p\{1+o(1)\}.
\end{equation*}
Conditional on $n_{2,t}$,
$n_{\rho_n}\sim
\operatorname{Binomial}\{n_{2,t},p_{\rho_n}(x_0)\}$.
Its conditional mean is $n_{2,t}p_{\rho_n}(x_0)$
and its conditional variance is
$n_{2,t}p_{\rho_n}(x_0)\{1-p_{\rho_n}(x_0)\}$.

Suppose first that $n_{2,t}\rho_n^p\to\infty$.
Then $n_{2,t}p_{\rho_n}(x_0)\to\infty$,
and Chebyshev's inequality gives, for every $\epsilon>0$,
\begin{equation*}
\mathbb P\left\{
\left|
\frac{n_{\rho_n}}{n_{2,t}p_{\rho_n}(x_0)}-1
\right|>\epsilon
\;\middle|\;n_{2,t}
\right\}
\leq
\frac{1-p_{\rho_n}(x_0)}
{\epsilon^2 n_{2,t}p_{\rho_n}(x_0)}.
\end{equation*}
The conditional probability is bounded by one and tends
to zero, so taking expectations yields
$n_{\rho_n}/\{n_{2,t}p_{\rho_n}(x_0)\}
\overset{p}{\longrightarrow}1$.
Combining this with the neighborhood-probability expansion gives
\begin{equation}
\label{supp:eq:local-count-concentration}
\frac{n_{\rho_n}}
{n_{2,t}V_pf_t(x_0)\rho_n^p}
\overset{p}{\longrightarrow}1.
\end{equation}
In particular,
$n_{\rho_n}\overset{p}{\longrightarrow}\infty$.

The same concentration result implies
\begin{equation*}
\sqrt{n_{\rho_n}}\rho_n
=
\sqrt{n_{2,t}V_pf_t(x_0)\rho_n^{p+2}}
\{1+o_p(1)\}.
\end{equation*}
Thus $n_{2,t}\rho_n^{p+2}\to0$ ensures
$\sqrt{n_{\rho_n}}\rho_n\overset{p}{\longrightarrow}0$.
The two requirements
$n_{2,t}\rho_n^p\to\infty$
and $n_{2,t}\rho_n^{p+2}\to0$
are equivalent to the radius range
\begin{equation}
\label{supp:eq:local-radius-range}
n_{2,t}^{-1/p}
\prec \rho_n
\prec n_{2,t}^{-1/(p+2)}.
\end{equation}
The lower bound ensures that the local sample size grows,
while the upper bound makes neighborhood variation negligible
at the local stochastic scale.
The remaining requirements on nuisance estimation, matching
and the estimation error at $x_0$ are those of the
respective theorems.

\section{Additional simulation details and results}
\label{supp:sec:simulations}

This appendix provides additional details for the simulations in Section~\ref{sec:simulation} and the motivating examples in Section~\ref{subsec:local-motivation}.

\subsection{Global assessment}
\label{supp:subsec:global-simulations}

We retain the data-generating mechanisms and learner specifications
specified in Section~\ref{subsec:global-simulation}.
XGBoost regressions use 300 boosting rounds, a maximum tree depth
of 2, a learning rate of 0.03, and row and column subsampling rates
of 0.8 and 0.4, respectively, with
\texttt{min\_child\_weight}$=10$,
\texttt{lambda}$=5$ and \texttt{alpha}$=1$.
Causal forests use 2000 trees, and the Lasso penalty is selected
by minimizing the cross-validation error.

To examine the effect of the number of groups, we retain the grouping
rule adopted for each case in Section~\ref{subsec:global-simulation}.
Cases~1, 2, 5 and~6 use $\widehat\mu_0$-based grouping,
and Case~4 uses $\widehat\tau$-based grouping,
with $K\in\{4,5,6,10\}$.
For Case~3, we consider joint partitions of sizes
$2\times2$, $2\times3$, $3\times2$ and $3\times3$,
first partitioning by $\widehat\mu_0$ and then by $\widehat\tau$
within each baseline-score group.
Within each replication, the fitted functions and matched pairs
are held fixed across these configurations.
Tables~\ref{supp:tab:global-group-counts-123}
and~\ref{supp:tab:global-group-counts-456}
report rejection frequencies over $B=500$ replications
at the $5\%$ significance level.

The principal rejection patterns in Table~\ref{tab:global-simulation-rejection}
persist across the configurations considered.
Rejection frequencies remain low in Case~1, while both omitted-effect
settings in Cases~2 and~3 yield frequent rejection,
with lower frequencies in the threshold setting of Case~3.
The Lasso-based learners have low rejection frequencies under
the sparse linear structure of Case~5, but are frequently rejected
under the nonlinear structure of Case~6.
In Cases~4 and~6, the XGBoost-based learners are rejected less often
than their linear or Lasso counterparts.

\begin{figure}[tbp]
\centering
\includegraphics[width=\textwidth]
{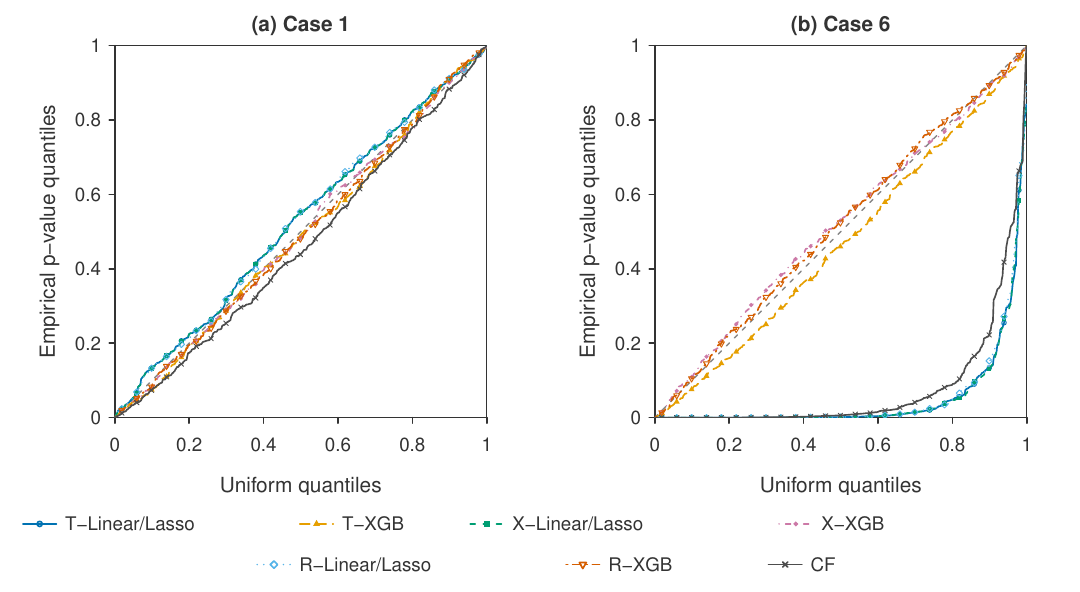}
\caption{
Empirical $p$-value quantiles against $\operatorname{Unif}(0,1)$
quantiles for global MATE over $B=500$ replications.
Panels~(a) and~(b) show Cases~1 and~6 with
$\widehat\mu_0$-based grouping using $K=4$ and $K=5$, respectively.
Linear learners are used in Case~1 and their Lasso counterparts
in Case~6.
The dashed diagonal is the uniform reference.
}
\label{supp:fig:global-pvalue-qq}
\end{figure}

Figure~\ref{supp:fig:global-pvalue-qq} provides $p$-value QQ plots
for Cases~1 and~6 using the configurations specified in Section~\ref{subsec:global-simulation}.
The curves in Case~1 lie close to the diagonal,
supporting finite-sample calibration.
In Case 6, the Lasso-based learners and CF show a greater concentration of small p-values than the XGBoost-based learners.

\begin{figure}[tbp]
\centering
\includegraphics[width=\textwidth]{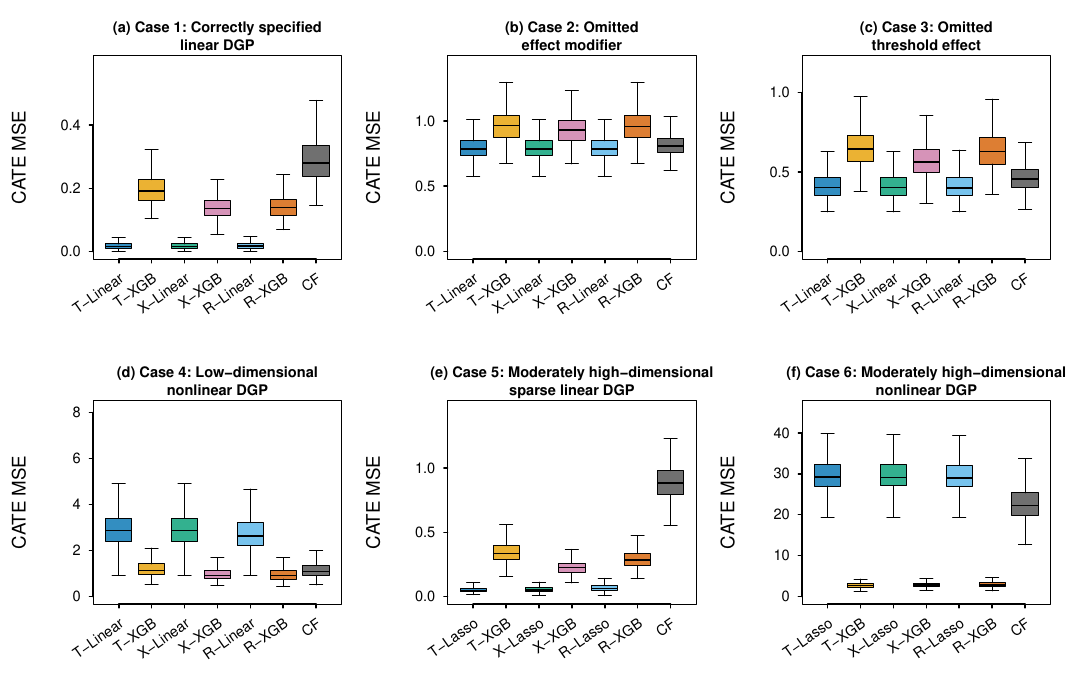}
\caption{
Boxplots of CATE mean squared errors over $B=500$ simulation
replications in Cases~1--6.
Within each replication, MSE is computed over all treated
observations in the assessment sample by averaging the squared
differences between the estimated and true CATE values.
Linear learners are used in Cases~1--4 and their Lasso
counterparts in Cases~5 and~6.
The vertical scales differ across panels.
}
\label{supp:fig:global-cate-mse}
\end{figure}

To complement the MATE assessments, we also evaluated CATE mean squared error using the known treatment-effect functions. Figure~\ref{supp:fig:global-cate-mse} presents boxplots of these errors across replications in Cases~1--6.
The linear and Lasso-based learners have small errors in Cases~1 and~5, respectively, whereas the XGBoost-based learners achieve lower errors in Cases~4 and~6.

\begin{table}[tbp]
\centering
\caption{Empirical rejection frequencies of global MATE
under different grouping configurations in Cases~1--3.}
\label{supp:tab:global-group-counts-123}
\small
\setlength{\tabcolsep}{10pt}
\begin{tabular}{lcccc}
\toprule
\multicolumn{5}{l}{
  \textit{Case~1: $\widehat\mu_0$-based grouping}
} \\
Method
& $K=4$\,\textsuperscript{*}
& $K=5$
& $K=6$
& $K=10$ \\
\midrule
T-Linear & 0.046 & 0.028 & 0.038 & 0.042 \\
T-XGB    & 0.066 & 0.050 & 0.064 & 0.056 \\
X-Linear & 0.046 & 0.028 & 0.038 & 0.042 \\
X-XGB    & 0.056 & 0.042 & 0.052 & 0.052 \\
R-Linear & 0.046 & 0.028 & 0.038 & 0.042 \\
R-XGB    & 0.058 & 0.046 & 0.060 & 0.056 \\
CF       & 0.072 & 0.062 & 0.068 & 0.078 \\
\midrule
\multicolumn{5}{l}{
  \textit{Case~2: $\widehat\mu_0$-based grouping}
} \\
Method
& $K=4$\,\textsuperscript{*}
& $K=5$
& $K=6$
& $K=10$ \\
\midrule
T-Linear & 0.806 & 0.744 & 0.728 & 0.594 \\
T-XGB    & 0.812 & 0.786 & 0.758 & 0.640 \\
X-Linear & 0.806 & 0.744 & 0.728 & 0.594 \\
X-XGB    & 0.682 & 0.648 & 0.636 & 0.508 \\
R-Linear & 0.806 & 0.746 & 0.734 & 0.598 \\
R-XGB    & 0.744 & 0.716 & 0.704 & 0.574 \\
CF       & 0.670 & 0.632 & 0.636 & 0.474 \\
\midrule
\multicolumn{5}{l}{
  \textit{Case~3: joint $(\widehat\mu_0,\widehat\tau)$ grouping}
} \\
Method
& $2\times2$\,\textsuperscript{*}
& $2\times3$
& $3\times2$
& $3\times3$ \\
\midrule
T-Linear & 0.510 & 0.380 & 0.452 & 0.304 \\
T-XGB    & 0.644 & 0.550 & 0.576 & 0.464 \\
X-Linear & 0.510 & 0.380 & 0.452 & 0.304 \\
X-XGB    & 0.546 & 0.458 & 0.482 & 0.358 \\
R-Linear & 0.512 & 0.390 & 0.450 & 0.314 \\
R-XGB    & 0.632 & 0.542 & 0.562 & 0.432 \\
CF       & 0.582 & 0.458 & 0.536 & 0.374 \\
\bottomrule
\end{tabular}

\par\smallskip
\begin{minipage}{0.94\textwidth}
\footnotesize
Entries are proportions of $B=500$ replications with $p<0.05$.
An asterisk identifies the configuration used in Table~\ref{tab:global-simulation-rejection}.
Monte Carlo standard errors are at most 0.023.
\end{minipage}
\end{table}

\begin{table}[tbp]
\centering
\caption{Empirical rejection frequencies of global MATE
under different grouping configurations in Cases~4--6.}
\label{supp:tab:global-group-counts-456}
\small
\setlength{\tabcolsep}{10pt}
\begin{tabular}{lcccc}
\toprule
\multicolumn{5}{l}{
  \textit{Case~4: $\widehat\tau$-based grouping}
} \\
Method
& $K=4$
& $K=5$\,\textsuperscript{*}
& $K=6$
& $K=10$ \\
\midrule
T-Linear & 0.360 & 0.400 & 0.382 & 0.388 \\
T-XGB    & 0.086 & 0.080 & 0.082 & 0.104 \\
X-Linear & 0.360 & 0.400 & 0.382 & 0.388 \\
X-XGB    & 0.100 & 0.100 & 0.090 & 0.110 \\
R-Linear & 0.242 & 0.250 & 0.276 & 0.272 \\
R-XGB    & 0.064 & 0.066 & 0.082 & 0.100 \\
CF       & 0.276 & 0.268 & 0.256 & 0.236 \\
\midrule
\multicolumn{5}{l}{
  \textit{Case~5: $\widehat\mu_0$-based grouping}
} \\
Method
& $K=4$\,\textsuperscript{*}
& $K=5$
& $K=6$
& $K=10$ \\
\midrule
T-Lasso & 0.030 & 0.024 & 0.032 & 0.026 \\
T-XGB   & 0.144 & 0.144 & 0.130 & 0.088 \\
X-Lasso & 0.016 & 0.018 & 0.020 & 0.026 \\
X-XGB   & 0.036 & 0.030 & 0.036 & 0.040 \\
R-Lasso & 0.016 & 0.022 & 0.028 & 0.024 \\
R-XGB   & 0.072 & 0.062 & 0.074 & 0.056 \\
CF      & 0.378 & 0.354 & 0.340 & 0.238 \\
\midrule
\multicolumn{5}{l}{
  \textit{Case~6: $\widehat\mu_0$-based grouping}
} \\
Method
& $K=4$
& $K=5$\,\textsuperscript{*}
& $K=6$
& $K=10$ \\
\midrule
T-Lasso & 0.750 & 0.804 & 0.840 & 0.922 \\
T-XGB   & 0.080 & 0.068 & 0.058 & 0.050 \\
X-Lasso & 0.752 & 0.810 & 0.836 & 0.924 \\
X-XGB   & 0.048 & 0.044 & 0.040 & 0.044 \\
R-Lasso & 0.746 & 0.802 & 0.834 & 0.926 \\
R-XGB   & 0.058 & 0.046 & 0.042 & 0.052 \\
CF      & 0.674 & 0.720 & 0.734 & 0.844 \\
\bottomrule
\end{tabular}

\par\smallskip
\begin{minipage}{0.94\textwidth}
\footnotesize
Entries are proportions of $B=500$ replications with $p<0.05$.
An asterisk identifies the configuration used in Table~\ref{tab:global-simulation-rejection}.
Monte Carlo standard errors are at most 0.023.
\end{minipage}
\end{table}

\FloatBarrier
\subsection{Local assessment}
\label{supp:subsec:local-simulations}

The common setup is as specified in Section~\ref{subsec:local-simulation}.
XGBoost regressions use 300 boosting rounds, a maximum tree depth
of 2, a learning rate of 0.03, and row and column subsampling rates
of 0.8, with \texttt{min\_child\_weight}$=10$,
\texttt{lambda}$=5$ and \texttt{alpha}$=1$.
Causal forests use 2000 trees.
The candidate learners use all five covariates in Cases~1 and~3.
In Case~2, they omit $X_1$, while nuisance estimation,
neighborhood construction and matching use the full covariate vector.

\par\noindent\textit{Case 1: Linear benchmark.}\enspace
The CATE is
\[
\tau(x)
=
0.5+x_1-0.5x_2+0.3x_3+0.2x_4-0.2x_5,
\]
and the target point is
$x_0=(0.5,-0.5,0.25,-0.25,0.75)^\top$.

\par\noindent\textit{Case 2: An omitted linear effect modifier.}\enspace
The CATE is
\[
\tau(x)
=
0.5+1.5x_1-1.2x_2+0.3x_3+0.2x_4-0.2x_5,
\]
and the target point is
$x_0=(-1,0.3,-0.2,0.1,0.4)^\top$.

\par\noindent\textit{Case 3: Nonlinear treatment-effect heterogeneity.}\enspace
The CATE is
\[
\tau(x)
=
0.5+0.4x_1-0.3x_2+0.2x_3+1.2(1-x_1^2),
\]
and the target point is
$x_0=(0.3,-0.2,0.1,-0.1,0.2)^\top$.

\begin{figure}[!htbp]
\centering
\includegraphics[width=0.5\textwidth]
{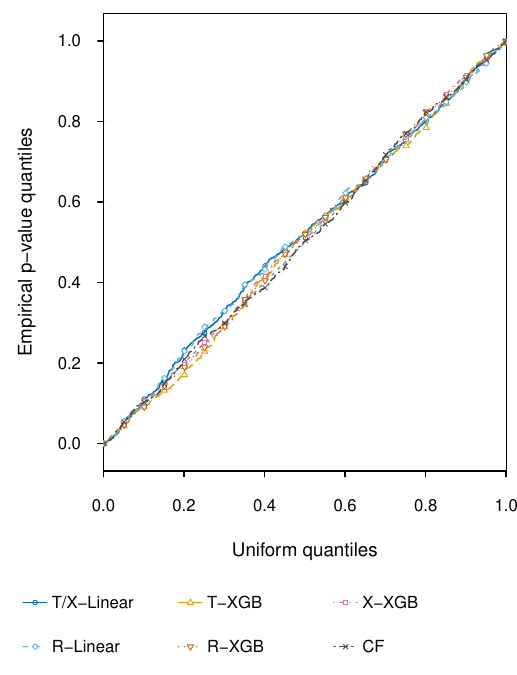}
\caption{
Empirical $p$-value quantiles against $\operatorname{Unif}(0,1)$
quantiles for M-LATE in local Case~1 over $B=500$ replications.
The diagonal represents the uniform reference.
}
\label{supp:fig:local-pvalue-qq}
\end{figure}

\begin{figure}[!htbp]
\centering
\includegraphics[width=\textwidth]
{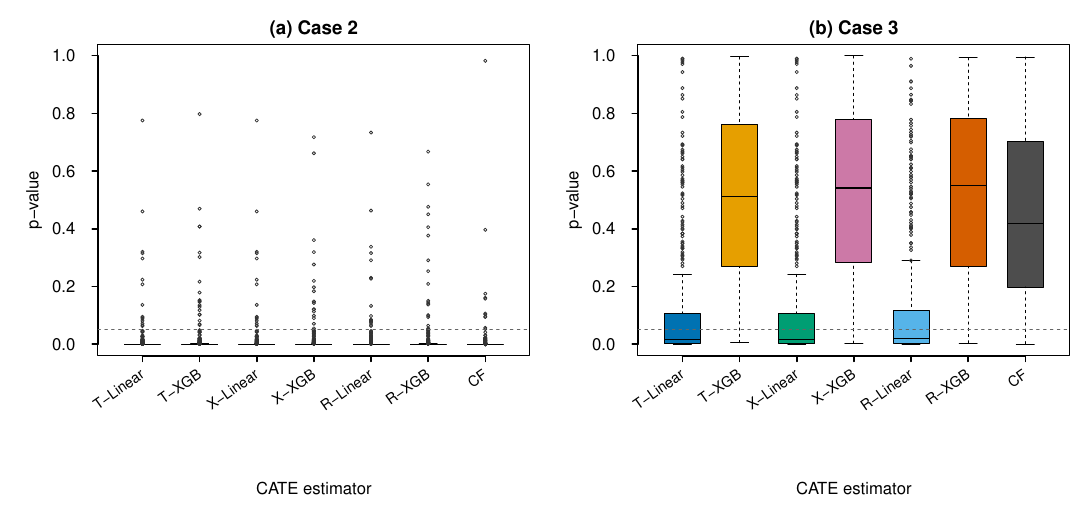}
\caption{
Boxplots of M-LATE $p$-values over $B=500$ replications.
Panels~(a) and~(b) correspond to local Cases~2 and~3, respectively.
The horizontal dashed line indicates the $0.05$ significance level.
}
\label{supp:fig:local-pvalue-boxplots}
\end{figure}

Figure~\ref{supp:fig:local-pvalue-qq} shows that the $p$-value
QQ curves in the linear benchmark of Case~1 lie close to the diagonal,
supporting finite-sample calibration.
Figure~\ref{supp:fig:local-pvalue-boxplots} displays the $p$-value
distributions in Cases~2 and~3.
In Case~2, $p$-values are concentrated near zero across all learners.
In Case~3, the linear learners cannot represent the quadratic CATE
component and produce small $p$-values more often than
the XGBoost-based learners and CF.

\FloatBarrier
\subsection{Details of the two motivating examples}
\label{supp:subsec:motivating-examples}

The two examples assess prespecified candidate functions
$\widetilde\tau$, so no CATE fitting error needs to be controlled
through a larger training sample.
We use $n_1=3000$ training observations and $n_2=5000$ assessment
observations, with the training sample used to estimate
the baseline response and error variances.

In both examples, $X\sim N_5(0,I_5)$ and
\[
\mu_0(x)=1+x_1+0.5x_2-x_3+0.5x_4+0.25x_5.
\]
Treatment is assigned with probability
$e(x)=\operatorname{expit}
\{\alpha_0+0.3x_1-0.2x_2+0.2x_3\}$,
where $\alpha_0$ is calibrated to yield a marginal treated
proportion of approximately $0.2$.
Outcomes follow the continuous-outcome model with independent
standard normal errors.
We estimate $\mu_0$ using XGBoost fitted to training controls
and estimate the arm-specific error variances using five-fold
cross-fitted XGBoost residuals.
The XGBoost settings are given in
Section~\ref{supp:subsec:local-simulations}.

Both assessments use one-to-one matching without replacement
from the full assessment control pool.
Global MATE uses $\widehat\mu_0$-based quantile grouping,
with $K=4$ in Example~1 and $K=10$ in Example~2.
For M-LATE, we use $\rho_n=Cn_{2,t}^{-6/35}$,
with $C=3.8$ and $C=3.1$, respectively,
and require at least 20 treated observations in the neighborhood.
Each example is repeated $B=500$ times,
with tests conducted at the $5\%$ significance level.

\par\noindent\textit{Example 1: A local Taylor approximation.}\enspace
The true CATE is
\[
\tau(x)
=
1+\sin(x_1)+0.5\sin(x_2)+0.3x_3+0.3x_4^2-0.2x_5.
\]
At $x_0=(0,0,0,0,0)^\top$, its first-order Taylor approximation is
\[
\widetilde\tau(x)
=
1+x_1+0.5x_2+0.3x_3-0.2x_5.
\]
The candidate agrees with $\tau$ at $x_0$,
and its approximation error is $O(\|x-x_0\|^2)$ near this point.
It therefore provides an accurate local approximation,
while the nonlinear remainder produces substantial discrepancies
away from the expansion point.

\par\noindent\textit{Example 2: Localized departures from a linear candidate.}\enspace
We specify
\[
\widetilde\tau(x)
=
0.5+x_1-0.5x_2+0.3x_3+0.2x_4-0.2x_5
\]
and define the true CATE by
\[
\tau(x)
=
\widetilde\tau(x)+2.4K_+(x)-1.95K_-(x),
\]
where
\[
K_\pm(x)
=
\exp\left\{-\frac{\|x-c_\pm\|^2}{2h_\pm^2}\right\},
\qquad
(h_+,h_-)=(0.50,0.65).
\]
The target point is
$x_0=(0.2,-0.2,0.1,-0.1,0.3)^\top$.
We set $c_+=x_0$ and $c_-=x_0+1.55u$, where
\[
w=v-\frac{b^\top v}{b^\top b}b,
\qquad
u=\frac{w}{\|w\|},
\]
with $b=(1,0.5,-1,0.5,0.25)^\top$ and
$v=(0.5,-1,0.2,0.6,-0.3)^\top$.
The perturbations decay rapidly away from their centers,
so the linear candidate approximates the background effect
but omits the localized variation near $x_0$.

The CATE curves in Figure~\ref{fig:local-motivation-examples} are
one-dimensional slices:
$x=(s,0,0,0,0)^\top$ in Example~1
and $x=x_0+su$ in Example~2.

Global MATE and M-LATE have rejection frequencies
of $1.000$ and $0.062$ in Example~1,
and $0.048$ and $0.606$ in Example~2, respectively.
These examples illustrate the distinct targets of the two assessments:
a candidate can be locally compatible despite global lack of fit,
while infrequent global rejection can coexist with
a detectable discrepancy at a prespecified point.

\section{Additional details and results for the data analyses}
\label{supp:sec:data-analyses}

This appendix provides implementation details and additional results
for the data analyses in Section~\ref{sec:real_data}, together with
an additional transphobia application.
All tests use the nominal significance level $\alpha=0.05$.

\subsection{The International Stroke Trial}
\label{supp:subsec:ist}

We follow the preprocessing, covariate coding and publicly available
fitting specifications of \citet{chen2026machine}.
The CVAE training implementation was unavailable, so we use a reconstructed
conditional variational autoencoder with a Bernoulli outcome decoder.
Its posterior and conditional prior networks have hidden layers of widths
$128$ and $64$, its decoder has hidden layers of widths $64$ and $32$,
and the latent dimension is $16$.
The hidden layers use ReLU activations, and predictors are standardized
using means and standard deviations from the training sample.
Training uses Adam with learning rate $10^{-3}$, batch size $256$
and at most $200$ epochs.
A $10\%$ internal validation split determines early stopping,
with patience of $20$ epochs, and the Kullback--Leibler term has weight $0.01$.
Each potential-outcome risk is averaged over $100$ conditional prior
draws, and their difference gives the candidate CATE.

The training allocation approximately preserves the original
treated-to-control ratio of $9{,}132:9{,}143$.
Each of the $B=100$ random splits uses
$n_{1,t}=n_{1,c}=6{,}000$ training observations and
$n_{2,t}=400$ treated and $n_{2,c}=1{,}600$ control assessment observations.
The nuisance risks $\widehat p_0$ and $\widehat p_1$ are estimated
separately from the candidate models using XGBoost in each treatment arm.
For each arm-specific nuisance fit, hyperparameters are selected by five-fold cross-validation over three randomly sampled configurations, with at most $500$ boosting rounds and early stopping after $20$ rounds without improvement in the cross-validation loss.
All candidate estimators share the same splits, nuisance fits
and matched pairs within each repetition.
Matching uses the untruncated baseline-risk predictions;
variance estimation uses probabilities truncated to
$[10^{-4},1-10^{-4}]$.

Table~\ref{supp:tab:ist-grouping} reports results for CATE partitions
with $K=5,7,9$ and joint partitions with $3\times2$ and $3\times3$ groups.
CATE partitions form approximately equal-sized groups by ranking
the candidate predictions.
Joint partitions first group by $\widehat p_0$ and then by the candidate
CATE within each baseline-risk group.
The qualitative pattern agrees with the $2\times3$ results in Table~\ref{tab:ist_mate}.
T/S-logistic and their penalized variants, S-BART, X-BART, causal forest
(CF) and Bayesian causal forest have low rejection frequencies.
T-random forest, T-XGBoost, DR-random forest and GANITE are rejected
substantially more often, while X-random forest and model-based recursive
partitioning show more moderate departures.

\begin{table}[!htbp]
\centering
\caption{Additional MATE rejection frequencies for the 17 estimators
in the IST.}
\label{supp:tab:ist-grouping}
\small
\setlength{\tabcolsep}{6pt}
\renewcommand{\arraystretch}{1.05}
\begin{tabular}{@{}lccccc@{}}
\toprule
& \multicolumn{3}{c}{CATE partition}
& \multicolumn{2}{c}{Joint partition} \\
\cmidrule(lr){2-4}\cmidrule(l){5-6}
Estimator & $K=5$ & $K=7$ & $K=9$ & $3\times2$ & $3\times3$ \\
\midrule
T-logistic                         & 0.05 & 0.03 & 0.04 & 0.06 & 0.07 \\
T-penalized logistic               & 0.07 & 0.07 & 0.04 & 0.04 & 0.05 \\
T-random forest                    & 0.51 & 0.52 & 0.50 & 0.29 & 0.40 \\
T-SVM                              & 0.07 & 0.11 & 0.06 & 0.10 & 0.08 \\
T-XGBoost                          & 0.55 & 0.50 & 0.49 & 0.32 & 0.30 \\
S-logistic                         & 0.06 & 0.04 & 0.06 & 0.05 & 0.07 \\
S-penalized logistic               & 0.06 & 0.05 & 0.05 & 0.03 & 0.04 \\
S-XGBoost                          & 0.16 & 0.18 & 0.13 & 0.11 & 0.13 \\
S-BART                             & 0.07 & 0.05 & 0.05 & 0.03 & 0.04 \\
X-random forest                    & 0.28 & 0.27 & 0.22 & 0.13 & 0.22 \\
X-BART                             & 0.04 & 0.03 & 0.04 & 0.03 & 0.03 \\
DR-random forest                   & 0.88 & 0.83 & 0.84 & 0.63 & 0.64 \\
Causal forest                      & 0.04 & 0.03 & 0.01 & 0.04 & 0.02 \\
Bayesian causal forest             & 0.06 & 0.02 & 0.04 & 0.05 & 0.05 \\
Model-based recursive partitioning & 0.27 & 0.15 & 0.15 & 0.10 & 0.10 \\
CVAE                               & 0.10 & 0.14 & 0.07 & 0.06 & 0.07 \\
GANITE                             & 0.64 & 0.56 & 0.47 & 0.58 & 0.48 \\
\bottomrule
\end{tabular}
\par\smallskip
\begin{minipage}{\linewidth}
\footnotesize
\textit{Notes.}
Entries are proportions of $B=100$ random splits with
$p_{\mathrm{MATE}}<0.05$ for each partition.
For an $r\times s$ joint partition, $r$ groups are formed by
$\widehat p_0$, followed by $s$ CATE subgroups within each group.
\end{minipage}
\end{table}

We next give the construction and oracle results for the two
IST-based semi-synthetic experiments.
For the T-logistic mechanism, separate logistic outcome regressions
fitted to the two treatment arms of the full IST sample define
fixed risks $p_0^*$ and $p_1^*$.
Age, onset-to-randomization delay and systolic blood pressure enter
through natural cubic splines with three degrees of freedom;
the remaining predictors enter as main effects.
The generating CATE is $\tau^*=p_1^*-p_0^*$, and the same regression
formula is used when refitting T-logistic in each repetition.

For the CF mechanism, a causal forest fitted to the full IST sample
defines $\tau^*$, and a separate regression forest fitted to the observed
outcomes provides a risk center $m_{\mathrm{raw}}^*$.
Both forests use $2{,}000$ trees, honesty and automatic parameter tuning;
the causal forest uses the randomization propensity $0.5$.
We project $m_{\mathrm{raw}}^*(x)$ onto
$[\epsilon+|\tau^*(x)|/2,\,1-\epsilon-|\tau^*(x)|/2]$,
with $\epsilon=10^{-4}$, and denote the result by $m^*(x)$.
The generating risks are
\[
p_0^*(x)=m^*(x)-\frac{\tau^*(x)}{2},
\qquad
p_1^*(x)=m^*(x)+\frac{\tau^*(x)}{2}.
\]
This construction preserves $p_1^*-p_0^*=\tau^*$.

For each mechanism, the risks remain fixed across repetitions.
Keeping $(X_i,A_i)$ fixed, we independently generate
$Y_i^{(b)}\sim\operatorname{Bernoulli}\{p_{A_i}^*(X_i)\}$.
The corresponding candidate estimator and MATE nuisance functions
are refitted on the regenerated training data using the allocation above.
MATE and the applicable validation metrics are computed on the same
assessment sample using the original evaluation routines.
Each repetition's c-for-benefit averages $250$ internal resampling values,
and the calibration-based pseudo-$R^2$ uses five CATE quantile groups.
Following the original assessment, mbcb is evaluated for T-logistic,
which supplies both outcome-risk predictions.
The oracle branch supplies $\tau^*$ directly; its MATE nuisance functions
are still estimated from the regenerated training data.

\begin{table}[!htbp]
\centering
\caption{MATE rejection frequencies and oracle validation metrics
in the IST-based semi-synthetic experiments.}
\label{supp:tab:ist-semisynthetic}
\small
\setlength{\tabcolsep}{5pt}
\renewcommand{\arraystretch}{1.05}
\textit{(a) MATE rejection frequencies}
\par\smallskip
\begin{tabular}{@{}llcccccc@{}}
\toprule
& & \multicolumn{3}{c}{CATE partition}
& \multicolumn{3}{c}{Joint partition} \\
\cmidrule(lr){3-5}\cmidrule(l){6-8}
Mechanism & Candidate
& $K=5$ & $K=7$ & $K=9$
& $2\times3$ & $3\times2$ & $3\times3$ \\
\midrule
T-logistic & Refitted & 0.06 & 0.05 & 0.08 & 0.04 & 0.09 & 0.06 \\
           & Oracle   & 0.05 & 0.04 & 0.07 & 0.06 & 0.05 & 0.05 \\
CF         & Refitted & 0.05 & 0.02 & 0.03 & 0.02 & 0.03 & 0.03 \\
           & Oracle   & 0.05 & 0.04 & 0.04 & 0.03 & 0.03 & 0.02 \\
\bottomrule
\end{tabular}
\par\medskip
\textit{(b) Validation metrics for the oracle candidates}
\par\smallskip
\begin{tabular}{@{}lccc@{}}
\toprule
Mechanism & c-for-benefit & mbcb & Pseudo-$R^2$ \\
\midrule
T-logistic & 0.535 (0.019) & 0.542 (0.001) & 0.116 (0.395) \\
CF         & 0.515 (0.017) & --            & $-0.054$ (0.228) \\
\bottomrule
\end{tabular}
\par\smallskip
\begin{minipage}{\linewidth}
\footnotesize
\textit{Notes.}
Panel (a) reports proportions of $B=100$ repetitions with
$p_{\mathrm{MATE}}<0.05$.
For each mechanism, the refitted and oracle candidates share
the generated outcomes, split, nuisance fits and matched pairs
within each repetition.
Panel (b) reports means (standard deviations) across repetitions.
Oracle candidates use the known $\tau^*$.
A dash indicates that mbcb is not evaluated in the CF setting,
following the original assessment.
\end{minipage}
\end{table}

Table~\ref{supp:tab:ist-semisynthetic}(a) shows low rejection frequencies
for both refitted estimators across the displayed partitions,
with oracle frequencies close to the nominal level.
Even for the oracle candidates, benefit discrimination remains modest,
and pseudo-$R^2$ is negative in $19\%$ of repetitions under the
T-logistic mechanism and $56\%$ under the CF mechanism.
These results show that weak benefit discrimination and variable
grouped calibration can persist when CATE estimation error is zero.
Unfavorable values of these summaries alone therefore need not imply
inaccurate CATE approximation.

\FloatBarrier

\subsection{The semi-synthetic voting benchmark}
\label{supp:subsec:voting}

We use the voting data released by \citet{nie2021quasi},
comprising $148{,}160$ observations and $11$ covariates.
The semi-synthetic construction treats the original binary turnout
label $Y_i^{\mathrm{orig}}$ as a common baseline outcome with zero
treatment effect and introduces
\[
\tau^*(x)=-\frac{\operatorname{vote00}}{2+100/\operatorname{age}}.
\]
Independently drawing
$F_i\mid X_i\sim\operatorname{Bernoulli}\{|\tau^*(X_i)|\}$,
the modified outcome is
\[
Y_i=(1-F_i)Y_i^{\mathrm{orig}}+F_i(1-A_i).
\]
Since $\tau^*\leq0$, a flipped observation is assigned outcome $1$
under control and $0$ under treatment; otherwise its original label
is retained.
We use the authors' label-flip seed $1$ and keep the modified data
fixed across the subsequent random splits.

R-lasso, S-lasso, R-boosting and propensity-score BART (PS-BART)
use the authors' released implementations and voting-example settings.
Each of $B=200$ splits allocates $n_{1,t}=2{,}000$ treated and
$n_{1,c}=3{,}000$ control observations to training, preserving
the original treated-to-control ratio of $2:3$.
The disjoint assessment sample contains $n_{2,t}=500$ treated and
$n_{2,c}=2{,}000$ control observations.
Separate XGBoost outcome regressions in the two arms estimate
the MATE nuisance risks $\widehat p_0$ and $\widehat p_1$.
For each boosting fit, hyperparameters are selected by ten-fold cross-validation over ten randomly sampled configurations, with at most $1,000$ boosting rounds and early stopping after ten rounds without improvement in the cross-validation loss.
Matching uses untruncated $\widehat p_0$ predictions, while variance
estimation truncates probabilities to $[10^{-3},1-10^{-3}]$.
Within each split, all methods share the nuisance fits and matched pairs.
The primary partition contains seven groups formed by the ranks
of the candidate CATE.
The oracle supplies $\tau^*$ as both the candidate and its grouping score,
with nuisance functions still estimated from the training data.

\begin{figure}[!htbp]
\centering
\includegraphics[width=\linewidth]
{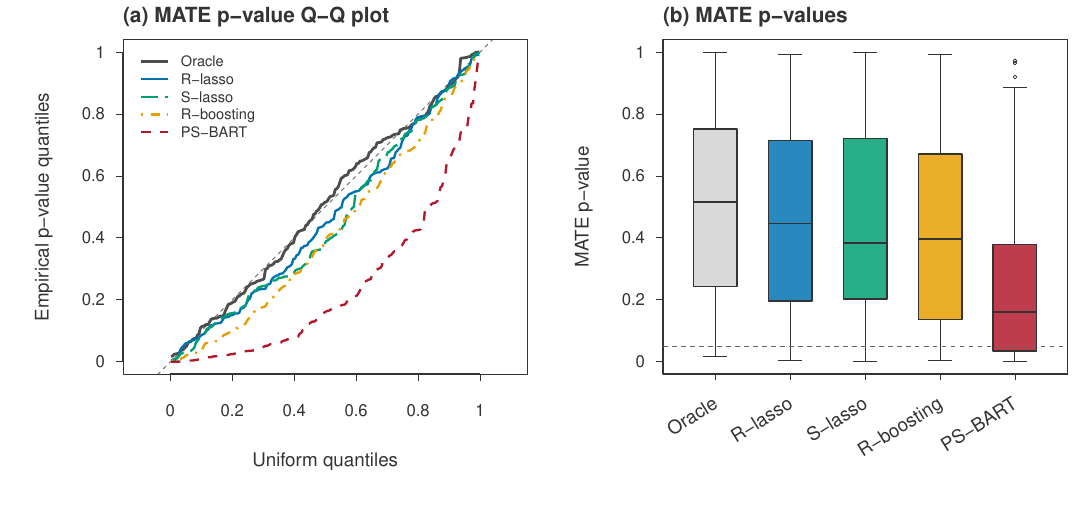}
\caption{MATE p-value diagnostics for the semi-synthetic voting benchmark.
(a) Empirical p-value quantiles against the uniform reference.
(b) P-value distributions across $B=200$ random splits.
Each partition contains seven groups formed by the fitted CATE,
or by $\tau^*$ for the oracle.
The horizontal dashed line in panel (b) marks $p=0.05$.}
\label{supp:fig:voting-pvalues}
\end{figure}

Figure~\ref{supp:fig:voting-pvalues} complements Table~\ref{tab:nw_mate}
with the empirical p-value distributions.
The oracle quantiles closely follow the $\operatorname{Unif}(0,1)$
reference, with rejection frequency $0.050$.
R-lasso and S-lasso show relatively small departures,
whereas PS-BART exhibits a pronounced excess of small p-values.
R-boosting shows a more moderate departure.

\begin{figure}[!htbp]
\centering
\includegraphics[width=\linewidth]
{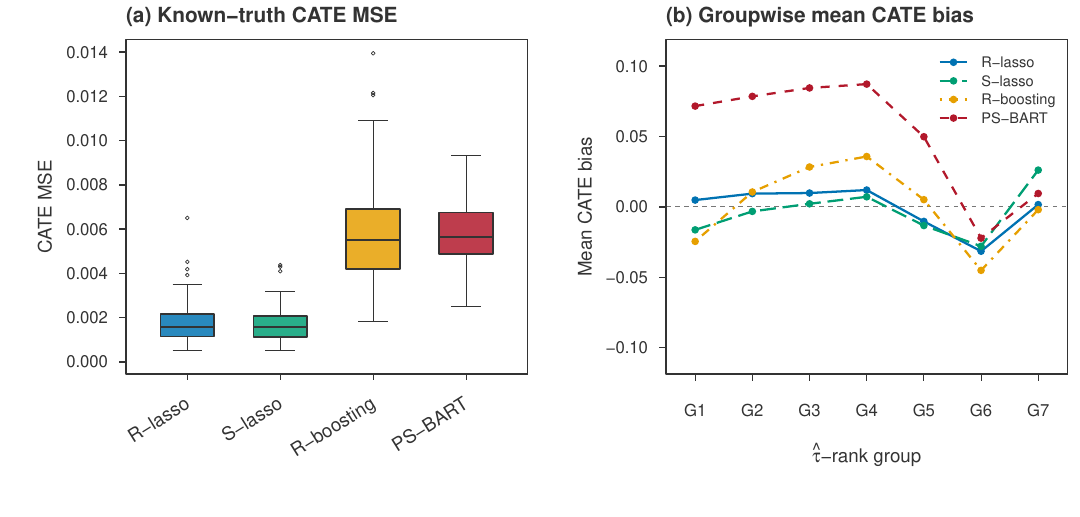}
\caption{Known-truth CATE errors in the semi-synthetic voting benchmark.
(a) CATE MSE over the full assessment sample in each of $B=200$ splits.
(b) Group mean CATE bias, $\widehat\tau-\tau^*$, averaged across splits.
Groups are formed separately for each estimator using its treated
assessment observations, with G1--G7 ordered by increasing fitted CATE.
The horizontal dashed line in panel (b) marks zero bias.}
\label{supp:fig:voting-errors}
\end{figure}

Figure~\ref{supp:fig:voting-errors}(a) reports CATE MSE against
$\tau^*$ over all assessment observations.
R-lasso and S-lasso have smaller errors than R-boosting and PS-BART,
consistent with the broad comparison in \citet{nie2021quasi}.
The latter two methods have similar average MSEs, but their
group mean errors differ.
For each candidate, let $G_k^{(b)}$ be its $k$th treated assessment group
in split $b$ and define
\[
b_k^{(b)}
=\frac{1}{|G_k^{(b)}|}
 \sum_{i\in G_k^{(b)}}
 \{\widehat\tau^{(b)}(X_i)-\tau^*(X_i)\}.
\]
Panel (b) plots $B^{-1}\sum_{b=1}^{B}b_k^{(b)}$.
PS-BART shows substantial persistent positive bias in several
of the lower rank groups.
The CATE error contributes $-|G_k^{(b)}|b_k^{(b)}$
to the group residual sum.
These larger group mean errors help explain the more frequent
MATE rejection of PS-BART.

Table~\ref{supp:tab:voting-grouping} gives supplementary results
for five joint partitions.
These calculations reuse the stored predictions, nuisance estimates
and matched pairs from the $200$ splits and change only the grouping.
The main qualitative comparison is retained:
the two lasso methods have relatively low rejection frequencies,
PS-BART is rejected most frequently, and R-boosting lies between them.

\begin{table}[!htbp]
\centering
\caption{MATE rejection frequencies under additional partitions
in the semi-synthetic voting benchmark.}
\label{supp:tab:voting-grouping}
\small
\setlength{\tabcolsep}{6pt}
\renewcommand{\arraystretch}{1.05}
\begin{tabular}{@{}lccccc@{}}
\toprule
Partition & Oracle & R-lasso & S-lasso & R-boosting & PS-BART \\
\midrule
CATE, $K=7$     & 0.050 & 0.040 & 0.080 & 0.105 & 0.305 \\
Joint $2\times3$ & 0.035 & 0.075 & 0.050 & 0.145 & 0.280 \\
Joint $3\times2$ & 0.025 & 0.065 & 0.065 & 0.210 & 0.315 \\
Joint $2\times4$ & 0.060 & 0.045 & 0.070 & 0.150 & 0.245 \\
Joint $4\times2$ & 0.025 & 0.030 & 0.060 & 0.135 & 0.190 \\
Joint $3\times3$ & 0.030 & 0.055 & 0.070 & 0.170 & 0.255 \\
\bottomrule
\end{tabular}
\par\smallskip
\begin{minipage}{\linewidth}
\footnotesize
\textit{Notes.}
Entries are proportions of $B=200$ random splits with
$p_{\mathrm{MATE}}<0.05$ for each partition.
The primary $K=7$ partition is included for reference.
An $r\times s$ joint partition first forms $r$ groups by
$\widehat p_0$, then $s$ subgroups within each using the fitted CATE,
or $\tau^*$ for the oracle.
\end{minipage}
\end{table}

\FloatBarrier

\subsection{The NMES application}
\label{supp:subsec:nmes}

We use the NMES data accompanying \citet{ye20232d}.
We retain observations with positive expenditure and complete
exposure, covariate and \texttt{yearsince} records, and exclude
records whose age at smoking initiation exceeds age at interview.
The covariates are age at interview, age at smoking initiation,
sex, race, marital status, education, census region, poverty status,
seat-belt use and survey weight, with survey weight included as a predictor.
Race, marital status and census region are dummy-coded;
education, poverty status and seat-belt use retain their numeric
ordinal coding.
The resulting $17$ design columns are standardized using
training-sample means and standard deviations.

We implement the PP method of \citet{ye20232d}.
As some NMES-specific implementation details are not reported,
we use the following explicit configuration.
Propensity scores are estimated by logistic regression and
prognostic scores by ordinary least squares on the controls,
both using covariate main effects.
Within the training sample, each observation is matched to nine
observations in the opposite arm using Mahalanobis distance
on the two fitted scores, allowing reuse of matched observations.
This follows the authors' rule of taking the integer nearest
to $\log(n_{1,t}+n_{1,c})$.
The signed matched outcome contrasts are fitted by a squared-error
regression tree using \texttt{rpart}, with minimum terminal-node
size $20$.
The initial tree uses \texttt{cp=0}, and the cost-complexity
pruning parameter minimizes ten-fold cross-validation error.
For an assessment observation, the training-fitted score models and
pruned tree supply its PP prediction.

Each of $B=500$ random splits uses $n_{1,t}=n_{1,c}=2{,}600$
training observations, approximately preserving the original
treated-to-control ratio, and a disjoint assessment sample with
$n_{2,t}=300$ and $n_{2,c}=1{,}200$.
All XGBoost regressions use squared-error loss,
$100$ boosting rounds, maximum depth $2$, learning rate $0.05$,
minimum child weight $5$, and row and column subsampling
fractions both equal to $0.9$.
The $\ell_2$ and $\ell_1$ penalty parameters are $1$ and $0$,
respectively.
The propensity estimates used by X-XGB and R-XGB are obtained
by logistic lasso, with its penalty chosen by five-fold
cross-validation and predictions truncated to $[0.02,0.98]$.
R-XGB uses five-fold out-of-fold predictions for its marginal
outcome regression.
CF uses \texttt{grf} with $1{,}000$ trees and otherwise default
forest settings.
All candidate estimators and nuisance functions are fitted
using training data only.

For MATE, a common XGBoost regression fitted on the training controls
estimates $\widehat\mu_0$.
All candidates share the resulting assessment-sample matches,
formed without replacement, and the variance estimate obtained
by summing the arm-specific sample variances of five-fold
out-of-fold XGBoost residuals.
The joint partition first divides the treated assessment observations
into two groups by $\widehat\mu_0$, then divides each group
into two by the candidate CATE.
Small random perturbations resolve ties in nonconstant grouping
scores.
A stratum with constant CATE predictions is left unsplit,
and the reference distribution uses the resulting number of groups.

\begin{figure}[!htbp]
\centering
\includegraphics[width=\linewidth]
{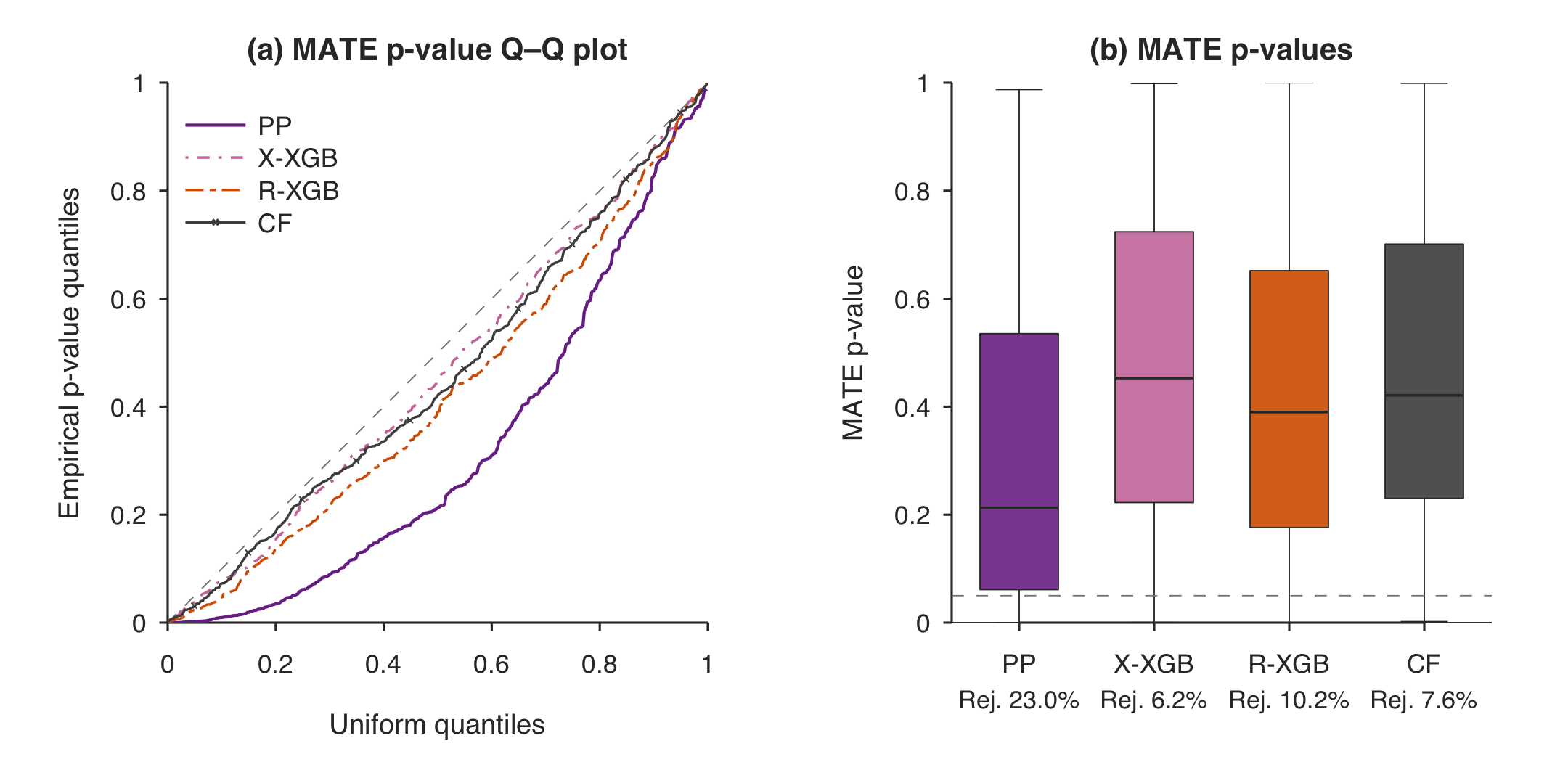}
\caption{MATE p-value diagnostics for the NMES application.
(a) Empirical p-value quantiles against the uniform reference.
(b) P-value distributions across $B=500$ random splits.
The horizontal dashed line marks $p=0.05$, and the percentages
below the boxes give the proportions of splits with $p<0.05$.
The joint partition uses two baseline groups and up to two
CATE groups within each, with constant-prediction strata left unsplit.}
\label{supp:fig:nmes-pvalues}
\end{figure}

Figure~\ref{supp:fig:nmes-pvalues} shows a more pronounced excess
of small p-values for PP.
X-XGB and CF are closer to the uniform reference,
with R-XGB showing an intermediate departure.
One possible explanation is PP's restricted representation
of effect heterogeneity.
Variation not retained by the two fitted scores cannot be recovered
by the subsequent tree, while the main-effect score models
and piecewise-constant leaves may introduce further approximation error.

\FloatBarrier

\subsection{The GOTV experiment}
\label{supp:subsec:gotv}

In the GOTV application of \citet{kunzel2019metalearners},
X-RF, S-RF and T-RF produced similar CATE estimates when fitted
to the full sample.
The authors also conducted a data-inspired simulation in which
the full-sample T-RF CATE estimates were treated as the truth
and used to construct potential outcomes.
With the original treatment proportion retained, their smaller-sample
comparisons favored X-RF, followed by S-RF and T-RF.
We examine how held-out MATE assessments change as the samples
available for both estimation and assessment increase.

We retain the \emph{Neighbors} and \emph{Control} conditions,
with turnout in the 2006 primary election as the binary outcome.
After excluding incomplete records, the analysis pool contains
$38{,}201$ eligible treated voters from $20{,}000$ households
and $191{,}243$ eligible controls from $99{,}999$ households.
The seven covariates are sex, age, participation in the 2000 and
2002 general elections, and participation in the 2000, 2002 and
2004 primary elections.
Age is calculated as $2006$ minus year of birth.
Because treatment was assigned at the household level,
we sample households without replacement within each arm and
randomly select one eligible voter from each selected household.
Training and assessment households are disjoint.

Motivated by the authors' smaller-sample comparisons, we begin
with a limited sample and extend the analysis to an allocation
covering nearly all eligible households.
The intermediate allocations trace how the MATE assessment
changes as more data become available for both estimation
and assessment.
Table~\ref{supp:tab:gotv-design} gives the five allocations.
All retain a treated-to-control ratio of $1:5$, approximately
preserving the original treatment proportion, and a training-to-assessment
ratio of $10:1$.
The largest allocation draws $19{,}800$ treated and $99{,}000$
control households, approximately $99\%$ of the eligible households
in each arm.
Within the selected sample, $90.9\%$ of observations are used
for training and $9.1\%$ for assessment.
Each scale uses $B=100$ random splits.

\begin{table}[!htbp]
\centering
\caption{Sample allocations and varying grouping configurations
in the GOTV analysis.}
\label{supp:tab:gotv-design}
\small
\setlength{\tabcolsep}{5pt}
\renewcommand{\arraystretch}{1.05}
\begin{tabular}{@{}ccccccc@{}}
\toprule
Multiplier & $n_{1,t}$ & $n_{1,c}$ & $n_{2,t}$ & $n_{2,c}$
& $K(s)$ & Joint grid \\
\midrule
$1$ & $2{,}000$ & $10{,}000$ & $200$ & $1{,}000$
& $5$ & $2\times3$ \\
$2$ & $4{,}000$ & $20{,}000$ & $400$ & $2{,}000$
& $7$ & $2\times4$ \\
$3$ & $6{,}000$ & $30{,}000$ & $600$ & $3{,}000$
& $8$ & $2\times4$ \\
$6$ & $12{,}000$ & $60{,}000$ & $1{,}200$ & $6{,}000$
& $10$ & $2\times5$ \\
$9$ & $18{,}000$ & $90{,}000$ & $1{,}800$ & $9{,}000$
& $12$ & $3\times4$ \\
\bottomrule
\end{tabular}
\par\smallskip
\begin{minipage}{\linewidth}
\footnotesize
\textit{Notes.}
Each selected household contributes one voter.
The last two columns specify the varying CATE group count
$K(s)=\lfloor n_{2,t}^{1/3}\rfloor$ and varying nested joint grid.
The corresponding fixed configurations use $K=5$ and
a $2\times3$ grid at every scale.
\end{minipage}
\end{table}

The candidates use the authors' honest random-forest implementations
in \texttt{causalToolbox}, with learner specifications held fixed
across scales.
The outcome and pseudo-outcome forests use $1{,}000$ trees each,
and the X-learner propensity forest uses $500$ trees.
For MATE, separate XGBoost binary regressions in the two training
arms estimate $p_0$ and $p_1$.
For each arm-specific nuisance fit, hyperparameters are selected by five-fold cross-validation over three randomly sampled configurations, with at most $500$ boosting rounds and early stopping after $20$ rounds without improvement in the cross-validation loss.
Predicted risks are truncated to $[10^{-4},1-10^{-4}]$.
Treated assessment observations are matched one-to-one without replacement
to assessment controls using $\widehat p_0$.
The variance estimates use the separately fitted arm-specific risks.
All candidates share these nuisance predictions and matched pairs
within a split, and all fitted functions use training data only.

We compare two grouping schemes, each with fixed or increasing
group counts.
Figure~\ref{fig:gotv_cross_scale} presents CATE rank assessments with either $K=5$
or the varying counts $K(s)$ in
Table~\ref{supp:tab:gotv-design}.
Here we consider nested joint partitions based on
$(\widehat\mu_0,\widehat\tau)$, where
$\widehat\mu_0=\widehat p_0$.
An $a\times b$ partition first forms \(a\) groups of approximately equal size using the baseline-score ranks and then forms $b$ approximately
equal-sized groups by the candidate CATE ranks within each
baseline group.
These assessments reuse the fitted predictions, matched contrasts
and variance estimates from the same splits.

\begin{figure}[!htbp]
\centering
\includegraphics[width=0.95\linewidth]
{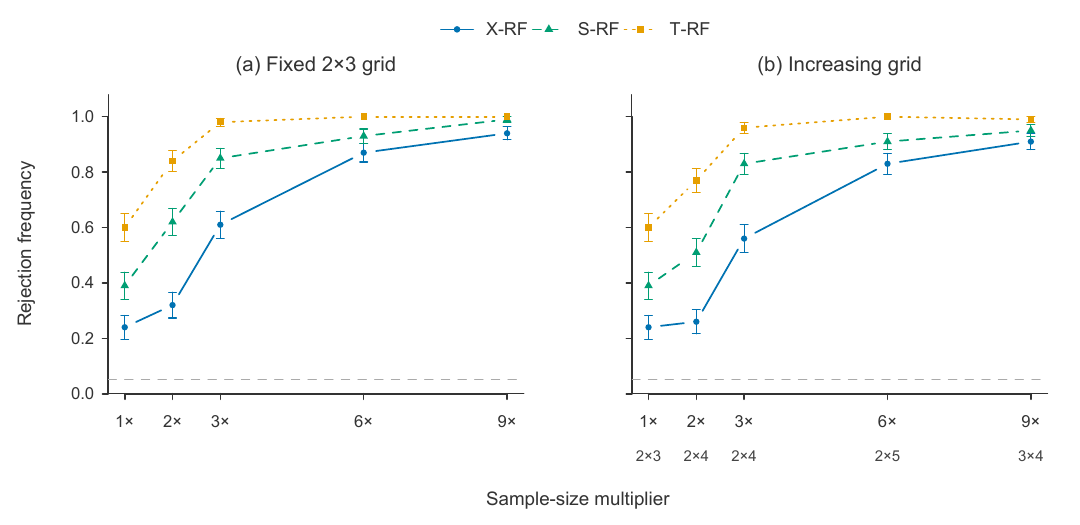}
\caption{MATE rejection frequencies using nested joint partitions
in the GOTV analysis.
Panel (a) uses a $2\times3$ partition at every scale;
panel (b) uses the varying grids in
Table~\ref{supp:tab:gotv-design}.
Each point is the proportion of $B=100$ random splits with $p<0.05$;
error bars show one Monte Carlo standard error.
The horizontal dashed line marks $0.05$.}
\label{supp:fig:gotv-joint}
\end{figure}

Figure~\ref{supp:fig:gotv-joint} compares a fixed $2\times3$
partition with the varying joint grids in
Table~\ref{supp:tab:gotv-design}.
The same overall increase in rejection frequency appears under
both grouping schemes, whether the number of groups is fixed
or increases with sample size.
This agreement supports the robustness of the qualitative
sample-size pattern to the grouping choices considered.

We also compare different group counts and grouping schemes within each allocation.
Table~\ref{supp:tab:gotv-grouping} reports all evaluated partitions with at most $12$ groups across the five allocations.
X-RF has the lowest rejection frequencies, followed by S-RF and T-RF, with ties at the largest allocation. At smaller allocations, this ordering is qualitatively consistent with the authors' data-inspired simulation.
For the fixed CATE partition with $K=5$ and the fixed joint partition with $2\times3$ groups, rejection frequencies increase with sample size for all three candidates.
At the largest allocation, all three candidates are frequently rejected under every listed partition, providing consistent
evidence of lack of fit across the grouping choices considered.

\begingroup
\small
\setlength{\tabcolsep}{6pt}
\renewcommand{\arraystretch}{1.05}
\setlength{\LTcapwidth}{\textwidth}

\begin{longtable}{@{}clrrr@{}}
\caption{MATE rejection frequencies for partitions with at most
$12$ groups across the five GOTV allocations.}
\label{supp:tab:gotv-grouping}\\
\toprule
Multiplier & Partition & X-RF & S-RF & T-RF \\
\midrule
\endfirsthead

\multicolumn{5}{c}{\tablename~\thetable\ (continued)}\\
\toprule
Multiplier & Partition & X-RF & S-RF & T-RF \\
\midrule
\endhead

\midrule
\multicolumn{5}{r}{\footnotesize Continued on next page}\\
\endfoot

\bottomrule
\endlastfoot

$1$ & CATE ranks, $K=4$ & 0.34 & 0.46 & 0.74 \\*
    & CATE ranks, $K=5$ & 0.25 & 0.50 & 0.76 \\*
    & CATE ranks, $K=6$ & 0.28 & 0.45 & 0.70 \\*
\addlinespace
    & Joint, $2\times2$ & 0.19 & 0.33 & 0.52 \\*
    & Joint, $2\times3$ & 0.24 & 0.39 & 0.60 \\*
    & Joint, $3\times2$ & 0.17 & 0.22 & 0.41 \\

\midrule
$2$ & CATE ranks, $K=5$ & 0.43 & 0.69 & 0.94 \\*
    & CATE ranks, $K=7$ & 0.44 & 0.63 & 0.91 \\*
    & CATE ranks, $K=9$ & 0.35 & 0.62 & 0.90 \\*
\addlinespace
    & Joint, $2\times3$ & 0.32 & 0.62 & 0.84 \\*
    & Joint, $3\times2$ & 0.26 & 0.53 & 0.76 \\*
    & Joint, $2\times4$ & 0.26 & 0.51 & 0.77 \\*
    & Joint, $4\times2$ & 0.24 & 0.37 & 0.60 \\*
    & Joint, $3\times3$ & 0.28 & 0.53 & 0.69 \\

\midrule
$3$ & CATE ranks, $K=5$  & 0.76 & 0.92 & 0.99 \\*
    & CATE ranks, $K=6$  & 0.74 & 0.89 & 0.99 \\*
    & CATE ranks, $K=8$  & 0.63 & 0.82 & 0.97 \\*
    & CATE ranks, $K=10$ & 0.55 & 0.72 & 0.97 \\*
\addlinespace
    & Joint, $2\times3$ & 0.61 & 0.85 & 0.98 \\*
    & Joint, $3\times2$ & 0.46 & 0.61 & 0.90 \\*
    & Joint, $2\times4$ & 0.56 & 0.83 & 0.96 \\*
    & Joint, $4\times2$ & 0.43 & 0.62 & 0.79 \\*
    & Joint, $3\times3$ & 0.48 & 0.75 & 0.92 \\*
    & Joint, $2\times5$ & 0.61 & 0.74 & 0.96 \\*
    & Joint, $5\times2$ & 0.39 & 0.55 & 0.69 \\

\midrule
$6$ & CATE ranks, $K=5$  & 0.95 & 0.99 & 1.00 \\*
    & CATE ranks, $K=8$  & 0.95 & 0.96 & 1.00 \\*
    & CATE ranks, $K=10$ & 0.90 & 0.96 & 0.99 \\*
    & CATE ranks, $K=12$ & 0.85 & 0.94 & 0.99 \\*
\addlinespace
    & Joint, $2\times3$ & 0.87 & 0.93 & 1.00 \\*
    & Joint, $3\times3$ & 0.82 & 0.90 & 0.99 \\*
    & Joint, $2\times5$ & 0.83 & 0.91 & 1.00 \\*
    & Joint, $5\times2$ & 0.49 & 0.71 & 0.89 \\*
    & Joint, $3\times4$ & 0.72 & 0.90 & 0.99 \\*
    & Joint, $4\times3$ & 0.64 & 0.80 & 0.96 \\

\midrule
$9$ & CATE ranks, $K=5$  & 0.99 & 1.00 & 1.00 \\*
    & CATE ranks, $K=9$  & 0.99 & 1.00 & 1.00 \\*
    & CATE ranks, $K=12$ & 0.96 & 0.98 & 1.00 \\*
\addlinespace
    & Joint, $2\times3$ & 0.94 & 0.99 & 1.00 \\*
    & Joint, $3\times3$ & 0.90 & 0.96 & 1.00 \\*
    & Joint, $3\times4$ & 0.91 & 0.95 & 0.99 \\*
    & Joint, $4\times3$ & 0.87 & 0.93 & 0.99 \\

\end{longtable}

\noindent
\begin{minipage}{\linewidth}
\footnotesize
\textit{Notes.}
Each entry is the proportion of $100$ valid splits with $p<0.05$.
Sample allocations are given in
Table~\ref{supp:tab:gotv-design}.
Within each allocation, all partitions use the same splits.
For joint partitions, the first dimension counts baseline groups
and the second counts CATE groups within each baseline group.
\end{minipage}
\par
\endgroup

\begin{figure}[!htbp]
\centering
\includegraphics[width=0.95\linewidth]
{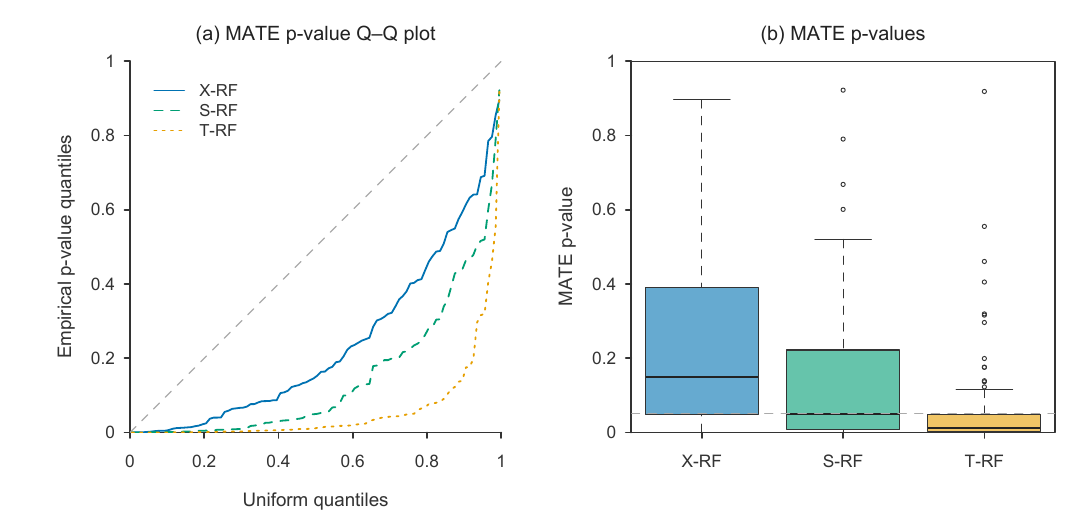}
\caption{MATE $p$-value distributions at the $1\times$ GOTV
allocation, using five CATE rank groups and $B=100$ splits.
Panels (a) and (b) show uniform Q--Q plots and boxplots,
respectively.
The dashed lines indicate the uniform reference in (a)
and the $0.05$ threshold in (b).}
\label{supp:fig:gotv-1x-pvalues}
\end{figure}

\begin{figure}[!htbp]
\centering
\includegraphics[width=0.95\linewidth]
{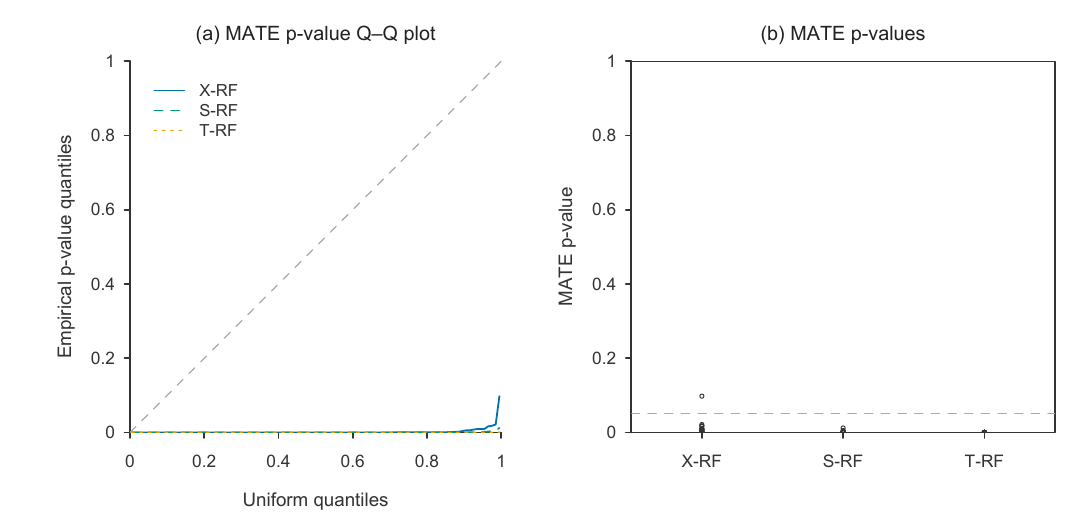}
\caption{MATE $p$-value distributions at the $9\times$ GOTV
allocation, using five CATE rank groups and $B=100$ splits.
Panels (a) and (b) show uniform Q--Q plots and boxplots,
respectively.
The dashed lines indicate the uniform reference in (a)
and the $0.05$ threshold in (b).}
\label{supp:fig:gotv-9x-pvalues}
\end{figure}

Figures~\ref{supp:fig:gotv-1x-pvalues}
and~\ref{supp:fig:gotv-9x-pvalues} show Q--Q plots and boxplots
of the MATE $p$-values under CATE rank grouping with $K=5$.
At the smallest allocation, the rejection frequencies are
$0.25$, $0.50$ and $0.76$ for X-RF, S-RF and T-RF, respectively.
At the largest allocation, the $p$-values concentrate near zero,
with corresponding rejection frequencies of $0.99$, $1.00$ and $1.00$.

These findings complement the original study's relative comparisons
and provide evidence of lack of fit for all three fitted CATE
estimators in this application.

\FloatBarrier

\subsection{The transphobia experiment}
\label{supp:subsec:transphobia}

We consider the transphobia experiment analysed by
\citet{kunzel2019metalearners} as a small-sample illustration of MATE. Treatment was randomly assigned at the household level:
$A_i=1$ denotes assignment to a door-to-door conversation aimed at reducing prejudice toward transgender people, whereas $A_i=0$ denotes assignment to a placebo conversation
about recycling. The outcome is a continuous transgender-tolerance score measured at the first follow-up, with higher scores indicating
greater tolerance. For respondent $i$, the potential outcomes $Y_i(1)$ and $Y_i(0)$ are the scores that would be observed under the treatment and placebo conditions, respectively. Thus, a positive CATE
$\tau(x)=E\{Y_i(1)-Y_i(0)\mid X_i=x\}$
indicates that the intervention increases tolerance relative to the placebo among respondents with baseline covariates $x$.
Complete-case selection using the outcome and 26 baseline covariates retains 429 of the 501 released observations, representing 394 households.

Respecting household-level randomization, each of $B=200$ repetitions selects one respondent per selected household and uses disjoint training and assessment households. Training uses 142 treated and 109 control respondents; assessment uses 50 treated and 90 controls.
We assess the three estimators considered in the original application, X-RF, S-RF and T-RF, using the authors' implementations.
MATE uses training-only XGBoost nuisance fits, five-fold cross-fitted variance estimates, and one-to-one matching without replacement on the estimated control mean. Given the limited assessment sample, we use only candidate-CATE rank grouping with $K=3$, yielding groups of 16, 17 and 17 matched pairs.

\begin{table}[!htbp]
\centering
\caption{CATE prediction summaries and MATE rejection
frequencies in the transphobia experiment.}
\label{supp:tab:transphobia-mate}
\small
\setlength{\tabcolsep}{6pt}
\renewcommand{\arraystretch}{1.05}
\begin{tabular}{@{}lccc@{}}
\toprule
Estimator
& \shortstack{Mean CATE\\estimate}
& \shortstack{Mean within-split\\prediction SD}
& \shortstack{Rejection\\frequency} \\
\midrule
X-RF & 0.228 & 0.112 & 0.180 \\
S-RF & 0.017 & 0.020 & 0.130 \\
T-RF & 0.185 & 0.288 & 0.235 \\
\bottomrule
\end{tabular}
\par\smallskip
\begin{minipage}{\linewidth}
\footnotesize
\textit{Notes.}
Prediction means and within-split standard deviations are computed on the 50 treated assessment observations and averaged over $B=200$ repetitions.
Rejection frequencies are proportions with $p<0.05$.
SD denotes standard deviation.
\end{minipage}
\end{table}

\begin{figure}[!htbp]
\centering
\includegraphics[width=0.95\linewidth]{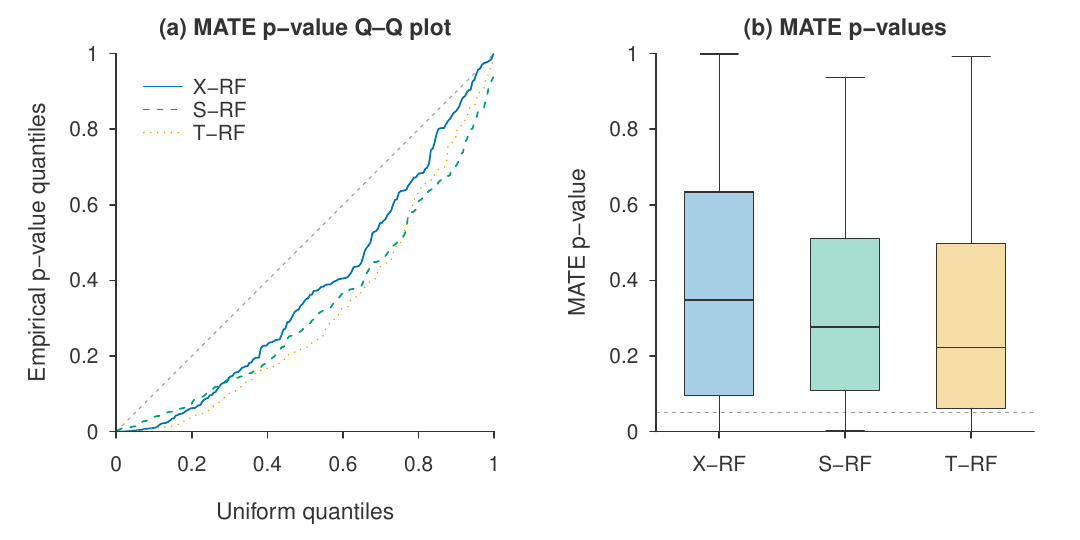}
\caption{MATE $p$-values over $B=200$ random splits in the
transphobia experiment.
Each split supplies 50 matched pairs, divided into three
groups by the candidate CATE ranks.
Panel (a) shows Q--Q plots against the uniform distribution;
panel (b) shows boxplots.
The dashed diagonal in (a) is the uniform reference,
and the dashed horizontal line in (b) marks $p=0.05$.}
\label{supp:fig:transphobia-pvalues}
\end{figure}

Table~\ref{supp:tab:transphobia-mate} shows that S-RF
predictions concentrate near zero, whereas T-RF predictions are more dispersed than those of X-RF.
These features agree with the qualitative pattern reported in \citet{kunzel2019metalearners}.
MATE rejects T-RF most frequently in this small assessment
sample.
Figure~\ref{supp:fig:transphobia-pvalues} presents Q--Q plots and boxplots of the MATE $p$-values across the $B=200$ random splits.

\FloatBarrier

\section{Bootstrap calibration for MATE under random sample \mbox{splitting}}
\label{supp:sec:bootstrap-calibration}

For a given data set, the MATE $p$-value can vary with the random
division into training and assessment samples: a different split
can change both the fitted CATE estimator and the matched pairs used
to assess it. We consider a bootstrap procedure that averages the
MATE $p$-values across several splits and assesses how small this
average is relative to a reference distribution constructed for the
candidate estimator.
Below, we present some of our simulation and real-data results and compare them with the corresponding single-split results in Sections~\ref{subsec:global-simulation} and~\ref{subsec:real_nmes}.

\subsection{Bootstrap procedure}
\label{supp:subsec:bootstrap-procedure}

We describe the procedure for a continuous outcome. The calibration
is carried out separately for each candidate CATE estimator and each
grouping rule.

\par\smallskip\noindent
\textit{Step 1: Compute the observed score.}\enspace
For a given data set, draw $C$ random splits using the prescribed
allocation to the training and assessment samples. On each split,
fit the candidate estimators and nuisance functions using only the
training observations, then carry out matching, grouping and
assessment on the assessment sample. Let $p_{c,j,g}$ denote the
resulting MATE $p$-value for candidate $j$ and grouping rule $g$
on split $c$. Define the observed score as
\[
S^{\mathrm{obs}}_{j,g}=\frac{1}{C}\sum_{c=1}^{C}p_{c,j,g}.
\]
A smaller score indicates stronger evidence of lack of fit across
the splits.

\par\smallskip\noindent
\textit{Step 2: Generate bootstrap outcomes under the fitted candidate.}\enspace
Using the original data before splitting, estimate the control outcome
mean $\widehat\mu_0$, the noise standard deviations
$\widehat\sigma_0$ and $\widehat\sigma_1$ in the two treatment arms,
and the CATE $\widehat\tau_j$ for each candidate $j$.
Hold the observed covariates $X_i$ and treatment assignments $A_i$
fixed. For candidate $j$, generate $B$ sets of outcomes according to
\[
Y_{i,j}^{*(b)}
=
\widehat\mu_0(X_i)
+A_i\widehat\tau_j(X_i)
+\widehat\sigma_{A_i}Z_{i,j}^{(b)},
\qquad b=1,\ldots,B,
\]
where the random perturbations are drawn independently across
observations and bootstrap samples, with mean zero and variance one
within each treatment arm. Thus the treatment effect in the
bootstrap model for candidate $j$ is its full-sample fit
$\widehat\tau_j$.

\par\smallskip\noindent
\textit{Step 3: Refit and assess the candidate on each bootstrap sample.}\enspace
For bootstrap sample $b$ generated under candidate $j$, keep the
generated outcomes fixed and draw $C$ training and assessment splits
as in Step~1. On each split, refit candidate $j$ and the nuisance
functions on the training sample, then apply MATE on the assessment
sample using the same grouping rules as for the original data.
For each rule $g$, average the resulting $C$ $p$-values to obtain
the bootstrap score $S_{j,g}^{*(b)}$. The full-sample fit in Step~2
therefore determines the generating treatment effect; the estimate
assessed on each split is obtained by refitting the candidate on
that split.

\par\smallskip\noindent
\textit{Step 4: Compare the observed and bootstrap scores.}\enspace
For candidate $j$ and grouping rule $g$, compute the empirical
lower-tail probability
\[
p^{\mathrm{boot}}_{j,g}
=
\frac{1}{B}\sum_{b=1}^{B}
\mathbf{1}\!\left\{S_{j,g}^{*(b)}<S^{\mathrm{obs}}_{j,g}\right\}.
\]
We reject when $p^{\mathrm{boot}}_{j,g}<0.05$. Thus the observed
mean $p$-value is compared with the bootstrap means for the same
candidate and grouping rule. When the procedure is applied to $A$
original data sets, we report the proportion of those data sets
for which it rejects.

\subsection{Simulation results for Cases 3 and 4}
\label{supp:subsec:bootstrap-simulations}

Cases~3 and~4 in Section~\ref{subsec:global-simulation} illustrate two
distinct departures from a linear treatment effect. In Case~3, all
candidate estimators omit $X_1$, which enters the true CATE through
a threshold effect. All five covariates, including $X_1$, remain
available for nuisance estimation in MATE. In Case~4, all five
covariates are available to the candidates, but the true CATE
contains nonlinear terms that the linear learners cannot represent.

For each case, we generated $A=50$ independent data sets using the
design in Section~\ref{subsec:global-simulation}. Each data set comprised $2500$ observations;
on each split, $2000$ were allocated to training and $500$ to
assessment, with splitting performed within treatment arms. We used
$B=100$ bootstrap samples per candidate and $C=10$ splits for both
the original data and each bootstrap sample. In Step~2, we fitted
the control outcome mean by XGBoost, estimated the two noise
variances by five-fold cross-fitting within treatment arms, and
drew the perturbations independently from the standard normal
distribution.

Table~\ref{supp:tab:bootstrap-main} compares the bootstrap procedure
with single-split MATE under the grouping rule specified for each case in
Section~\ref{subsec:global-simulation}. Both columns for a given case use the same $50$
original data sets. The single-split decision uses the first split
of each data set and rejects when its MATE $p$-value is below $0.05$.

\begin{table}[tbp]
\centering
\caption{Rejection frequencies over $50$ simulated data sets.
Case~3 uses a $2\times2$ joint partition based on
$(\widehat\mu_0,\widehat\tau)$; Case~4 uses five groups based on
$\widehat\tau$.}
\label{supp:tab:bootstrap-main}
\small
\setlength{\tabcolsep}{7pt}
\begin{tabular}{@{}lcccc@{}}
\toprule
& \multicolumn{2}{c}{Case 3} & \multicolumn{2}{c}{Case 4} \\
\cmidrule(lr){2-3}\cmidrule(l){4-5}
Candidate & Single split & Bootstrap & Single split & Bootstrap \\
\midrule
T-Linear & 0.44 & 0.64 & 0.38 & 0.66 \\
T-XGB    & 0.66 & 0.80 & 0.04 & 0.04 \\
X-Linear & 0.44 & 0.64 & 0.38 & 0.62 \\
X-XGB    & 0.50 & 0.70 & 0.18 & 0.04 \\
R-Linear & 0.44 & 0.62 & 0.30 & 0.52 \\
R-XGB    & 0.62 & 0.78 & 0.08 & 0.00 \\
CF       & 0.50 & 0.76 & 0.32 & 0.34 \\
\bottomrule
\end{tabular}
\end{table}

In Case~3, bootstrap calibration increased the rejection frequency
for every candidate, by $14$ to $26$ percentage points. In Case~4,
the rejection frequencies for the three linear learners rose from
$0.30$--$0.38$ to $0.52$--$0.66$, whereas those for the three
XGBoost-based learners were at most $0.04$ after calibration.
The frequency for CF changed little, from $0.32$ to $0.34$.
Thus the bootstrap procedure more often detected the omitted
threshold effect in Case~3 and distinguished the linear learners
more clearly from their XGBoost counterparts in Case~4.

The single-split results also show the patterns seen over
$500$ replications in Table~\ref{tab:global-simulation-rejection}. For example, the rejection
frequency for T-XGB in Case~3 was $0.66$ here and $0.64$ in the
larger experiment. In Case~4, the corresponding frequencies were
$0.38$ and $0.40$ for T-Linear, compared with $0.04$ and $0.08$
for T-XGB.

Table~\ref{supp:tab:bootstrap-grouping} reports bootstrap rejection
frequencies as the number of groups varies, retaining the grouping
rule specified for each case in Section~\ref{subsec:global-simulation}. In Case~3, all seven
candidates were rejected in more than half of the replications
under each of the four joint partitions. In Case~4, each linear
learner was rejected more frequently than its XGBoost counterpart
for every value of $K$ considered: rejection frequencies ranged
from $0.46$ to $0.70$ for the linear learners and from $0.00$ to
$0.12$ for their XGBoost counterparts.

\begin{table}[tbp]
\centering
\caption{Bootstrap rejection frequencies over $50$ replications
for different group counts under the grouping rules specified in
Section~\ref{subsec:global-simulation}. In Case~3, $k_1\times k_2$ denotes $k_1$ groups based
on $\widehat\mu_0$, each divided into $k_2$ groups based on
$\widehat\tau$. In Case~4, $K$ is the number of groups based on
$\widehat\tau$.}
\label{supp:tab:bootstrap-grouping}
\small
\setlength{\tabcolsep}{6pt}
\begin{tabular}{@{}lccccccc@{}}
\toprule
& \multicolumn{2}{c}{T-learner}
& \multicolumn{2}{c}{X-learner}
& \multicolumn{2}{c}{R-learner}
& \\
\cmidrule(lr){2-3}\cmidrule(lr){4-5}\cmidrule(lr){6-7}
Groups & Linear & XGB & Linear & XGB & Linear & XGB & CF \\
\midrule
\multicolumn{8}{@{}l}{\textit{Case~3: joint grouping by
$\widehat\mu_0$ and $\widehat\tau$}} \\
$2\times2$ & 0.64 & 0.80 & 0.64 & 0.70 & 0.62 & 0.78 & 0.76 \\
$2\times3$ & 0.54 & 0.86 & 0.56 & 0.70 & 0.54 & 0.72 & 0.54 \\
$3\times2$ & 0.66 & 0.86 & 0.68 & 0.70 & 0.70 & 0.78 & 0.74 \\
$3\times3$ & 0.62 & 0.86 & 0.60 & 0.72 & 0.56 & 0.78 & 0.66 \\
\midrule
\multicolumn{8}{@{}l}{\textit{Case~4: grouping by $\widehat\tau$}} \\
$K=4$  & 0.48 & 0.00 & 0.46 & 0.12 & 0.50 & 0.00 & 0.36 \\
$K=5$  & 0.66 & 0.04 & 0.62 & 0.04 & 0.52 & 0.00 & 0.34 \\
$K=6$  & 0.66 & 0.06 & 0.62 & 0.06 & 0.50 & 0.04 & 0.26 \\
$K=10$ & 0.64 & 0.10 & 0.70 & 0.08 & 0.70 & 0.04 & 0.22 \\
\bottomrule
\end{tabular}
\end{table}

\FloatBarrier

\par\noindent\textit{Practical considerations.}\enspace
The single-split analysis already identified the omitted effect in
Case~3 and the contrast between linear and XGBoost-based learners
in Case~4. Bootstrap calibration sharpened these patterns, at
greater computational cost: with the choices above, each candidate
required $A(B+1)C=50{,}500$ split-specific fits and assessments per
case, in addition to the fits used to generate bootstrap outcomes.
Single-split MATE is therefore used for the results in Section~\ref{subsec:global-simulation}. When
refitting is feasible, the bootstrap provides a way to incorporate
several random splits into one assessment.

\subsection{Application to the NMES data}
\label{supp:subsec:bootstrap-nmes}

For the NMES application, we modified the simulation procedure as
follows. At each outer repetition, we drew $2{,}900$ treated and
$3{,}800$ control observations without replacement from the observed
data. 
Each split allocated $2{,}600$ observations per arm to training
and $300$ treated and $1{,}200$ control observations to assessment,
as in the NMES analysis in Section~\ref{subsec:real_nmes}.
We sampled each innovation $Z_i$ with replacement from the
centered and standardized out-of-fold outcome residuals in the
corresponding treatment arm. For each candidate, the estimate
$\widehat{\tau}$ fitted to the outer subsample was used to generate
the bootstrap outcomes. On each bootstrap sample, MATE assessed
this same $\widehat{\tau}$ without refitting it and used it for
the CATE component of the joint partition.

We used $A=50$ outer subsamples, $B=100$ bootstrap samples per
candidate and outer subsample, and $C=10$ splits. For each outer
subsample, the single-split analysis used the first split, whereas
the bootstrap analysis calibrated the mean of the $C$ observed
$p$-values against the $B$ corresponding bootstrap means.
Both analyses used the $2\times2$ joint partition specified in Section~\ref{subsec:real_nmes}.

\begin{table}[!htbp]
\centering
\caption{MATE rejection frequencies in the NMES application.
Both columns use the same $50$ outer subsamples and a nominal
level of $0.05$.}
\label{supp:tab:nmes-bootstrap}
\begin{tabular}{@{}lcc@{}}
\toprule
Estimator & Single-split MATE & Bootstrap-calibrated MATE \\
\midrule
PP    & 0.22 & 0.60 \\
X-XGB & 0.04 & 0.06 \\
R-XGB & 0.10 & 0.16 \\
CF    & 0.08 & 0.16 \\
\bottomrule
\end{tabular}
\end{table}

The single-split frequencies in Table~\ref{supp:tab:nmes-bootstrap}
are close to those from the $500$ repetitions in Table~\ref{tab:nmes_mate}:
$0.230$ for PP, $0.062$ for X-XGB, $0.102$ for R-XGB, and $0.076$
for CF. Bootstrap calibration made the contrast more pronounced:
the rejection frequency rose from $0.22$ to $0.60$ for PP, compared
with $0.04$ to $0.06$ for X-XGB. This calibration required
$BC=1{,}000$ additional split assessments per candidate in each outer
subsample. In this application, the single-split analysis was already
sufficient to identify PP as the estimator most frequently rejected
by MATE.

\end{document}